\pdfoutput=1 
\documentclass{lmcs}

\usepackage[T1]{fontenc}
\usepackage{graphicx}
\usepackage{amssymb}
\usepackage{csquotes}
\usepackage{tabularx}
\usepackage{mathpartir} 
\usetikzlibrary{arrows.meta, decorations.pathreplacing, decorations.pathmorphing, positioning, calc, fit, shapes.geometric}
\tikzset{>={Latex[length=2.1mm,width=1.7mm]}}
\usepackage{booktabs}
\usepackage{colortbl} 
\usepackage{varwidth}
\usepackage{needspace} 
\usepackage{tlatex}

\usepackage{algorithm}
\usepackage[noend]{algpseudocode}

\renewcommand{\A}{\mathcal{A}} 
\newcommand{\M}{\mathcal{M}}
\newcommand{\powertwo}[1]{p({#1})}

\newcommand{\hJ}{h_J}
\newcommand{\hF}{h_F}
\newcommand{\hE}{h_E}

\AtEndPreamble{%
  \usepackage[nameinlink,capitalise,noabbrev]{cleveref}%
  \crefname{thm}{Theorem}{Theorems}%
  \crefname{lem}{Lemma}{Lemmas}%
  \crefname{cor}{Corollary}{Corollaries}%
  \crefname{defi}{Definition}{Definitions}%
  \crefname{exa}{Example}{Examples}%
  \crefname{pty}{Property}{Properties}%
  \crefname{algorithm}{Algorithm}{Algorithms}%
}

\newcommand{\tlarepo}{https://github.com/relab/formal-modeling-beefy-artifacts}
\newcommand{\tlacommit}{journal-2026}
\newcommand{\tladir}{\tlarepo/blob/\tlacommit/MultipleActiveRounds}
\newcommand{\tlalogo}{\raisebox{-0.15em}{\includegraphics[height=0.95em]{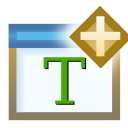}}}
\newcommand{\tlaproof}[2]{\href{\tladir/#1\#L#2}{\tlalogo}}
\newcommand{\tlaproofrange}[3]{\href{\tladir/#1\#L#2-L#3}{\tlalogo}}
\newcommand{\tlaspec}{\href{\tladir/Beefy.tla}{\tlalogo}}
\newcommand{\tlartdir}{\tlarepo/blob/\tlacommit/RealTime}
\newcommand{\tlartproof}[2]{\href{\tlartdir/#1\#L#2}{\tlalogo}}
\newcommand{\strlit}[1]{\text{\enquote{\textsf{#1}}}}
\newcommand{\safelabel}[1]{\ifcase#1\or eq:quorum-finalized\or eq:justified-agreement\or eq:finalized-chain-linked\or eq:active-round-mandatory\or eq:previous-mandatory-justified\fi}
\newcommand{\Sref}[1]{\hyperref[\safelabel{#1}]{(S#1)}}
\newcommand{\invref}[1]{\hyperref[fig:indinv]{(#1)}}
\newcommand{\Idef}[1]{\hypertarget{fact:inv-#1}{(I#1)}}
\newcommand{\Iref}[1]{\hyperlink{fact:inv-#1}{(I#1)}}
\newcommand{\EveryBlockSpec}{\mathit{EveryBlockSpec}}
\newcommand{\SilentSpec}{\mathit{SilentSpec}}
\newcommand{\FaultySpec}{\mathit{FaultySpec}}
\newcommand{\FairFaultySpec}{\mathit{FairFaultySpec}}
\newcommand{\MaxFin}{\mathit{MaxFin}}
\newcommand{\lag}{\mathit{lag}}
\newcommand{\LagBound}{\mathit{LagBound}}
\newcommand{\alphaPlus}{\alpha^+}

\newboolean{showcomments}
\setboolean{showcomments}{true}
\ifthenelse{\boolean{showcomments}}
{ \newcommand{\mynote}[3]{
        \textcolor{#3}{{\bfseries\sffamily\scriptsize#1: }\small#2}
}}
{ \newcommand{\mynote}[3]{}}

\begin{document}

\title[Formal Modeling and Verification of \texorpdfstring{\textsc{Beefy}}{Beefy}]{Formal Modeling and Verification of \texorpdfstring{\textsc{Beefy}}{Beefy}, a Protocol for Supporting Light Clients}

\author[D.~O.~Dirdal]{Daniel O. Dirdal}[a]
\author[L.~Jehl]{Leander Jehl}[a]
\author[B.~N.~Bhatt]{Bhargav Nagaraja Bhatt}[b]
\author[H.~Meling]{Hein Meling}[a]
\author[N.~Saadallah]{Nejm Saadallah}[a]

\address{University of Stavanger, Norway}
\email{daniel.o.dirdal@uis.no}

\address{Morpho Association, France}

\begin{abstract}
    A blockchain involves participants with diverse roles and resources.
    Resource-constrained participants, called light clients, cannot validate every block but still need a way to follow the chain.
    To support light clients, a justification layer on top of the finality layer can provide succinct proofs of finalized blocks.
    The same proofs also let cross-chain bridges track the state of the chain.
    \textsc{Beefy} is a justification protocol deployed on the Polkadot blockchain.
    Since light clients and bridges follow Polkadot's state through \textsc{Beefy}, it is critical that \textsc{Beefy} is correct.
    We specify \textsc{Beefy} in the formal specification language TLA$^+$.
    In doing so, we find that Polkadot's informal specification admits a deadlock, which our corrected specification avoids, as the implementation does.
    We check our specification with the model checkers TLC and Apalache, but only on small models.
    To cover all values of its parameters, we then use the TLA$^+$ Proof System to write machine-checked proofs that it satisfies safety and liveness properties.
    In particular, we show that, even under asynchrony, the blocks that carry the next validator set are justified in order and every honest validator eventually accepts their justification proofs.
    Under asynchrony, however, other blocks can remain unjustified forever, so justification can fall arbitrarily far behind finalization.
    To study this lag, we write a simplified real-time specification of \textsc{Beefy} that assumes synchrony, in which message delays are bounded.
    We prove that justification keeps up with finalization when faulty validators are silent.
    Faulty validators that vote can still make justification fall arbitrarily far behind, leaving light clients with a stale view.
\end{abstract}


\maketitle

\makeatletter

\newsavebox{\tlasnippetbox}
\newlength{\tlasnippetindent}
\newcommand{\tlasnippetset}[1]{%
\sbox{\tlasnippetbox}{\microtypesetup{protrusion=false}\begin{varwidth}{\linewidth}\small\begin{tlatex}#1\end{tlatex}\end{varwidth}}}
\newcommand{\tlasnippetput}[1]{%
\tlasnippetset{#1}%
\noindent\makebox[\linewidth][l]{\hspace*{\tlasnippetindent}\usebox{\tlasnippetbox}}}

\newcommand{\tlakw}[1]{\textsc{#1 }}

\newcommand{\tlasnippetSpecBody}{%
\@x{{\CONSTANTS} \Pi_h ,\, \Pi_f ,\, \mathcal{Q} ,\, \mathcal{B}}%
\@x{\Pi \.{\defeq} \Pi_h \.{\cup} \Pi_f}%
\@x{Heights \.{\defeq} \mathbb{N}}%
\@x{Epochs \.{\defeq} \mathbb{N}}%
\@x{b_0 \.{\defeq} {\CHOOSE} b \.{\in} \mathcal{B} \.{:} {\TRUE}}%
\@x{{\ASSUMPTION} DisjointValidators \.{\defeq} \Pi_h \.{\cap} \Pi_f \.{=} \{ \}}%
\@x{{\ASSUMPTION} QuorumAssumption \.{\defeq} \.{\land} \forall\, Q \.{\in} \mathcal{Q} \.{:} Q \.{\subseteq} \Pi}%
\@x{\hphantom{{\ASSUMPTION} QuorumAssumption \.{\defeq}} \.{\land} \forall\, Q_1 ,\, Q_2 \.{\in} \mathcal{Q} \.{:} \E\, v \.{\in} \Pi_h \.{:} v \.{\in} Q_1 \.{\cap} Q_2}%
\@x{\hphantom{{\ASSUMPTION} QuorumAssumption \.{\defeq}} \.{\land} \forall\, Q \.{\in} \mathcal{Q} ,\, S \.{\in} {\SUBSET} \Pi \.{:} Q \.{\subseteq} S \.{\implies} S \.{\in} \mathcal{Q}}%
\@x{\hphantom{{\ASSUMPTION} QuorumAssumption \.{\defeq}} \.{\land} \Pi_h \.{\in} \mathcal{Q}}%
\@x{{\ASSUMPTION} NonEmptyBlocks \.{\defeq} \mathcal{B} \.{\neq} \{ \}}%
\@x{{\ASSUMPTION} HonestValidatorsFinite \.{\defeq} IsFiniteSet ( \Pi_h )}%
\@pvspace{6.0pt}%
\@x{vars \.{\defeq} {\langle} \mathcal{A} ,\, J ,\, F ,\, E ,\, \mathcal{M} ,\, pc ,\, \mathcal{V} ,\, height ,\, status ,\, parent ,\, epoch {\rangle}}%
\@pvspace{6.0pt}%
\@x{Init \.{\defeq} \.{\land} \mathcal{A} \.{=} [ v \.{\in} \Pi_h \.{\mapsto} \{ \} ]}%
\@x{\hphantom{Init \.{\defeq}} \.{\land} J ,\, F ,\, E \.{=} [ v \.{\in} \Pi_h \.{\mapsto} b_0 ]}%
\@x{\hphantom{Init \.{\defeq}} \.{\land} \mathcal{M} \.{=} [ v \.{\in} \Pi_h \.{\mapsto} \{ b_0 \} ]}%
\@x{\hphantom{Init \.{\defeq}} \.{\land} pc \.{=} [ v \.{\in} \Pi_h \.{\mapsto} \@w{Receive} ]}%
\@x{\hphantom{Init \.{\defeq}} \.{\land} \mathcal{V} \.{=} \{ [ validator \.{\mapsto} v ,\, block \.{\mapsto} b_0 ] \.{:} v \.{\in} \Pi \}}%
\@x{\hphantom{Init \.{\defeq}} \.{\land} height \.{=} [ b \.{\in} \mathcal{B} \.{\mapsto} 0 ]}%
\@x{\hphantom{Init \.{\defeq}} \.{\land} status \.{=} [ [ b \.{\in} \mathcal{B} \.{\mapsto} \@w{None} ] {\EXCEPT} {\bang} [ b_0 ] \.{=} \@w{Finalized} ]}%
\@x{\hphantom{Init \.{\defeq}} \.{\land} parent \.{=} [ b \.{\in} \mathcal{B} \.{\mapsto} b ]}%
\@x{\hphantom{Init \.{\defeq}} \.{\land} epoch \.{=} [ b \.{\in} \mathcal{B} \.{\mapsto} 0 ]}%
\@pvspace{6.0pt}%
\@x{Environment \.{\defeq} \.{\lor} \E\, b ,\, p \.{\in} \mathcal{B} ,\, e \.{\in} Epochs \.{:} Propose ( b ,\, p ,\, e )}%
\@x{\hphantom{Environment \.{\defeq}} \.{\lor} \E\, b \.{\in} \mathcal{B} \.{:} Finalize ( b )}%
\@pvspace{3.0pt}%
\@x{System \.{\defeq} \.{\lor} \E\, v \.{\in} \Pi_h ,\, b \.{\in} \mathcal{B} \.{:} ReceiveFinalized ( v ,\, b ) \.{\lor} ReceiveJustified ( v ,\, b )}%
\@x{\hphantom{System \.{\defeq}} \.{\lor} \E\, v \.{\in} \Pi_h \.{:} CastVote ( v )}%
\@x{\hphantom{System \.{\defeq}} \.{\lor} \E\, v \.{\in} \Pi_f ,\, b \.{\in} \mathcal{B} \.{:} FaultyVote ( v ,\, b )}%
\@pvspace{3.0pt}%
\@x{Next \.{\defeq} Environment \.{\lor} System}%
\@pvspace{6.0pt}%
\@x{L \.{\defeq} \.{\land} \forall\, b \.{\in} \mathcal{B} \.{:} {\WF}_{ vars} ( Finalize ( b ) )}%
\@x{\hphantom{L \.{\defeq}} \.{\land} \forall\, v \.{\in} \Pi_h \.{:} {\WF}_{ vars} ( CastVote ( v ) )}%
\@x{\hphantom{L \.{\defeq}} \.{\land} \forall\, v \.{\in} \Pi_h ,\, b \.{\in} \mathcal{B} \.{:} \.{\land} {\WF}_{ vars} ( ReceiveFinalized ( v ,\, b ) )}%
\@x{\hphantom{\hphantom{L \.{\defeq}} \.{\land} \forall\, v \.{\in} \Pi_h ,\, b \.{\in} \mathcal{B} \.{:}} \.{\land} {\SF}_{ vars} ( ReceiveJustified ( v ,\, b ) )}%
\@pvspace{6.0pt}%
\@x{Spec \.{\defeq} Init \.{\land} {\Box} [ Next ] _{ vars} \.{\land} L}%
\@pvspace{6.0pt}%
\@x{TypeOK \.{\defeq} \.{\land} \mathcal{A} \.{\in} [ \Pi_h \.{\rightarrow} {\SUBSET} Heights ]}%
\@x{\hphantom{TypeOK \.{\defeq}} \.{\land} J ,\, F ,\, E \.{\in} [ \Pi_h \.{\rightarrow} \mathcal{B} ]}%
\@x{\hphantom{TypeOK \.{\defeq}} \.{\land} \mathcal{M} \.{\in} [ \Pi_h \.{\rightarrow} {\SUBSET} \mathcal{B} ]}%
\@x{\hphantom{TypeOK \.{\defeq}} \.{\land} pc \.{\in} [ \Pi_h \.{\rightarrow} \{ \@w{Receive} ,\, \@w{Vote} \} ]}%
\@x{\hphantom{TypeOK \.{\defeq}} \.{\land} \mathcal{V} \.{\subseteq} [ validator \.{:} \Pi ,\, block \.{:} \mathcal{B} ]}%
\@x{\hphantom{TypeOK \.{\defeq}} \.{\land} height \.{\in} [ \mathcal{B} \.{\rightarrow} Heights ]}%
\@x{\hphantom{TypeOK \.{\defeq}} \.{\land} status \.{\in} [ \mathcal{B} \.{\rightarrow} \{ \@w{None} ,\, \@w{Proposed} ,\, \@w{Finalized} \} ]}%
\@x{\hphantom{TypeOK \.{\defeq}} \.{\land} parent \.{\in} [ \mathcal{B} \.{\rightarrow} \mathcal{B} ]}%
\@x{\hphantom{TypeOK \.{\defeq}} \.{\land} epoch \.{\in} [ \mathcal{B} \.{\rightarrow} Epochs ]}%
}
\newcommand{\tlasnippetSpec}{\tlasnippetput{\tlasnippetSpecBody}}

\newcommand{\tlasnippetPredicatesBody}{%
\@x{updateCurrentMandatory ( v ,\, j ,\, g ) \.{\defeq}}%
\@x{\@s{16.4} \tlakw{if} ( j \.{=} E [ v ] \.{\lor} E [ v ] \.{\in} \mathcal{M} [ v ] ) \.{\land} epoch [ g ] \.{>} epoch [ E [ v ] ]}%
\@x{\@s{16.4} \tlakw{then} E \.{'} \.{=} [ E {\EXCEPT} {\bang} [ v ] \.{=} MandatoryAfter ( E [ v ] ,\, g ) ]}%
\@x{\@s{16.4} \tlakw{else} E \.{'} \.{=} E}%
\@pvspace{3.0pt}%
\@x{MandatoryAfter ( m ,\, g ) \.{\defeq}}%
\@x{\@s{16.4} \.{\LET} S \.{\defeq} \{ b \.{\in} \mathcal{B} \.{:} epoch [ b ] \.{>} epoch [ m ] \.{\land} Finalized ( b ) \.{\land} height [ b ] \.{\leq} height [ g ] \}}%
\@x{\@s{16.4} \tlakw{in} {\CHOOSE} b \.{\in} S \.{:} \forall\, c \.{\in} S \.{:} height [ b ] \.{\leq} height [ c ]}%
}
\newcommand{\tlasnippetPredicates}{\tlasnippetput{\tlasnippetPredicatesBody}}

\newcommand{\tlasnippetProposeBody}{%
\@x{Propose ( b ,\, p ,\, e ) \.{\defeq}}%
\@x{\@s{16.4} \.{\land} \.{\lnot} Proposed ( b )}%
\@x{\@s{16.4} \.{\land} Proposed ( p )}%
\@x{\@s{16.4} \.{\land} epoch [ p ] \.{\leq} e}%
\@x{\@s{16.4} \.{\land} height \.{'} \.{=} [ height {\EXCEPT} {\bang} [ b ] \.{=} height [ p ] \.{+} 1 ]}%
\@x{\@s{16.4} \.{\land} parent \.{'} \.{=} [ parent {\EXCEPT} {\bang} [ b ] \.{=} p ]}%
\@x{\@s{16.4} \.{\land} epoch \.{'} \.{=} [ epoch {\EXCEPT} {\bang} [ b ] \.{=} e ]}%
\@x{\@s{16.4} \.{\land} status \.{'} \.{=} [ status {\EXCEPT} {\bang} [ b ] \.{=} \@w{Proposed} ]}%
\@x{\@s{16.4} \.{\land} {\UNCHANGED} {\langle} \.{\dots} {\rangle}}%
}

\newcommand{\tlasnippetFinalizeBody}{%
\@x{Finalize ( b ) \.{\defeq}}%
\@x{\@s{16.4} \.{\land} Proposed ( b )}%
\@x{\@s{16.4} \.{\land} \.{\lnot} Finalized ( b )}%
\@x{\@s{16.4} \.{\land} Finalized ( parent [ b ] )}%
\@x{\@s{16.4} \.{\land} \forall\, c \.{\in} \mathcal{B} \.{:} Finalized ( c ) \.{\implies} height [ c ] \.{<} height [ b ]}%
\@x{\@s{16.4} \.{\land} status \.{'} \.{=} [ status {\EXCEPT} {\bang} [ b ] \.{=} \@w{Finalized} ]}%
\@x{\@s{16.4} \.{\land} {\UNCHANGED} {\langle} \.{\dots} {\rangle}}%
}
\newcommand{\tlasnippetEnvironment}{\tlasnippetput{\tlasnippetProposeBody\@pvspace{6.0pt}\tlasnippetFinalizeBody}}

\newcommand{\tlasnippetReceiveFinalizedBody}{%
\@x{ReceiveFinalized ( v ,\, b ) \.{\defeq}}%
\@x{\@s{16.4} \.{\land} pc [ v ] \.{=} \@w{Receive}}%
\@x{\@s{16.4} \.{\land} Finalized ( b )}%
\@x{\@s{16.4} \.{\land} height [ b ] \.{>} height [ F [ v ] ]}%
\@x{\@s{16.4} \.{\land} F \.{'} \.{=} [ F {\EXCEPT} {\bang} [ v ] \.{=} b ]}%
\@x{\@s{16.4} \.{\land} pc \.{'} \.{=} [ pc {\EXCEPT} {\bang} [ v ] \.{=} \@w{Vote} ]}%
\@x{\@s{16.4} \.{\land} updateCurrentMandatory ( v ,\, J [ v ] ,\, b )}%
\@x{\@s{16.4} \.{\land} {\UNCHANGED} {\langle} \.{\dots} {\rangle}}%
}

\newcommand{\tlasnippetReceiveJustifiedBody}{%
\@x{ReceiveJustified ( v ,\, b ) \.{\defeq}}%
\@x{\@s{16.4} \.{\land} pc [ v ] \.{=} \@w{Receive}}%
\@x{\@s{16.4} \.{\land} Justified ( b )}%
\@x{\@s{16.4} \.{\land} height [ b ] \.{>} height [ J [ v ] ]}%
\@x{\@s{16.4} \.{\land} height [ F [ v ] ] \.{\geq} height [ b ]}%
\@x{\@s{16.4} \.{\land} \.{\lor} b \.{=} E [ v ]}%
\@x{\hphantom{\@s{16.4} \.{\land}} \.{\lor} E [ v ] \.{\in} \mathcal{M} [ v ] \.{\land} epoch [ b ] \.{=} epoch [ E [ v ] ]}%
\@x{\@s{16.4} \.{\land} J \.{'} \.{=} [ J {\EXCEPT} {\bang} [ v ] \.{=} b ]}%
\@x{\@s{16.4} \.{\land} pc \.{'} \.{=} [ pc {\EXCEPT} {\bang} [ v ] \.{=} \@w{Vote} ]}%
\@x{\@s{16.4} \.{\land} \mathcal{A} \.{'} \.{=} [ \mathcal{A} {\EXCEPT} {\bang} [ v ] \.{=} \{ r \.{\in} \mathcal{A} [ v ] \.{:} r \.{>} height [ b ] \} ]}%
\@x{\@s{16.4} \.{\land} updateCurrentMandatory ( v ,\, b ,\, F [ v ] )}%
\@x{\@s{16.4} \.{\land} {\IF} E [ v ] \.{=} b \.{\THEN} \mathcal{M} \.{'} \.{=} [ \mathcal{M} {\EXCEPT} {\bang} [ v ] \.{=} @ \.{\cup} \{ b \} ] \mbox{\textsc{ else }} \mathcal{M} \.{'} \.{=} \mathcal{M}}%
\@x{\@s{16.4} \.{\land} {\UNCHANGED} {\langle} \.{\dots} {\rangle}}%
}
\newcommand{\tlasnippetReceive}{\tlasnippetput{\tlasnippetReceiveFinalizedBody\@pvspace{6.0pt}\tlasnippetReceiveJustifiedBody}}

\newcommand{\tlasnippetCastVoteBody}{%
\@x{CastVote ( v ) \.{\defeq}}%
\@x{\@s{16.4} \.{\land} pc [ v ] \.{=} \@w{Vote}}%
\@x{\@s{16.4} \.{\land} \.{\LET} x \.{\defeq} ( ( height [ F [ v ] ] \.{-} height [ J [ v ] ] ) \.{+} 1 ) \.{\div} 2}%
\@x{\hphantom{\@s{16.4} \.{\land} \.{\LET}} r \.{\defeq} \tlakw{if} height [ J [ v ] ] \.{<} height [ E [ v ] ]}%
\@x{\hphantom{\hphantom{\@s{16.4} \.{\land} \.{\LET}} r \.{\defeq}} \tlakw{then} height [ E [ v ] ]}%
\@x{\hphantom{\hphantom{\@s{16.4} \.{\land} \.{\LET}} r \.{\defeq}} \tlakw{else} height [ J [ v ] ] \.{+} p ( x )}%
\@x{\hphantom{\@s{16.4} \.{\land}} \tlakw{in} \tlakw{if} r \.{\leq} height [ F [ v ] ]}%
\@x{\hphantom{\hphantom{\@s{16.4} \.{\land}} \tlakw{in}} \tlakw{then} \.{\land} \mathcal{A} \.{'} \.{=} [ \mathcal{A} {\EXCEPT} {\bang} [ v ] \.{=} @ \.{\cup} \{ r \} ]}%
\@x{\hphantom{\hphantom{\hphantom{\@s{16.4} \.{\land}} \tlakw{in}} \tlakw{then}} \.{\land} \mathcal{V} \.{'} \.{=} \mathcal{V} \.{\cup} \{ [ validator \.{\mapsto} v ,\, block \.{\mapsto} b ] \.{:}}%
\@x{\hphantom{\hphantom{\@s{16.4} \.{\land}} \tlakw{in} \tlakw{if} r \.{\leq} height [ F [ v ]} b \.{\in} \{ c \.{\in} \mathcal{B} \.{:} Finalized ( c ) \.{\land} height [ c ] \.{=} r \} \}}%
\@x{\hphantom{\hphantom{\@s{16.4} \.{\land}} \tlakw{in}} \tlakw{else} {\UNCHANGED} {\langle} \mathcal{A} ,\, \mathcal{V} {\rangle}}%
\@x{\@s{16.4} \.{\land} pc \.{'} \.{=} [ pc {\EXCEPT} {\bang} [ v ] \.{=} \@w{Receive} ]}%
\@x{\@s{16.4} \.{\land} {\UNCHANGED} {\langle} \.{\dots} {\rangle}}%
}
\newcommand{\tlasnippetCastVote}{\tlasnippetput{\tlasnippetCastVoteBody}}

\tlasnippetset{\tlasnippetSpecBody}
\setlength{\tlasnippetindent}{\dimexpr(\linewidth-\wd\tlasnippetbox)/2\relax}

\makeatother


\section{Introduction}\label{sec:introduction}

Blockchains let parties that do not trust each other maintain a shared ledger without a central authority.
The ledger is maintained by \emph{validators}, well-provisioned participants that produce new blocks and validate every block.
In blockchains with \emph{provable finality}, the validators also agree on a \emph{canonical chain} of finalized blocks and produce proofs of finality that anyone can check.
Someone who uses the blockchain, for example to make payments, but does not trust any single validator must check for themselves which blocks are in the canonical chain.
The most reliable, but also the most costly, way is to run a \emph{full node}, which downloads and validates every block.
Users with limited computation, storage, and bandwidth, called \emph{light clients}~\cite{10.1007/978-3-031-18283-9_31}, cannot validate every block and need a cheaper way to follow the chain.

A common approach is for light clients to verify the proof of finality of every block instead of the block itself.
These proofs are built for validators and can be too costly for light clients to verify (\cref{sec:need-justification-layer}).
Alternatively, the validators can produce succinct proofs, called \emph{justification proofs}, for only some finalized blocks.
Each justification proof is cheap to verify and certifies the block it \emph{justifies}.
Since a block commits to all its ancestors, a light client can also check with a short ancestry proof that any block below a justified block is in the canonical chain.
In the blockchain Polkadot~\cite{polkadot-overview}, for example, the validators finalize blocks with \textsc{Grandpa}~\cite{stewart2020grandpabyzantinefinalitygadget}.
Its proofs are large and costly to verify~\cite{beefy,polkadot-grandpa-spec}.
To support light clients, the validators also run the protocol \textsc{Beefy} (Bridge Efficiency Enabling Finality Yielder)~\cite{beefy}, which justifies blocks that \textsc{Grandpa} has finalized.
\textsc{Grandpa} thus forms the \emph{finality layer} of Polkadot, and \textsc{Beefy} its \emph{justification layer}.

\textsc{Beefy} also lets bridges track Polkadot's state on other blockchains.
Snowbridge, for example, runs a light client on Ethereum that verifies justification proofs from \textsc{Beefy}~\cite{snowbridge}.
Snowbridge secures about \$11 million in assets~\cite{snowbridge-tvl}.
These assets are safe only if the justification proofs are correct.
Bridges are frequent targets of attacks, which have caused losses of more than \$3.7 billion~\cite{bridge-hacks}.
A flaw in \textsc{Beefy} could therefore leave light clients with an outdated view and, in the worst case, give bridges a wrong view of Polkadot's state.

To keep the view of light clients correct and up to date, \textsc{Beefy} must satisfy three properties.
First, every justified block must be in the canonical chain.
Second, blocks that carry a new validator set, called \emph{mandatory} blocks, must be justified in order, because a light client needs their justification proofs before it can verify proofs from the new validators.
Finally, the latest justified block must trail the latest finalized block by a bounded number of blocks, because this \emph{lag} determines how outdated a light client's view can be.
The first property is trivial, since honest validators vote only for finalized blocks.
The difficulty lies in the other two, because honest validators vote for only some finalized blocks and learn of them at different times.
Yet no honest validator may skip a mandatory block.
To keep the lag small, an honest validator votes for the block that lies a power of two above its latest justified block, at least halfway to its latest finalized block.
Bhatt et al.~\cite{beefy} state without proof that this \emph{power-of-two jump} \enquote{ensures the gap between \textsc{Grandpa} and \textsc{Beefy} finalised blocks is bounded}.

Starting from Polkadot's informal specification~\cite{polkadot-grandpa-spec,beefy}, we specify \textsc{Beefy} in the formal specification language TLA$^+$~\cite{tla+}.
We first check the safety and liveness properties of our specification on small models with the model checker TLC~\cite{10.5555/646704.702012}, and the safety properties with Apalache~\cite{10.1145/3360549}.
We construct an inductive invariant with the help of counterexamples to induction from Apalache.
Since these checks cover only small models, we then prove both the safety and the liveness properties with the TLA$^+$ Proof System (TLAPS)~\cite{cousineau2012tlaproofs}, for any number of validators and blocks.
To our knowledge, these are the first machine-checked proofs for a protocol that builds on a finality layer.

Model checking with TLC revealed a \emph{deadlock} in Polkadot's informal specification (\cref{sec:deadlock}).
The informal specification lets an honest validator try to justify only one block at a time.
A state is then reachable in which blocks are still proposed and finalized, but the honest validators alone can justify no further block.
The Web3 Foundation confirmed that the implementation avoids the deadlock, since there an honest validator can try to justify several blocks at once.
Our specification therefore follows the implementation.
We do not verify that the implementation refines our specification.

We prove with TLAPS that mandatory blocks are justified in order, even under asynchrony, where messages can take arbitrarily long (\cref{sec:safety-proof}).
For liveness, we prove that every honest validator eventually accepts the justification proof of every mandatory block (\cref{sec:liveness-proof}), whatever the faulty validators do.
We structure these liveness proofs as \emph{leads-to lattices}~\cite{owicki1982proving,science-of-concurrent-programs}, which split each proof into simple steps, most of them derived from the fairness of a single action.
Writing them revealed that liveness requires strong fairness of accepting justification proofs, not the weak fairness that had sufficed for model checking.

Without mandatory blocks, the power-of-two jump does not ensure the bounded lag that Bhatt et al.\ claim.
Even in a synchronous model, where message delays are bounded, an adversary that controls the network and one faulty validator among four can make the lag grow without bound.
This claim is a \emph{possibility condition}, which TLAPS cannot prove directly, since it proves only claims about every execution.
Following Lamport~\cite{lamport1998possibility}, we instead write the strategy of the adversary as a TLA$^+$ specification whose only execution has unbounded lag, and prove that this specification refines the synchronous model.
When the faulty validators are silent, however, we prove that the power-of-two jump bounds the lag.

This article extends our conference paper~\cite{dirdal2026beefy}, which checked the properties of mandatory blocks only by model checking small models.
We revise its specification (\cref{sec:specification}) so that blocks can fork.
We also strengthen the fairness assumption on accepting justification proofs.
The TLAPS proofs (\cref{sec:verification}) and the analysis of the lag (\cref{sec:real-time}) are new.

Our TLA$^+$ specifications, models, and proofs are publicly available~\cite{beefy-artifact}.
Throughout this article, the symbol (\tlaspec{}) links to these modules.
The symbol appears beside lemmas, theorems, and claims proved with TLAPS, beside properties and invariants, and beside executions checked with TLC.
Clicking the symbol opens the module at the line that proves the result, defines the property or invariant, or checks the execution.

The rest of this article is organized as follows.
\cref{sec:background} describes the system model and the need for a justification layer.
\cref{sec:beefy} describes \textsc{Beefy} and the deadlock that we found.
\cref{sec:specification} presents our TLA$^+$ specification of \textsc{Beefy}.
\cref{sec:verification} verifies its safety and liveness properties, first by model checking and then with TLAPS.
\cref{sec:real-time} analyzes in real-time models how far justification lags behind finalization.
\cref{sec:related-work} discusses related work, \cref{sec:lessons-learned} reports lessons learned, and \cref{sec:conclusion} concludes.
\cref{app:notation} lists the notation of \crefrange{sec:background}{sec:verification}.


\section{Background}\label{sec:background}

In this section, we describe the system model and its assumptions (\cref{sec:assumptions}) and the block lifecycle (\cref{sec:block-lifecycle}), and we motivate the need for a justification layer (\cref{sec:need-justification-layer}).

\subsection{System Model and Assumptions}\label{sec:assumptions}

The system consists of a finite set $\Pi = \{ v_0, \dots, v_{n-1}\}$ of $n$ \emph{validators}.
At most $f$ validators, where $f < n/3$, are \emph{faulty} and may behave arbitrarily (\emph{Byzantine} faults~\cite{ByzantineGenerals}).
The faulty validators form the set $\Pi_f$, and the remaining \emph{honest} validators, which follow the protocol, form the set $\Pi_h$.
Honest validators do not know which validators are faulty.

Validators communicate over an \emph{asynchronous} network with reliable delivery~\cite{cachin2011introduction}.
Messages may be delayed by any finite amount but are never lost.
\cref{sec:real-time} adds bounds on message delays.
Every message is signed by its sender, and no validator can forge the signature of an honest validator.
Faulty validators therefore cannot impersonate honest ones, and any party, inside or outside the system, can check who sent a message.

A \emph{quorum} is a set of validators whose votes suffice to decide for the whole system.
We let $\mathcal{Q}$ be the set of all quorums.
We assume that $\mathcal{Q}$ has three properties: (i)~any two quorums intersect in an honest validator, (ii)~adding validators to a quorum yields a quorum, and (iii)~the honest validators form a quorum.
The \emph{classical} quorums are the sets of at least $n - f$ validators~\cite{cachin2011introduction}, which satisfy (i)--(iii) since $f < n/3$.
A \emph{quorum certificate} for a message $m$ contains, for some quorum $Q \in \mathcal{Q}$, a signed vote for $m$ from each validator in $Q$.

Time is divided into a sequence of \emph{epochs}, each composed of a fixed number of \emph{slots}.
In each slot, some validators, possibly none, are entitled to propose a \emph{block}, which contains a list of transactions and metadata describing a proposed state transition.

We model the blockchain as a tree of blocks whose root is the \emph{genesis block} $b_0$.
Each block has a \emph{parent} and a \emph{height}, its distance from $b_0$, and we write $b_h$ for a block at height $h$.
Following parents from any block leads back to $b_0$, whose parent is $b_0$ itself.
Since several proposers may extend the same block, the tree can \emph{fork}.
The finalized blocks form a chain from $b_0$ to the latest finalized block, called the \emph{canonical chain}, which contains exactly one block at each height up to the height of the latest finalized block.

\subsection{Block Lifecycle}\label{sec:block-lifecycle}

\begin{figure}[!htbp]
    \centering
    \centering
\begin{tikzpicture}[
  layer/.style={rectangle, rounded corners, minimum width={width("Block Production Layer")+2*\pgfkeysvalueof{/pgf/inner xsep}}, minimum height=0.8cm, text centered, draw=black},
  lbl/.style={text height=1.6ex, text depth=0.45ex},
  node distance=0.95cm
]

\node[layer, fill=red!20] (block) {Block Production Layer};
\node[layer, fill=blue!20, above=of block] (finality) {Finality Layer};
\node[layer, fill=green!20, above=of finality] (justification) {Justification Layer};

\draw[->, thick] ([xshift=-1.1cm]block.north) -- node[left, lbl]{proposed blocks} ([xshift=-1.1cm]finality.south);
\draw[->, thick] ([xshift=1.1cm]finality.south) --  node[right, lbl]{finalized blocks} ([xshift=1.1cm]block.north);
\draw[->, thick] ([xshift=-1.1cm]finality.north) -- node[left, lbl]{finalized blocks} ([xshift=-1.1cm]justification.south);

\draw[->, thick] ([xshift=1cm]block.east) node[right]{Production and Propagation} -- (block.east);
\draw[->, thick] ([xshift=1cm]finality.east) node[right]{BFT Consensus} -- (finality.east);
\draw[->, thick] ([xshift=1cm]justification.east) node[right]{Light Client Support} -- (justification.east);

\end{tikzpicture}
    \caption{The life cycle of a block across the three layers.}
    \label{fig:block-lifecycle}
\end{figure}
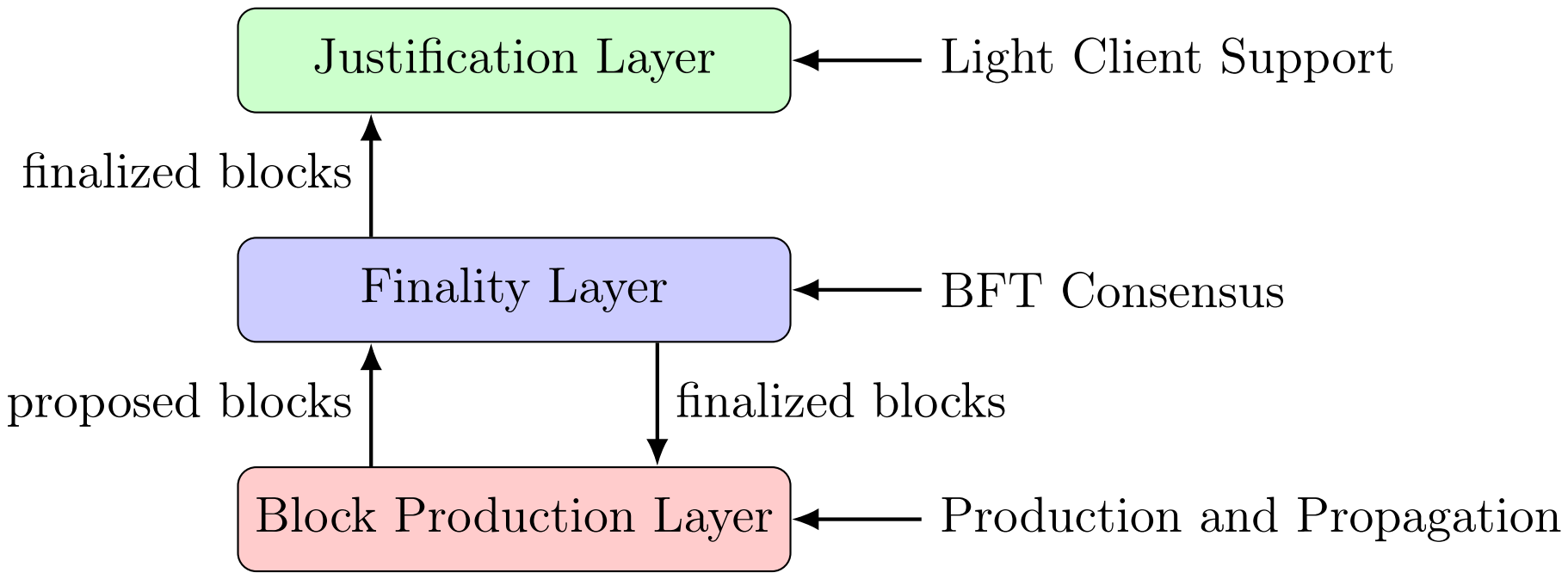

We adopt Polkadot's block lifecycle model~\cite{polkadot-overview,polkadot-grandpa-spec}, which divides the blockchain architecture into three distinct layers:
\begin{enumerate}[label=(\arabic*)]
    \item The \emph{block production layer} proposes and propagates blocks.
    \item The \emph{finality layer} finalizes blocks, so that honest validators agree on one canonical chain.
    \item The \emph{justification layer} produces succinct proofs of finality.
\end{enumerate}
The layers operate largely independently but are coupled through a few dependencies.
Block production extends the canonical chain, the finality layer finalizes proposed blocks, and the justification layer justifies finalized blocks.
\cref{fig:block-lifecycle} illustrates these dependencies.

\begin{figure}[!htbp]
    \centering
    \begin{tikzpicture}[
    block/.style={rectangle, rounded corners, minimum width=1.1cm, minimum height=0.7cm, draw=black},
    justified/.style={fill=green!20}, 
    maybejustified/.style={fill=blue!20, path picture={\fill[green!20] (path picture bounding box.south west) rectangle (path picture bounding box.north);}},
    finalized/.style={fill=blue!20},  
    proposed/.style={fill=red!20},    
    label/.style={font=\normalsize, below=0.3333em, inner sep=0pt},
    arrow/.style={->, line width=0.8pt, draw=black!70, line cap=round}
]

\node[block, justified] (b0) at (0.0, 0) {$b_0$};
\node[block, maybejustified] (b1) at (1.45, 0) {$b_1$};
\node[block, justified] (b2) at (2.9, 0) {$b_2$};
\node[block, finalized] (b3) at (4.35, 0) {$b_3$};
\node[block, finalized] (b4) at (5.8, 0) {$b_4$};
\node[block, finalized] (b5) at (7.25, 0) {$b_5$};
\node[block, finalized] (b6) at (8.7, 0) {$b_6$};
\node[block, proposed] (b7) at (10.15, 0) {$b_7$};
\node[block, proposed] (b8) at (11.6, 0) {$b_8$};
\node[block, proposed] (b9) at (13.05, 0) {$b_9$};

\foreach \i in {0,...,8} {
    \draw[arrow, <-] (b\i) -- (b\the\numexpr\i+1\relax);
}

\draw[arrow, <-] (b2.south) -- ++(0,-0.4) node[label] {$J$ (highest justified)};
\draw[arrow, <-] (b6.south) -- ++(0,-0.4) node[label] {$F$ (highest finalized)};
\draw[arrow, <-] (b9.south) -- ++(0,-0.4) node[label] {Head};

\draw[thick,decorate,decoration={brace,amplitude=7pt}] 
  ([yshift= 2pt] b3.north west) -- ([yshift= 2pt] b6.north east) 
  node[midway, above=8pt] {Justification Layer};

\draw[thick,decorate,decoration={brace,amplitude=7pt}] 
  ([yshift= 2pt] b7.north west) -- ([yshift= 2pt] b9.north east) 
  node[midway, above=8pt] {Finality Layer};

\path (-0.75,0) (14.35,0);

\end{tikzpicture}
    \caption{Validator $v$'s view of the blockchain.}
    \label{fig:mental-model}
\end{figure}
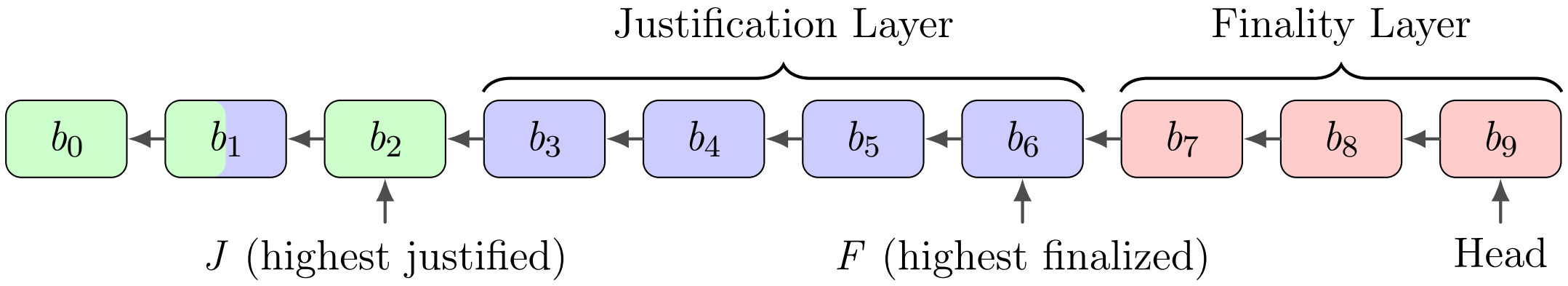

An alternative way to visualize the interaction between the layers---one that more closely reflects how the protocols operate in practice---is shown in \cref{fig:mental-model}.
The figure shows the head of the chain, the highest finalized block $F$, and the highest justified block $J$, as an honest validator $v$ sees them.
These blocks mark how far block production, finality, and justification have come.
Justification never gets ahead of finality, and finality never gets ahead of block production.
The resulting separation between the layers determines which blocks $v$ can vote for in the justification and finality layers, and which block $v$ would extend if selected as a proposer, as \cref{ex:mental-model} shows.
Since network delays may give validators different views of the chain, another validator may have a different $J$, $F$, and head.
For simplicity, the figure shows no forks, which can branch off at any height.

\begin{exa}\label[exa]{ex:mental-model}
    Suppose validator $v$ has the view illustrated in \cref{fig:mental-model}, with $J = b_2$ and $F = b_6$.
    Justified blocks are shown in green, finalized blocks in blue, and proposed blocks in red.
    The justification layer need not justify every finalized block.
    For example, $b_1$, drawn half green and half blue, may or may not be justified.
    In this view of the blockchain, $v$ may vote in the justification layer only for the blocks in the interval $(J, F]$, namely $b_3$ to $b_6$.
    In the finality layer, $v$ may vote only for blocks that descend from $F$, namely $b_7$, $b_8$, and $b_9$.
    If $v$ were selected as a proposer, it would extend the latest block in its view, namely $b_9$.
\end{exa}

\noindent
Not every light client protocol builds on finalized blocks.
Polkadot's justification layer receives finalized blocks from the finality layer, as \cref{fig:block-lifecycle} shows, but the light client protocol of Ethereum~\cite{buterin2014next}, introduced with its Altair fork~\cite{altair}, operates directly on the block production layer.
It uses a periodically rotating subset of the validators, called a \emph{sync committee}, which collectively votes on the head of the chain; in \cref{fig:mental-model}, this corresponds to voting for the head block $b_9$ instead of a finalized block $b_6$.

Depending on the system, the layers may share the validator set $\Pi$ or have different validators.
For example, Polkadot uses a unified staked validator set~\cite{polkadot-overview,polkadot-grandpa-spec}, so the justification layer inherits the security and trust assumptions of the underlying layers.
In the remainder of this article, we consider only the validators of the justification layer and assume that the block production and finality layers operate correctly.

\subsection{The Need for a Justification Layer}\label{sec:need-justification-layer}

Although light clients can follow the finality layer directly, the consensus protocol of the finality layer is designed for well-provisioned validators that participate in consensus and re-execute transactions.
The protocol prioritizes fast finality, large validator sets, and low message complexity.
Light clients, by contrast, have limited compute and bandwidth and typically download only block headers, which creates a fundamental mismatch~\cite{10.1007/978-3-031-18283-9_31}.

Even when downloading only block headers, light clients must verify proofs of finality, and the cost of this verification depends on the structure of the consensus protocol.
In such protocols, finality is established through quorum certificates produced during voting phases.
Broadly, consensus protocols fall into two categories:
(i) Protocols with distinct vote types across phases~\cite{buchman2019latestgossipbftconsensus,stewart2020grandpabyzantinefinalitygadget}.
Here, finality is determined by a dedicated final-phase certificate, so a light client needs to verify only that certificate.
(ii) Protocols with a single, pipelined vote type~\cite{buterin2019casperfriendlyfinalitygadget,10.1145/3293611.3331591}.
In these systems, finality emerges from a sequence of consecutive certificates, typically two or three, requiring a light client to verify certificates for the target block and up to two of its descendant blocks.

Finality protocols also differ in granularity.
Some finalize blocks individually~\cite{buchman2019latestgossipbftconsensus}, while others finalize several blocks at once~\cite{buterin2019casperfriendlyfinalitygadget,stewart2020grandpabyzantinefinalitygadget}.
This affects how much data light clients must process to remain synchronized.
In all cases, light clients must either download every finalized header---checking the hash links between headers and the certificates that establish finality---or rely on validators to supply succinct ancestry proofs.

One might think a justification layer is simply a checkpointing mechanism, but the two serve different purposes and operate differently.
Checkpointing, as in PBFT~\cite{castro2002pbft}, is mainly used for \emph{garbage collection} and \emph{node synchronization}, allowing nodes to prune history or bootstrap from a snapshot.
Checkpoint certificates are thus used by the nodes that run the protocol, whereas the proofs of a justification layer are used by light clients, which take no part in consensus and must be able to verify each proof on its own.
Checkpointing typically occurs at fixed intervals and only needs to complete eventually.
In contrast, the justification layer runs continuously and is time-sensitive.
Blocks should be justified soon after they are finalized, so that light clients do not follow a stale view of the canonical chain.

In essence, a justification layer should (1) let light clients verify and follow the canonical chain; (2) impose little computation and communication overhead on the validators that run it; (3) provide succinct proofs, typically quorum certificates with aggregatable or threshold signatures such as BLS~\cite{boneh2004short,cryptoeprint:2018/483}; and (4) let light clients verify ancestry between justified blocks through commitment structures such as Merkle Mountain Ranges, which support efficient inclusion proofs and incremental updates~\cite{flyclient,mmr-original}.
This article focuses on goals (1) and (2); goals (3) and (4) concern how the proofs are signed and linked, which we abstract away.
For goal (1), light clients must follow changes to the validator set.
We therefore verify that the mandatory blocks that carry these changes are justified in order and that every honest validator eventually accepts their justification proofs (\cref{sec:verification}).
Goals (1) and (2) also pull in opposite directions.
Light clients need blocks to be justified soon after they are finalized, whereas validators reduce their overhead by voting for only some of the finalized blocks.
We study whether the lag of the justification layer behind the finality layer stays bounded under such voting (\cref{sec:real-time}).


\section{\textsc{Beefy} Overview}\label{sec:beefy}

In this section, we describe justification proofs and mandatory blocks (\cref{sec:proofs-mandatory}), round selection (\cref{sec:rounds-state}), and the handling of divergent validator views (\cref{sec:differencing-view}).
We then show that Polkadot's informal specification of \textsc{Beefy} admits a deadlock (\cref{sec:deadlock}).

\textsc{Beefy} is a justification layer protocol that supports light clients and cross-chain bridging by providing succinct proofs of finalized blocks, enabling secure and efficient tracking of the canonical chain.
Built on top of the finality layer, it operates only on the canonical chain and therefore has a fork-free view of the blockchain, avoiding consensus complexities such as fork resolution and equivocation handling.
Honest validators thus vote only for finalized blocks, but faulty validators may vote for any proposed block, including blocks outside the canonical chain, or not vote at all.

\subsection{Justification Proofs and Mandatory Blocks}\label{sec:proofs-mandatory}

A \emph{justification proof} for a block $b$ is a quorum certificate for $b$.
Unlike a consensus protocol, \textsc{Beefy} does not decide which of several competing blocks becomes final, since the finality layer has already done so.
It therefore suffices to have a single quorum certificate for $b$ itself.
We call a block $b$ \emph{justified}, written $\mathit{Justified}(b)$, iff it is finalized and has a justification proof, which holds iff the validators that have voted for $b$ form a quorum:
\begin{equation}\label{eq:justified}
    \mathit{Justified}(b) \triangleq \mathit{Finalized}(b) \wedge \{ v \in \Pi \mid \mathit{Voted}(v, b) \} \in \mathcal{Q},
\end{equation}
where $\mathit{Finalized}(b)$ holds iff $b$ is finalized, and $\mathit{Voted}(v, b)$ iff validator $v$ has voted for $b$.

Since honest validators vote only for finalized blocks and at most $f$ validators are faulty, $f + 1$ signatures would suffice for safety, as at least one of them must come from an honest validator.
\textsc{Beefy} nevertheless requires $n - f$ signatures, because justification proofs are also used by a probabilistic sampling protocol for cross-chain bridging.
To reduce verification costs, this protocol checks fewer than $f$ randomly selected signatures.
Since more than half of the $n - f$ signatures are from honest validators, at least one of the selected signatures is highly likely to be honest~\cite{beefy}.

At a high level, \textsc{Beefy} works as follows.
The validators generate justification proofs in \emph{rounds}, where each round is the attempt to generate a proof for one particular finalized block.
Since no two finalized blocks have the same height, we identify each round with the height of its block, so round $i$ refers to the finalized block $b_i$.
We write $F$ and $J$ for the highest finalized and the highest justified block of an honest validator.
Whenever $F$ or $J$ advances, the validator runs the \emph{round selection algorithm} (\cref{sec:rounds-state}).
The algorithm returns either \textsf{no vote} or a round $r \in (\hJ,\hF]$, where we write $h_b$ for the height of a block $b$.
Since the finalized blocks form a chain, we write intervals of finalized blocks like intervals of heights, so that, for example, $(a, c]$ is the set of finalized blocks $b$ with $h_b \in (h_a, h_c]$.
If a round is returned, the validator votes for the finalized block $b_r$.
A validator may learn of several finalized blocks at once---for instance when the finality layer finalizes several blocks together---and its $F$ then advances by several heights; it runs the round selection algorithm once, for the new $F$.
A validator can also advance its $J$ by several heights to a block $b$, but the blocks in the interval $(J, b)$ need not be justified, since the proof of $b$ certifies only $b$.

Validator set changes are handled by the underlying layers.
At the start of each epoch, the validator set $\Pi$ may be replaced by a new set $\Pi'$.
The first finalized block of each epoch must include $\Pi'$ and a cryptographic commitment to it, denoted $C(\Pi')$.
We call such blocks \emph{mandatory}.
If the first block proposed in a new epoch omits $\Pi'$ or $C(\Pi')$, it is invalid and thus never finalized.
The responsibility to produce the mandatory block then passes to the next block proposer.
This repeats until a mandatory block is finalized.

Mandatory blocks let light clients follow the changes of the validator set.
A mandatory block $b$ carries $\Pi'$, but a light client can switch from $\Pi$ to $\Pi'$ only after verifying the justification proof of $b$ against $\Pi$, so $b$ must be justified by $\Pi$.
Once $b$ is justified, validators can safely update from $\Pi$ to $\Pi'$ and verify later proofs against $\Pi'$.
In general, the proof of each mandatory block is signed by the set that the previous one carries, so a light client can verify these proofs only one after another, and mandatory blocks must be justified in order.

To accept the proofs of mandatory blocks in order, an honest validator $v$ maintains a \emph{current mandatory block} $E$, initially $b_0$, and the set $\M$ of mandatory blocks whose proofs $v$ has accepted, initially $\{b_0\}$.
We say that $E$ is \emph{locally justified at $v$} iff $E \in \M$.
Until $E$ is locally justified at $v$, validator $v$ accepts only the proof of $E$, and only if $E \in (J, F]$.
Afterwards, $v$ accepts the proof of a block $b$ only if $b \in (J, F]$ and $b$ lies in the epoch of $E$.
Once $E$ is locally justified at $v$ and $F$ lies in a later epoch than $E$, validator $v$ moves on to the next mandatory block, which becomes its new $E$.
Validator $v$ stores the proofs of the mandatory blocks in $\M$ to share them with light clients and other validators.

\begin{figure}[!htbp]
    \centering
    \begin{tikzpicture}[
    block/.style={draw, rectangle, rounded corners, minimum width=1.1cm, minimum height=0.7cm, align=center},
    justified/.style={fill=green!20},
    finalized/.style={fill=blue!20},
    mandatory/.style={line width=1.6pt},
    epoch/.style={fill=gray!12, rounded corners=4pt},
    epochlabel/.style={font=\normalsize},
    carries/.style={font=\normalsize},
    brace/.style={thick, decorate, decoration={brace, amplitude=6pt}}
]

\fill[epoch] (-0.75,-1.5) rectangle (3.575,0.5);
\fill[epoch] (3.675,-1.5) rectangle (7.925,0.5);
\fill[epoch] (8.025,-1.5) rectangle (12.275,0.5);
\fill[epoch] (12.375,-1.5) rectangle (14.35,0.5);
\node[epochlabel] at (1.45,-1.2)  {epoch $0$};
\node[epochlabel] at (5.8,-1.2)   {epoch $1$};
\node[epochlabel] at (10.15,-1.2) {epoch $2$};
\node[epochlabel] at (13.36,-1.2) {epoch $3$};

\node[block, justified, mandatory] (b0) at (0.0,0)   {$b_0$};
\node[block, finalized]            (b1) at (1.45,0)  {$b_1$};
\node[block, finalized]            (b2) at (2.9,0)   {$b_2$};
\node[block, justified, mandatory] (b3) at (4.35,0)  {$b_3$};
\node[block, finalized]            (b4) at (5.8,0)   {$b_4$};
\node[block, finalized]            (b5) at (7.25,0)  {$b_5$};
\node[block, justified, mandatory] (b6) at (8.7,0)   {$b_6$};
\node[block, finalized]            (b7) at (10.15,0) {$b_7$};
\node[block, finalized]            (b8) at (11.6,0)  {$b_8$};
\node[block, justified, mandatory] (b9) at (13.05,0) {$b_9$};

\foreach \child/\parent in {b1/b0,b2/b1,b3/b2,b4/b3,b5/b4,b6/b5,b7/b6,b8/b7,b9/b8}
    \draw[->, thick] (\child.west) -- (\parent.east);

\node[anchor=east, inner xsep=1pt] (more) at (14.25,0) {$\cdots$};
\draw[->, thick] (more.west) -- (b9.east);

\node[carries] at (0.0,-0.68)   {$\Pi$};
\node[carries] at (4.35,-0.68)  {$\Pi'$};
\node[carries] at (8.7,-0.68)   {$\Pi''$};
\node[carries] at (13.05,-0.68) {$\Pi'''$};

\draw[brace] ([yshift=2pt] b0.north west) -- ([yshift=2pt] b3.north east)
    node[midway, above=6pt] {$\Pi$};
\draw[brace] ([yshift=2pt] b4.north west) -- ([yshift=2pt] b6.north east)
    node[midway, above=6pt] {$\Pi'$};
\draw[brace] ([yshift=2pt] b7.north west) -- ([yshift=2pt] b9.north east)
    node[midway, above=6pt] {$\Pi''$};

\path (-0.75,0) (14.35,0);

\end{tikzpicture}
    \caption{Mandatory blocks and validator sets in four epochs. The braces mark the blocks that each validator set is responsible for justifying.}
    \label{fig:mandatory-blocks}
\end{figure}
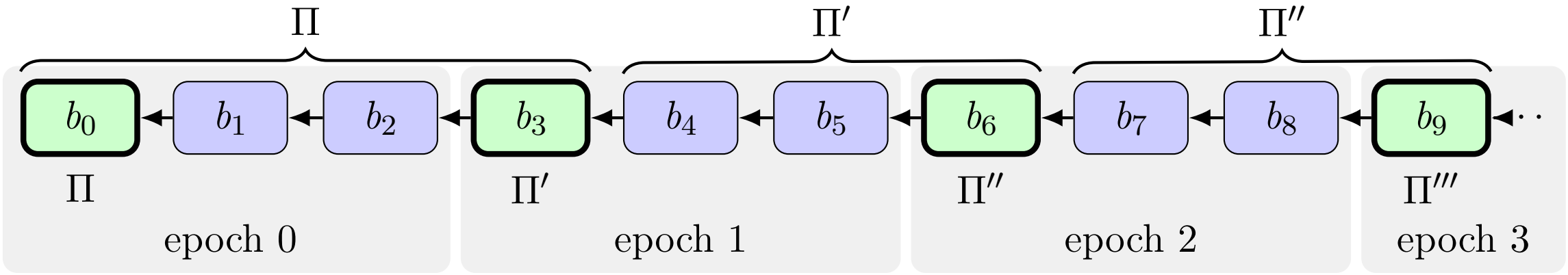

For example, \cref{fig:mandatory-blocks} shows four epochs, whose mandatory blocks $b_0$, $b_3$, $b_6$, and $b_9$, drawn with thick borders, include the epochs' validator sets $\Pi$, $\Pi'$, $\Pi''$, and $\Pi'''$.
A validator $v$ whose current mandatory block $E = b_3$ is locally justified at $v$ accepts proofs of blocks in epoch~1 until it receives the finalized block $b_6$, the mandatory block of epoch~2.
Once $v$ receives $b_6$, it updates $E$ to $b_6$ and accepts only the proof of $b_6$; after accepting that proof, $v$ accepts proofs of blocks in epoch~2.
The same steps repeat in every later epoch.

\subsection{Round Selection}\label{sec:rounds-state}

Justifying every finalized block would make every validator vote for every block, although light clients can verify the blocks between two justified blocks through ancestry proofs (\cref{sec:need-justification-layer}).
To keep the overhead low, validators therefore vote only for some finalized blocks, and the round selection algorithm decides which.
The algorithm has two goals, (i) that every mandatory block at or below a justified block is justified, so mandatory blocks are justified in order, and (ii) that justification keeps up with finalization~\cite{beefy}.
For (i), the algorithm makes a validator $v$ vote for its current mandatory block $E$ until $E$ is locally justified at $v$.
Once $E$ is locally justified at $v$ and $F$ lies in a later epoch than $E$, $v$ votes for the mandatory block of the next epoch, which becomes its new $E$.
So $v$ never votes above a mandatory block whose justification proof it has not accepted.
For (ii), if $E$ is locally justified at $v$ and $F$ lies in the epoch of $E$, $v$ bases its vote on the distance $d = \hF - \hJ$.
If $d = 0$, $v$ does not vote.
If $d > 0$, $v$ computes the round $\hJ + \mathit{jump}(d)$ by a \emph{power-of-two jump}, where $\mathit{jump}(d)$ is $1$ if $d = 1$, and otherwise the largest power of two less than $d$:
\begin{equation}\label{eq:jump}
    \mathit{jump}(d) \triangleq
    \begin{cases}
        1 & \text{if } d = 1, \\
        \max \{ 2^i \mid i \in \mathbb{N} \wedge 2^i < d \} & \text{if } d > 1.
    \end{cases}
\end{equation}
Hence $\mathit{jump}(d) \geq d/2$, so the block that $v$ votes for lies at least halfway from $J$ to $F$.

\begin{exa}\label[exa]{ex:round-selection}
    Consider an honest validator $v$ with $J = F = b_0$, and suppose that all blocks lie in epoch $0$, so that $v$ always computes its round by the power-of-two jump~\eqref{eq:jump}.
    Validator $v$ receives the finalized blocks $b_1, b_2, b_3, \ldots$ one at a time but accepts no justification proof, so $J = b_0$ throughout.
    Validator $v$ computes round $1$ when $F$ is $b_1$ or $b_2$, round $2$ when $F$ is $b_3$ or $b_4$, round $4$ when $F$ is one of $b_5$ to $b_8$, and so on.
    \cref{fig:round-selection-example} groups the blocks by these rounds, with each round shown above its group.
    In general, if $d$ lies in the \emph{window} $(\ell, 2\ell]$ of a power of two $\ell$, such as $(2, 4]$ or $(4, 8]$, then $\mathit{jump}(d) = \ell$, and $v$ computes round $\hJ + \ell$.
    From one window to the next, the round doubles, and so does the length of the window.
    For $b_1$, the distance $d = 1$ lies in no window, and $v$ computes round $1$, since $\mathit{jump}(1) = 1$, so the group of round $1$ contains $b_1$ as well as $b_2$.
    \begin{figure}[!htbp]
        \centering
        \begin{tikzpicture}[
    block/.style={draw, rectangle, rounded corners, minimum width=1.1cm, minimum height=0.7cm, align=center},
    justified/.style={fill=green!20},
    finalized/.style={fill=blue!20},
    brace/.style={thick, decorate, decoration={brace, amplitude=6pt}}
]

\node[block, justified] (b0) at (0.0,0)   {$b_0$};
\node[block, finalized] (b1) at (1.45,0)  {$b_1$};
\node[block, finalized] (b2) at (2.9,0)   {$b_2$};
\node[block, finalized] (b3) at (4.35,0)  {$b_3$};
\node[block, finalized] (b4) at (5.8,0)   {$b_4$};
\node[block, finalized] (b5) at (7.25,0)  {$b_5$};
\node[block, finalized] (b6) at (8.7,0)   {$b_6$};
\node[block, finalized] (b7) at (10.15,0) {$b_7$};
\node[block, finalized] (b8) at (11.6,0)  {$b_8$};
\node[block, finalized] (b9) at (13.05,0) {$b_9$};

\foreach \child/\parent in {b1/b0,b2/b1,b3/b2,b4/b3,b5/b4,b6/b5,b7/b6,b8/b7,b9/b8}
    \draw[->, thick] (\child.west) -- (\parent.east);

\node[anchor=east, inner xsep=1pt] (more) at (14.25,0) {$\cdots$};
\draw[->, thick] (more.west) -- (b9.east);

\draw[brace] ([yshift=2pt] b1.north west) -- ([yshift=2pt] b2.north east)
    node[midway, above=6pt] {$1$};
\draw[brace] ([yshift=2pt] b3.north west) -- ([yshift=2pt] b4.north east)
    node[midway, above=6pt] {$2$};
\draw[brace] ([yshift=2pt] b5.north west) -- ([yshift=2pt] b8.north east)
    node[midway, above=6pt] {$4$};
\draw[brace] ([yshift=2pt] b9.north west) -- ([yshift=2pt] b9.north west -| more.east)
    node[midway, above=6pt] {$8$};

\path (-0.75,0) (14.35,0);

\end{tikzpicture}
        \caption{Rounds computed by the power-of-two jump in \cref{ex:round-selection}.}
        \label{fig:round-selection-example}
    \end{figure}
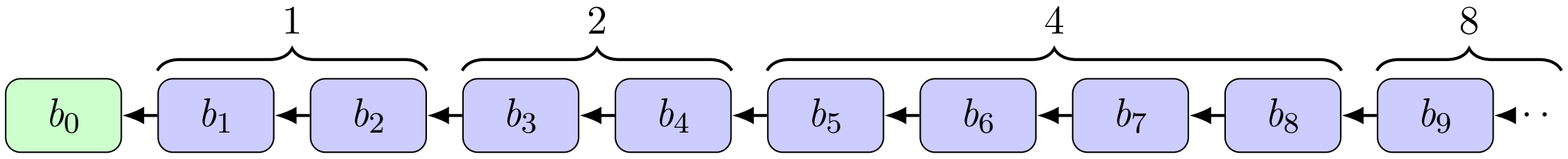
\end{exa}

\noindent
Validators compute rounds deterministically with \cref{alg:round-selection}, which combines goals (i) and (ii) and is based on the round selection of Polkadot's informal specification~\cite{polkadot-grandpa-spec}.
The algorithm takes as inputs the validator's highest justified block $J$, highest finalized block $F$, current mandatory block $E$, and the set $\M$ of mandatory blocks whose proofs the validator has accepted.
For the power-of-two jump, the algorithm uses $\powertwo{\lfloor (d + 1)/2 \rfloor}$ with $d = \hF - \hJ$, where $\powertwo{x}$ is the smallest power of two at least $x$.\footnote{Polkadot's implementation also bounds the jump below by $8$ (\texttt{min\_block\_delta}), so that rounds start less often.
Neither \cref{alg:round-selection} nor our specification has this bound.}
This expression equals $\mathit{jump}(d)$ for every $d \geq 1$~(\tlaproof{Beefy_proofs.tla}{575}), but computes it directly instead of taking the maximum over all powers of two less than $d$.
We write $\mathit{epoch}[b]$ for the number of the epoch of a block $b$.
If $\mathit{epoch}[F] > \mathit{epoch}[E]$, the helper $\mathit{NextMandatory}(F, E)$ returns the first mandatory block in $(E, F]$.
If also $E \in \M$, the validator votes for this block, which becomes its new $E$.
\begin{algorithm}
\caption{Round Selection\label{alg:round-selection}}
\begin{algorithmic}
    \Function{SelectRound}{$J, F, E,\M$} \Comment{$\hJ$, $\hF$, $\hE$ are the heights of $J$, $F$, $E$}
        \If{$E \in \M \wedge \mathit{epoch}[F] > \mathit{epoch}[E]$}
            \State $E \gets \mathit{NextMandatory}(F, E)$ \Comment{move on to the next mandatory block}
        \EndIf
        \If{$\hJ = \hF$}
            \State \textbf{return} \textsf{no vote}
        \EndIf
        \If{$E \notin \M$} \Comment{proof of $E$ not accepted}
            \State $r \gets \hE$ \Comment{force current mandatory block}
        \Else
            \State $r \gets \hJ + \powertwo{\lfloor (\hF - \hJ + 1)/2 \rfloor}$ \Comment{$\powertwo{x}$ smallest power of two $\geq x$}
        \EndIf
        \State \textbf{return} $r$
    \EndFunction
\end{algorithmic}
\end{algorithm}

\subsection{Handling Divergent Validator Views}\label{sec:differencing-view}

Network delays may give honest validators different values of $J$ and $F$, so they may compute different rounds.
We call the rounds above $\hJ$ in which a validator has voted its \emph{active rounds}.
Polkadot's informal specification~\cite{polkadot-grandpa-spec} restricts a validator to at most one active round, which can lead to a deadlock, as we show in \cref{sec:deadlock}.
We therefore depart from the informal specification and follow Polkadot's implementation~\cite{polkadot-sdk}, in which validators can have multiple active rounds.

Each validator maintains its active rounds in a local set $\A$.
Unlike the implementation, we let a validator vote in a round even if $\A$ contains a higher round.
For instance, a validator with $J = b_3$ and $F = b_8$ votes in round~$7$.
Once $J$ later advances to $b_4$, the validator also votes in round~$6$, although $\A$ still contains round~$7$.

For a block to be justified, the validators of a quorum must vote in a common round.
Despite their different views, honest validators compute a common round in these cases:
\begin{enumerate}[label=(\roman*)]
    \item They have the same $J$, $F$, and $E$, and hence agree on whether $E \in \M$, so \cref{alg:round-selection} returns the same round for all of them.
    \item They have the same current mandatory block $E$, and $E \notin \M$ for each of them, so the round selection algorithm returns round $\hE$.
    \item They have the same $J$; for each of them, $E \in \M$ and $F$ lies in the epoch of $E$; and their distances $d$ lie in the same window, such as $(4, 8]$ in \cref{ex:round-selection}, so they compute the same round.
    \item They hold different $J$, but their jumps lead to the same round, as in \cref{ex:case-4}.
\end{enumerate}

\begin{exa}\label[exa]{ex:case-4}
    Let $\Pi = \{v_0, v_1, v_2, v_3\}$, where $v_3$ is faulty, and let all blocks lie in epoch $0$.
    Suppose that $v_0$, $v_1$, and $v_2$ at some point have $J = F = b_0$, $b_2$, and $b_3$, respectively, and from then on receive every later finalized block one at a time but accept no justification proof.
    For each honest validator, \cref{tab:views} shows the round it computes when $F$ becomes each of $b_1$ to $b_{12}$, and its resulting active rounds.
    In particular, all three honest validators compute round $4$, as shaded in \cref{tab:views}.
    Since the honest validators form a quorum, they can produce a justification proof for $b_4$, even though their highest justified blocks $b_0$, $b_2$, and $b_3$ differ.
    \begin{table}[!htbp]
        \centering
        \caption{Rounds computed by each validator as $F$ advances, and its active rounds.}
        \setlength{\tabcolsep}{4pt}
        \newcommand{\roundcell}{\cellcolor{black!12}}
        \newcommand{\roundentry}[1]{{\setlength{\fboxsep}{1.2pt}\colorbox{black!12}{$#1$}}}
        \begin{tabular}{cc*{12}{c}l}
            \toprule
            & & \multicolumn{12}{c}{Round computed when $F$ becomes} & \\
            \cmidrule(lr){3-14}
            Validator & $J$ & $b_1$ & $b_2$ & $b_3$ & $b_4$ & $b_5$ & $b_6$ & $b_7$ & $b_8$ & $b_9$ & $b_{10}$ & $b_{11}$ & $b_{12}$ & Active rounds ($\A$) \\
            \midrule
            $v_0$ & $b_0$ & $1$ & $1$ & $2$ & $2$ & \roundcell$4$ & \roundcell$4$ & \roundcell$4$ & \roundcell$4$ & $8$ & $8$ & $8$ & $8$ & $\{1, 2, \roundentry{4}, 8, \dots \}$ \\
            $v_1$ & $b_2$ & -- & -- & $3$ & $3$ & \roundcell$4$ & \roundcell$4$ & $6$ & $6$ & $6$ & $6$ & $10$ & $10$ & $\{3, \roundentry{4}, 6, 10, \dots \}$ \\
            $v_2$ & $b_3$ & -- & -- & -- & \roundcell$4$ & \roundcell$4$ & $5$ & $5$ & $7$ & $7$ & $7$ & $7$ & $11$ & $\{\roundentry{4}, 5, 7, 11, \dots \}$ \\
            \bottomrule
        \end{tabular}
        \label{tab:views}
    \end{table}
\end{exa}

\subsection{Deadlock in the Informal Specification}\label{sec:deadlock}

In Polkadot's informal specification, an honest validator has $|\A| \leq 1$, since it runs the round selection algorithm again only once its active round $r$ has ended in its view, which removes $r$ from $\A$.
Round $r$ ends once the validator has accepted the justification proof of any block above $J$.
If $b_r$ is a mandatory block, only the proof of $b_r$ itself ends round $r$.
A \emph{deadlock}, as in \cref{ex:deadlock}, is a state in which the honest validators alone can justify no further block, although blocks can still be proposed and finalized.

\begin{exa}\label[exa]{ex:deadlock}
    Let $\Pi = \{v_0, v_1, v_2, v_3\}$, where $v_3$ is faulty, and let all blocks lie in epoch $0$.
    Initially, every honest validator has $J = F = b_0$, and $b_0$ has a vote from all validators.
    The blocks $b_1$ to $b_5$ are finalized, forming the chain $b_0 \leftarrow b_1 \leftarrow \cdots \leftarrow b_5$.
    The honest validators then take the following steps:
    \begin{enumerate}[label=(\roman*)]
        \item $v_0$ receives $b_1$; with $d = 1$, $v_0$ computes round $1$ and votes for $b_1$.
        \item $v_1$ receives $b_3$; with $d = 3$, the jump is $2$, so $v_1$ computes round $2$ and votes for $b_2$.
        \item $v_2$ receives $b_5$; with $d = 5$, the jump is $4$, so $v_2$ computes round $4$ and votes for $b_4$.
        \item $v_0$ and $v_1$ receive $b_5$, but their rounds have not ended, so they compute no new round.
    \end{enumerate}
    In the resulting state, every honest validator has $J = b_0$ and $F = b_5$.
    The blocks $b_1$, $b_2$, and $b_4$ have one honest vote each, and a vote of $v_3$ would give each of them at most two, so no block other than $b_0$ is justified, whatever $v_3$ does.
    An honest validator votes again only once its round has ended, which requires a block other than $b_0$ to be justified, so the honest validators alone cannot justify any further block.
    Blocks can still be finalized, but $b_5$ and every later block get no votes from honest validators, so the resulting state is a deadlock.
    \cref{fig:deadlock} shows this state after further blocks are finalized.
    The braces above the chain show the honest voters of each block, and the brace below it spans the blocks that can be the $F$ of an honest validator.
    TLC confirms this deadlock for seven blocks~(\tlaproof{MC_BeefySingleRound.tla}{88}).
    With multiple active rounds, $v_0$ and $v_1$ compute round $4$ when they receive $b_5$ in step (iv), and vote for $b_4$.
    Then $b_4$ has the votes of all three honest validators and is justified, so no deadlock occurs.
    \begin{figure}[!htbp]
        \centering
        \begin{tikzpicture}[
    block/.style={rectangle, rounded corners, minimum width=1.1cm, minimum height=0.7cm, draw=black},
    justified/.style={fill=green!20},
    finalized/.style={fill=blue!20},
    label/.style={font=\normalsize, below=0.3333em, inner sep=0pt},
    arrow/.style={->, line width=0.8pt, draw=black!70, line cap=round},
    brace/.style={thick, decorate, decoration={brace, amplitude=6pt}}
]

\node[block, justified] (b0) at (0.0, 0) {$b_0$};
\foreach \i/\x in {1/1.45,2/2.9,3/4.35,4/5.8,5/7.25,6/8.7,7/10.15,8/11.6,9/13.05}
    \node[block, finalized] (b\i) at (\x, 0) {$b_\i$};

\foreach \i in {0,...,8}
    \draw[arrow, <-] (b\i) -- (b\the\numexpr\i+1\relax);

\node[anchor=east, inner xsep=1pt] (more) at (14.25,0) {$\cdots$};
\draw[arrow, <-] (b9.east) -- (more.west);

\foreach \from/\to/\voters in {b0/b0/$\Pi$, b1/b1/{$\{v_0\}$}, b2/b2/{$\{v_1\}$}, b3/b3/$\emptyset$, b4/b4/{$\{v_2\}$}}
    \draw[brace] ([yshift=2pt] \from.north west) -- ([yshift=2pt] \to.north east)
        node[midway, above=6pt] {\voters};
\draw[brace] ([yshift=2pt] b5.north west) -- ([yshift=2pt] b9.north west -| more.east)
    node[midway, above=6pt] {$\emptyset$};

\draw[arrow, <-] (b0.south) -- ++(0,-0.4) node[label] (J) {$J$};
\draw[brace] ([yshift=-2pt] b9.south west -| more.east) -- ([yshift=-2pt] b5.south west)
    coordinate[midway] (Fbrace);
\node[font=\normalsize, inner sep=0pt, anchor=north] at (Fbrace |- J.north) {$F$};

\path (-0.75,0) (14.35,0);

\end{tikzpicture}
        \caption{The deadlock of \cref{ex:deadlock}, which persists as more blocks are finalized.}
        \label{fig:deadlock}
    \end{figure}
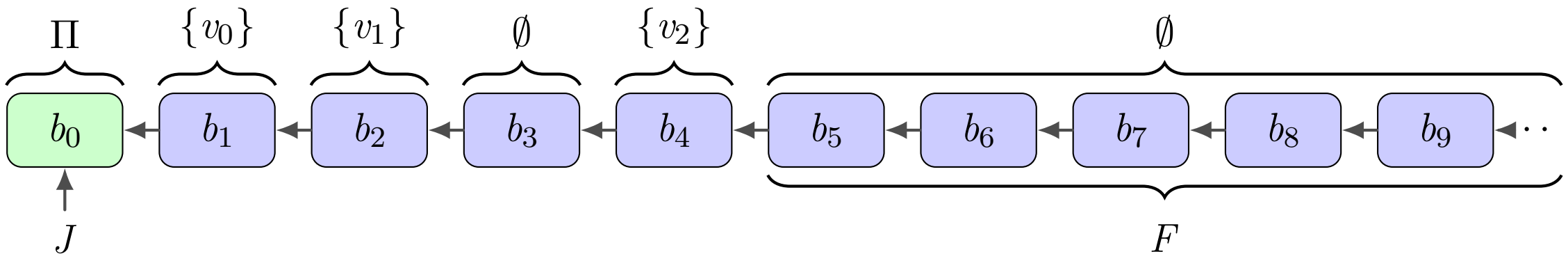
\end{exa}

\noindent
We found this deadlock with TLC, while model-checking an earlier specification that followed the informal specification closely.
We discussed the deadlock with the Web3 Foundation,\footnote{The third author was previously affiliated with Web3 Foundation Research.} which confirmed that the deadlock is a bug in the informal specification and does not occur in the implementation.


\section{Specification}\label{sec:specification}

In this section, we present our TLA$^+$ specification of \textsc{Beefy}, which formalizes the protocol of \cref{sec:beefy}.
We list our modeling abstractions (\cref{sec:abstractions}), present the structure of the specification (\cref{sec:spec-structure}), and describe its six actions (\cref{sec:actions}) and fairness (\cref{sec:fairness}).

\subsection{Modeling Abstractions}\label{sec:abstractions}

To focus on the core behavior of \textsc{Beefy} and avoid unnecessary implementation details, we make four abstractions in our specification.

(i) In a deployed system, validators exchange blocks and votes over the network, and each keeps a local copy of the blockchain.
We instead keep a global set of all proposed blocks and a global set $\mathcal{V}$ of all sent votes, from which nothing is ever removed~\cite{science-of-concurrent-programs}.
A validator can therefore receive a finalized block or a vote at any time after it appears, which models arbitrary message delays.
An honest validator receives a finalized block by advancing $F$ to that block.
Once $\mathit{Justified}(b)$ holds, the validator can accept the justification proof of $b$ by advancing $J$ to $b$.
Unlike in Paxos~\cite{lamport2011byzantizing}, where the chosen value can depend on which quorum of messages a process receives, validators use votes only to check $\mathit{Justified}(b)$, and the votes that justify $b$ are all for $b$, so receiving them at once is without loss of generality.

(ii) We abstract away the protocols of the block production and finality layers and keep only their guarantees.
The block production layer may propose any number of blocks at any time, or none at all, each as a child of any proposed block, so blocks can form forks.
The finality layer finalizes only a child of the highest finalized block, so finalized blocks form the canonical chain, with one finalized block per height.

(iii) In a concrete program, an epoch typically consists of a fixed number of slots, and the epoch of a block is computed from its slot.
We abstract slots away and instead give each block an epoch number, no smaller than that of its parent.
This accommodates epochs without blocks and fixes no epoch length.
Each block is thus described only by its height, parent, epoch, and whether it is proposed or finalized.

(iv) We assume a fixed validator set that does not change over time, even across epoch boundaries.
Mandatory blocks therefore carry no validator set updates.
Modeling validator set changes would require formalizing the handover from $\Pi$ to $\Pi'$ described in \cref{sec:proofs-mandatory}.

\subsection{Structure of the Specification}\label{sec:spec-structure}

A TLA$^+$ specification describes a state machine.
A \emph{state} assigns a value to every variable, and an execution of the state machine is represented by a \emph{behavior} $\sigma_0 \rightarrow \sigma_1 \rightarrow \cdots$, an infinite sequence of states.
A \emph{step} ${\sigma_i \rightarrow \sigma_{i+1}}$ is a pair of successive states.
We specify \textsc{Beefy} by a temporal formula $\mathit{Spec}$, which is satisfied by exactly those behaviors that represent possible executions of \textsc{Beefy}.
It has the standard form of a TLA$^+$ specification~\cite{tla+}
\begin{equation}\label{eq:tla-specification}
    \mathit{Spec} \triangleq \mathit{Init} \wedge \square [\mathit{Next}]_{vars} \wedge L.
\end{equation}
The \emph{initial predicate} $\mathit{Init}$ is a \emph{state predicate}, which is true or false of a state, and $\mathit{Spec}$ requires it to be true of the first state.
The \emph{next-state action} $\mathit{Next}$ is an \emph{action}, which is true or false of a step, and $\square[\mathit{Next}]_{vars}$ requires every step either to satisfy $\mathit{Next}$ or to be a \emph{stuttering step}, which leaves the tuple $vars$ of all variables unchanged.
The \emph{fairness condition} $L$ asserts that certain steps eventually occur (\cref{sec:fairness}).
A \emph{reachable} state is a state of some behavior of $\mathit{Spec}$.

\begin{figure}[!htbp]
    \tlasnippetSpec
    \caption{Structure of our TLA$^+$ specification of \textsc{Beefy}, with the type invariant $\mathit{TypeOK}$.}
    \label{fig:spec-overview}
\end{figure}

\cref{fig:spec-overview} shows the structure of our specification, which we describe from top to bottom.
The constants are the sets $\Pi_h$ and $\Pi_f$ of honest and faulty validators, the set $\mathcal{Q}$ of quorums, and a nonempty set $\mathcal{B}$ of blocks, which may be infinite.
The assumptions require $\Pi_h$ and $\Pi_f$ to be disjoint, $\Pi_h$ to be finite, and $\mathcal{Q}$ to have the properties of \cref{sec:assumptions}.
The variables $height$, $parent$, $epoch$, and $status$ describe the blocks, where $status[b]$ changes from $\strlit{None}$ to $\strlit{Proposed}$ when $b$ is proposed and from $\strlit{Proposed}$ to $\strlit{Finalized}$ when $b$ is finalized.
The variable $\mathcal{V}$ is the set of all votes cast.
The local state of each honest validator $v$ is held in $J[v]$, $F[v]$, $E[v]$, $\M[v]$, $\A[v]$, and the \emph{control state} $pc[v]$; faulty validators behave arbitrarily, so $\mathit{Spec}$ has no variables for them.
Following the notation of \cref{sec:beefy}, $J[v]$, $F[v]$, and $E[v]$ are the highest justified block, the highest finalized block, and the current mandatory block of $v$.
Similarly, $\M[v]$ is the set of mandatory blocks whose justification proofs $v$ has accepted, and $\A[v]$ is the set of active rounds of $v$, the rounds above the height of $J[v]$ in which $v$ has voted.
To save space, the figure writes $J, F, E = e$ for $J = e \land F = e \land E = e$, and similarly for~$\in$.
Initially, the genesis block $b_0$ is the only proposed block, and it is both finalized and justified, since every validator has voted for it.
Every honest validator starts at control point $\strlit{Receive}$ with $b_0$ as its highest justified, highest finalized, and current mandatory block, has accepted only the justification proof of $b_0$, and has no active rounds.
\cref{sec:actions,sec:fairness} describe the actions of $\mathit{Next}$ and the fairness conditions of $L$.

The type invariant $\mathit{TypeOK}$ at the end of \cref{fig:spec-overview} is an \emph{invariant} of $\mathit{Spec}$, a state predicate that is true in every reachable state.
Since TLA$^+$ is untyped, no compiler checks it, so we prove it in \cref{sec:safety-proof}.

\subsection{Next-State Actions}\label{sec:actions}

Following a common approach in TLA$^+$~\cite{tla+}, we divide the six actions of $\mathit{Next}$ into those of the \emph{environment} and those of the \emph{system}.
The environment is the part of the world whose behavior we assume, and the system is the part whose behavior we design.
For \textsc{Beefy}, the environment consists of the block production and finality layers, and the system is the justification layer.
The environment actions $\mathit{Propose}$ and $\mathit{Finalize}$ thus capture what \textsc{Beefy} assumes of the layers below it, and the system actions $\mathit{ReceiveFinalized}$, $\mathit{ReceiveJustified}$, $\mathit{CastVote}$, and $\mathit{FaultyVote}$ capture what its validators do.
\cref{fig:spec-overview} reflects this division by defining $\mathit{Next}$ as $\mathit{Environment} \lor \mathit{System}$, and we define the environment actions in \cref{sec:env-actions} and the system actions in \cref{sec:sys-actions}.

In the action figures below, for any variable $y$ of $\mathit{Spec}$, the unprimed $y$ denotes its value in the current state of a step, and the primed $y'$ its value in the next state.
If $y$ is a function, then $y' = [y \;\textsc{except}\; ![x] = e]$ states that in the next state, $y$ maps $x$ to $e$ and keeps its current value at every other element of its domain, and inside $e$, the symbol $@$ stands for the current value $y[x]$.
For example, a $\mathit{CastVote}(v)$ step that casts a vote sets $\A'$ to $[\A \;\textsc{except}\; ![v] = @ \cup \{r\}]$, which adds the round $r$ to the active rounds of $v$ and leaves those of the other validators unchanged.
As in \cref{sec:beefy}, we write $h_b$ for $\mathit{height}[b]$, and in the rest of this article, we also write $\hJ[v]$, $\hF[v]$, and $\hE[v]$ for $\mathit{height}[J[v]]$, $\mathit{height}[F[v]]$, and $\mathit{height}[E[v]]$ of an honest validator $v$.

\subsubsection{Environment Actions.}\label{sec:env-actions}
The action $\mathit{Propose}(b, p, e)$ in \cref{fig:environment} represents the block production layer proposing a new block $b$ with parent $p$ in epoch $e$, and we use it to show how to read the action figures.
Its first three conjuncts contain no primed variables, so they are conditions on the current state.
The action can take a step $s \rightarrow t$ iff $s$ satisfies these three conditions, and the action is then called \emph{enabled} in $s$.
The remaining conjuncts describe how the variables change from $s$ to $t$, and the last one, $\textsc{unchanged}\;\langle\ldots\rangle$, leaves every variable that the action does not mention unchanged; the figures omit the list of these variables.
Here $\mathit{Proposed}(b)$ holds iff the status of $b$ is $\strlit{Proposed}$ or $\strlit{Finalized}$.
Since $p$ can be any proposed block, the proposed blocks may fork.

The action $\mathit{Finalize}(b)$ in \cref{fig:environment} represents the finality layer finalizing a proposed block $b$, where $\mathit{Finalized}(b)$ holds iff the status of $b$ is $\strlit{Finalized}$.
It requires the parent of $b$ to be finalized and $b$ to be higher than every finalized block, so $b$ is a child of the latest finalized block.
Each $\mathit{Finalize}$ step therefore extends the canonical chain, the single chain of finalized blocks from $b_0$, by one block.

\begin{figure}[!htbp]
    \tlasnippetEnvironment
    \caption{TLA$^+$ specification of the environment actions $\mathit{Propose}$ and $\mathit{Finalize}$.}
    \label{fig:environment}
\end{figure}

\subsubsection{System Actions.}\label{sec:sys-actions}
An honest validator $v$ alternates between two \emph{control points}, which its control state $pc[v]$ records.
At $\strlit{Receive}$, $v$ can take either of the receive actions $\mathit{ReceiveFinalized}$ and $\mathit{ReceiveJustified}$, which moves $v$ to $\strlit{Vote}$.
At $\strlit{Vote}$, $v$ can only take the action $\mathit{CastVote}$, which returns $v$ to $\strlit{Receive}$ whether or not $v$ votes.

\begin{figure}[!htbp]
    \centering
    \input{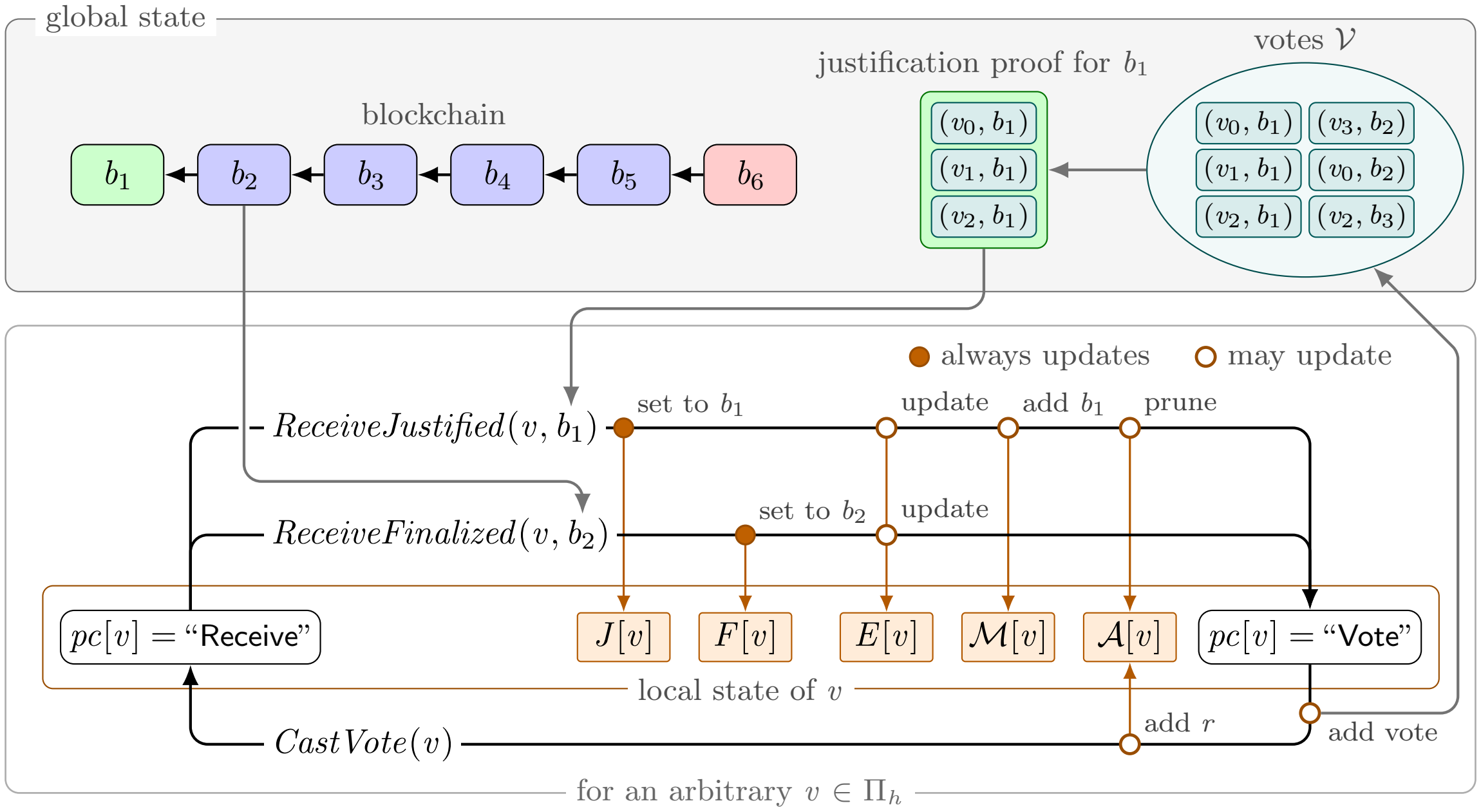}
    \caption{The control points of an honest validator $v$ and the state that its actions update.}
    \label{fig:pc-state-machine}
\end{figure}

\cref{fig:pc-state-machine} illustrates the two control points of $v$, together with the variables updated by $\mathit{ReceiveFinalized}$, $\mathit{ReceiveJustified}$, and $\mathit{CastVote}$.
The upper box shows part of the global state, a segment of the blockchain and some votes in $\mathcal{V}$.
The blocks $b_1$ to $b_5$ are finalized, and $b_6$ is only proposed.
Of these blocks, only $b_1$ has a justification proof in $\mathcal{V}$ and is thus justified.
The lower box shows the local state of $v$, with the two control points at its ends and its other variables between them.
A filled dot on the arrow of an action marks a variable that the action always updates, and a hollow dot one that it may update.
For example, every $\mathit{ReceiveJustified}(v, b)$ step sets $J[v]$ to $b$, but only one with $b = E[v]$ adds $b$ to $\M[v]$.

The action $\mathit{ReceiveFinalized}(v, b)$ in \cref{fig:receive} represents $v$ receiving a finalized block $b$ above $F[v]$, which becomes the new $F[v]$.
Along with $b$, $v$ receives every finalized block between $F[v]$ and $b$.
At $\strlit{Receive}$, the action is enabled whenever a finalized block lies above $F[v]$, so $v$ can always catch up with the canonical chain.

The action $\mathit{ReceiveJustified}(v, b)$ in \cref{fig:receive} represents $v$ accepting the justification proof of a block $b$ above $J[v]$ and no higher than $F[v]$, and $b$ becomes the new $J[v]$.
It also makes $v$ accept the proofs of mandatory blocks in order.
While $E[v]$ is not in $\M[v]$, $v$ accepts only the proof of $E[v]$, and doing so adds $E[v]$ to $\M[v]$.
Afterwards, $v$ accepts only the proofs of blocks in the epoch of $E[v]$, until $E[v]$ advances to the next mandatory block.

\begin{figure}[!htbp]
    \tlasnippetReceive
    \caption{TLA$^+$ specification of the receive actions $\mathit{ReceiveFinalized}$ and $\mathit{ReceiveJustified}$.}
    \label{fig:receive}
\end{figure}

As described in \cref{sec:proofs-mandatory}, $v$ updates $E[v]$ to the next mandatory block once $E[v]$ is locally justified at $v$ and $v$ has received a finalized block of a later epoch.
Either receive action can make the two conditions hold, so both actions check them with $\mathit{updateCurrentMandatory}(v, j, g)$ of \cref{fig:predicates}, where $j$ and $g$ are $J[v]'$ and $F[v]'$, respectively.
The first condition holds iff $E[v]$ is $j$ or in $\M[v]$, and the second iff $g$ lies in a later epoch than $E[v]$.
The case $E[v] = j$ covers a step in which $v$ accepts the proof of $E[v]$, since $\M[v]$ then contains $E[v]$ only in the next state.
The new $E[v]$ is then $\mathit{MandatoryAfter}(E[v], g)$, the lowest finalized block in an epoch after that of $E[v]$, which exists since $g$ is such a block.
Unlike \cref{alg:round-selection}, $\mathit{CastVote}$ therefore need not look for the next mandatory block.

\begin{figure}[!htbp]
    \tlasnippetPredicates
    \caption{TLA$^+$ helper definitions for the receive actions.}
    \label{fig:predicates}
\end{figure}

The action $\mathit{CastVote}(v)$ in \cref{fig:castvote} represents $v$ computing a round $r$ and, if possible, voting in it.\footnote{The module defines $\mathit{CastVote}(v)$ as the disjunction of two actions, one for each case of the round selection, and \cref{fig:castvote} merges them into one action, which is equivalent if $\mathit{TypeOK}$ holds~(\tlaproof{Beefy_figures.tla}{43}).}
As in \cref{alg:round-selection}, $r$ is the height $\hE[v]$ of the current mandatory block until $v$ has accepted the proof of $E[v]$, and afterwards the round given by the power-of-two jump~\eqref{eq:jump}.
Where \cref{alg:round-selection} tests $E \notin \M$, $\mathit{CastVote}(v)$ tests $\hJ[v] < \hE[v]$.
The two tests are equivalent in every reachable state, since $E[v]$ is a mandatory block and $\M[v]$ holds exactly the mandatory blocks at or below $J[v]$, as the inductive invariant of \cref{sec:apalache} asserts.
If $r \leq \hF[v]$, the step adds a vote of $v$ for the finalized block at height $r$ to $\mathcal{V}$ and $r$ to the active rounds of $v$.
If $r > \hF[v]$, for instance when $\hJ[v] = \hF[v]$, $v$ casts no vote.

\begin{figure}[!htbp]
    \tlasnippetCastVote
    \caption{TLA$^+$ specification of the action $\mathit{CastVote}$.}
    \label{fig:castvote}
\end{figure}

The action $\mathit{FaultyVote}(v, b)$ represents a faulty validator $v$ adding a vote for any proposed block $b$ to $\mathcal{V}$, any number of times.
Faulty validators are not bound by the protocol, so they need no local state and may \emph{equivocate} by voting for several blocks at the same height.

\subsection{Fairness}\label{sec:fairness}

The formula $\mathit{Init} \wedge \square[\mathit{Next}]_{vars}$ describes which steps may occur, but since it allows a behavior to stutter forever, it never requires a step to occur.
To ensure progress, such as every mandatory block eventually being justified, the fairness condition $L$ asserts that certain actions eventually take a step if they are enabled often enough.
For an action $A$, \emph{weak fairness} $\mathrm{WF}_{vars}(A)$ asserts that a step of $A$ that changes $vars$ eventually occurs if such a step is enabled continuously from some point on, and \emph{strong fairness} $\mathrm{SF}_{vars}(A)$ asserts the same if such a step is enabled infinitely often.

As \cref{fig:spec-overview} shows, $L$ imposes weak fairness on the environment action $\mathit{Finalize}$ and on $\mathit{CastVote}$ and $\mathit{ReceiveFinalized}$, strong fairness on $\mathit{ReceiveJustified}$, and no fairness on $\mathit{Propose}$ or $\mathit{FaultyVote}$.
Block production may therefore stop, and faulty validators may stay silent forever.
Once $b$ is proposed and its parent is finalized, weak fairness of $\mathit{Finalize}(b)$ ensures that $b$ or a sibling of $b$ is eventually finalized.
Weak fairness suffices for $\mathit{CastVote}(v)$, since it stays enabled from the moment $v$ reaches control point $\strlit{Vote}$ until $v$ takes it.
The two receive actions are enabled only while $v$ is at control point $\strlit{Receive}$, and a step of either moves $v$ to $\strlit{Vote}$ and raises $\hF[v]$ or $\hJ[v]$.
Weak fairness still suffices for $\mathit{ReceiveFinalized}(v, b)$ with $b$ finalized.
Since $\hJ[v]$ never exceeds $\hF[v]$, $v$ takes only finitely many receive steps while $\hF[v] < h_b$, and it then stays at $\strlit{Receive}$ with $\mathit{ReceiveFinalized}(v, b)$ enabled.
Weak fairness is not enough for $\mathit{ReceiveJustified}(v, b)$, since $v$ may take a $\mathit{ReceiveFinalized}$ step every time it is at $\strlit{Receive}$.
\cref{ex:weak-fairness} shows that $v$ may then never accept the justification proof of its current mandatory block, and that strong fairness suffices to prevent this.

\begin{exa}\label[exa]{ex:weak-fairness}
    \cref{fig:fairness-timeline} shows why weak fairness of $\mathit{ReceiveJustified}$ is not enough.
    The current mandatory block $E[v]$ of $v$ is $b_2$, which is justified, but $v$ has not accepted its justification proof, so $J[v]$ is still $b_1$.
    Each time $v$ returns to $\strlit{Receive}$, it receives a higher finalized block instead of accepting the justification proof, in a $\mathit{ReceiveFinalized}$ step ($RF$), and then takes its $\mathit{CastVote}$ step ($CV$).
    So $\mathit{ReceiveJustified}(v, b_2)$, abbreviated $RJ(v, b_2)$, is enabled infinitely often but also disabled infinitely often.
    Weak fairness therefore does not force $v$ to eventually take an $RJ(v, b_2)$ step, whereas strong fairness does.
    Without that step, $v$ never votes for a block above $b_2$.
    Suppose that $\Pi = \{v_0, v_1, v_2, v_3\}$ with the classical quorums, that $v$ is $v_0$, and that $v_3$ is faulty and does not vote.
    Then the voters of a block form a quorum only if they include $v$, so no mandatory block above $b_2$ is ever justified.
    \begin{figure}[!htbp]
        \centering
%
%
%
\begin{tikzpicture}[
    block/.style={rectangle, rounded corners, minimum width=1.1cm, minimum height=0.7cm, draw=black},
    justified/.style={fill=green!20},
    finalized/.style={fill=blue!20},
    mandatory/.style={line width=1.6pt},
    seg/.style={draw=black, minimum height=0.62cm, inner sep=0pt, anchor=west, font=\small},
    recv/.style={seg, fill=blue!20},
    vote/.style={seg, fill=white},
    on/.style={seg, fill=green!20},
    off/.style={seg, fill=black!7},
    lbl/.style={anchor=east, inner sep=0pt},
    stp/.style={font=\small, inner sep=1.5pt},
    arrow/.style={->, line width=0.8pt, draw=black!70, line cap=round}
]

\node[block, justified, mandatory] (b0) at (0.0, 0) {$b_0$};
\node[block, justified] (b1) at (1.45, 0) {$b_1$};
\node[block, justified, mandatory] (b2) at (2.9, 0) {$b_2$};
\foreach \i in {3,...,9} {
    \node[block, finalized] (b\i) at (1.45*\i, 0) {$b_{\i}$};
}
\foreach \i in {0,...,8} {
    \draw[->, thick] (b\the\numexpr\i+1\relax.west) -- (b\i.east);
}
\node[anchor=east, inner sep=0pt] (more) at (14.25, 0) {$\cdots$};
\draw[->, thick] (more.west) -- (b9.east);
\node[below=0.3333em, inner sep=0pt] at (b1.south) {$J[v]$};
\node[below=0.3333em, inner sep=0pt] at (b2.south) {$E[v]$};

\def\rw{2.45}
\def\vw{1.9}
\def\xz{1.9}
\def\ypc{-1.75}
\def\yen{-2.6}
\def\ystp{-1.02}

\node[lbl] at (\xz-0.25, \ypc) {$pc[v]$};
\foreach \i in {0,1,2} {
    \pgfmathsetmacro{\x}{\xz+\i*(\rw+\vw)}
    \node[recv, minimum width=\rw cm] at (\x, \ypc) {$\strlit{Receive}$};
}
\foreach \i in {0,1} {
    \pgfmathsetmacro{\x}{\xz+\i*(\rw+\vw)}
    \node[vote, minimum width=\vw cm] at (\x+\rw, \ypc) {$\strlit{Vote}$};
}
\node[anchor=east, inner sep=0pt] at (14.25, \ypc) {$\cdots$};

\node[lbl] at (\xz-0.25, \yen) {$RJ(v, b_2)$};
\foreach \i in {0,1,2} {
    \pgfmathsetmacro{\x}{\xz+\i*(\rw+\vw)}
    \node[on, minimum width=\rw cm] at (\x, \yen) {enabled};
}
\foreach \i in {0,1} {
    \pgfmathsetmacro{\x}{\xz+\i*(\rw+\vw)}
    \node[off, minimum width=\vw cm] at (\x+\rw, \yen) {disabled};
}
\node[anchor=east, inner sep=0pt] at (14.25, \yen) {$\cdots$};

\foreach \b in {3,6,9} {
    \draw[arrow] (b\b.south) -- (b\b.south |- 0, \ypc+0.31);
    \node[stp, anchor=mid west] at (b\b.south |- 0, \ystp) {$RF$};
}
\foreach \i in {1,2} {
    \pgfmathsetmacro{\x}{\xz+\i*(\rw+\vw)}
    \node[stp, anchor=mid] (cv) at (\x, \ystp) {$CV$};
    \draw[densely dotted] (\x, \ypc+0.31) -- (cv.south);
}

\path (-0.75, 0) (14.35, 0);

\end{tikzpicture}%
        \caption{$\mathit{ReceiveJustified}(v, b_2)$ is enabled infinitely often but never taken.}
        \label{fig:fairness-timeline}
    \end{figure}
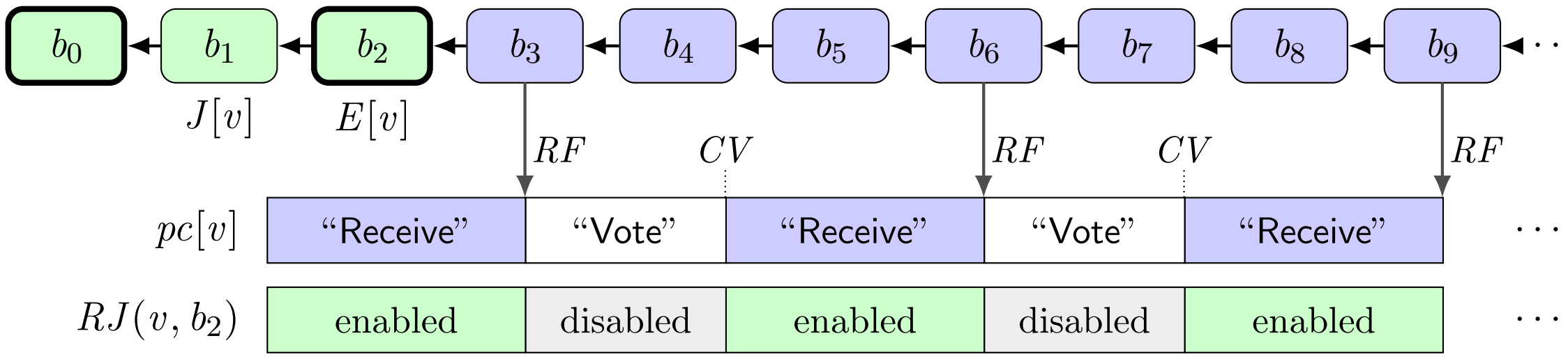
\end{exa}


\section{Verification}\label{sec:verification}

In this section, we formalize the \emph{safety} and \emph{liveness} properties~\cite{safety-liveness} of $\mathit{Spec}$ and verify them with three TLA$^+$ tools, the explicit-state model checker TLC~\cite{10.5555/646704.702012}, the bounded symbolic model checker Apalache~\cite{10.1145/3360549,otoni2026apalache}, and the proof system TLAPS~\cite{cousineau2012tlaproofs}.
Like $\mathit{Spec}$, a property is a temporal formula, and $\mathit{Spec}$ satisfies a property $\varphi$ iff $\varphi$ is true of every behavior of $\mathit{Spec}$, which means $\mathit{Spec} \Rightarrow \varphi$ is valid.
The theorems of this section therefore have the form $\mathit{Spec} \Rightarrow \varphi$.
We start by formalizing the properties (\cref{sec:properties}) and checking them on finite models of $\mathit{Spec}$ with TLC and Apalache, which find no violation (\cref{sec:model-checking}).
We then find an inductive invariant with the help of Apalache (\cref{sec:apalache}).
Finally, we prove with TLAPS that $\mathit{Spec}$ satisfies all the properties for all values of the constants that satisfy the assumptions of \cref{sec:spec-structure} (\crefrange{sec:safety-proof}{sec:liveness-proof}).

\subsection{Properties}\label{sec:properties}

Each of our five safety properties has the form $\square P$ for a state predicate $P$, so $\mathit{Spec}$ satisfies it iff $P$ is an invariant of $\mathit{Spec}$.
Of the predicates below, \Sref{1} and \Sref{2} are about votes, \Sref{3} about the environment, and \Sref{4} and \Sref{5} about mandatory blocks.
\begin{enumerate}[label=(S\arabic*), leftmargin=*]
    \item $\mathit{QuorumFinalized}$~(\tlaproof{Beefy_inductive.tla}{292}): every block whose voters form a quorum is finalized.
    \begin{equation}\label{eq:quorum-finalized}
        \forall b \in \mathcal{B} : \mathit{Voters}(b) \in \mathcal{Q} \Rightarrow \mathit{Finalized}(b)
    \end{equation}
    Here $\mathit{Voters}(b)$ is the set of validators with a vote for $b$ in $\mathcal{V}$.
    \item $\mathit{JustifiedAgreement}$~(\tlaproof{Beefy_inductive.tla}{300}): no two justified blocks have the same height.
    \begin{equation}\label{eq:justified-agreement}
        \forall b, c \in \mathcal{B} : \mathit{Justified}(b) \wedge \mathit{Justified}(c) \wedge h_b = h_c \Rightarrow b = c
    \end{equation}
    \item $\mathit{FinalizedChain}$~(\tlaproof{Beefy_inductive.tla}{313}): the parent of every finalized block $b$ of positive height is finalized and one height below $b$, and no two finalized blocks have the same height.
    Together, the two conjuncts make the finalized blocks a single chain.
    \begin{equation}\label{eq:finalized-chain-linked}
        \begin{aligned}
            & \wedge\ \forall b \in \mathcal{B} : \mathit{Finalized}(b) \wedge h_b > 0 \Rightarrow \mathit{Finalized}(\mathit{parent}[b]) \wedge h_{\mathit{parent}[b]} = h_b - 1 \\
            & \wedge\ \forall b, c \in \mathcal{B} : \mathit{Finalized}(b) \wedge \mathit{Finalized}(c) \wedge h_b = h_c \Rightarrow b = c
        \end{aligned}
    \end{equation}
\end{enumerate}

\noindent
The predicates \Sref{4} and \Sref{5} identify mandatory blocks with $\mathit{IsMandatory}(b)$, which holds iff $b$ is finalized and no finalized block of the same epoch as $b$ has a smaller height:
\begin{equation}\label{eq:is-mandatory}
    \mathit{IsMandatory}(b) \triangleq
    \begin{array}[t]{@{}c@{\ }l@{}}
        \wedge & \mathit{Finalized}(b) \\
        \wedge & \forall c \in \mathcal{B} : \mathit{Finalized}(c) \wedge \mathit{epoch}[c] = \mathit{epoch}[b] \Rightarrow h_b \leq h_c
    \end{array}
\end{equation}
\begin{enumerate}[label=(S\arabic*), leftmargin=*, resume]
    \item $\mathit{MandatoryBelowRounds}$~(\tlaproof{Beefy_inductive.tla}{329}): every honest validator has accepted the justification proof of every mandatory block below each of its active rounds.
    \begin{equation}\label{eq:active-round-mandatory}
        \forall v \in \Pi_h, r \in \A[v], c \in \mathcal{B} : \mathit{IsMandatory}(c) \wedge h_c < r \Rightarrow c \in \M[v]
    \end{equation}
    \item $\mathit{MandatoryInOrder}$~(\tlaproof{Beefy_inductive.tla}{341}): every mandatory block at or below a justified block is justified.
    \begin{equation}\label{eq:previous-mandatory-justified}
        \forall b, c \in \mathcal{B} : \mathit{Justified}(b) \wedge \mathit{IsMandatory}(c) \wedge h_c \leq h_b \Rightarrow \mathit{Justified}(c)
    \end{equation}
\end{enumerate}

\noindent
We write $\mathit{Safe}$~(\tlaproof{Beefy_inductive.tla}{354}) for the conjunction of \Sref{1}--\Sref{5}.

Each of our three liveness properties has the form $\forall b \in \mathcal{B} : P \leadsto Q$.
The formula $P \leadsto Q$ is read $P$ \emph{leads to} $Q$ and asserts that whenever $P$ is true, $Q$ is true then or later.
Formally, it is $\square(P \Rightarrow \lozenge Q)$, where $\lozenge Q$ asserts that $Q$ is true now or later.
Of the properties \ref{prop:finalization-progress}--\ref{prop:mandatory-accepted} below, \ref{prop:finalization-progress} is about the environment, and \ref{prop:mandatory-justified} and \ref{prop:mandatory-accepted} about mandatory blocks.
\begin{enumerate}[label=(L\arabic*), leftmargin=*]
    \item\label[pty]{prop:finalization-progress} $\mathit{FinalizationProgress}$~(\tlaproof{Beefy_liveness_proofs.tla}{679}): whenever a block $b$ is proposed and its parent is finalized, some block at the height of $b$ is eventually finalized.
    \begin{equation}\label{eq:finalization-progress}
        \forall b \in \mathcal{B} : \mathit{Proposed}(b) \wedge \mathit{Finalized}(\mathit{parent}[b]) \leadsto \exists c \in \mathcal{B} : \mathit{Finalized}(c) \wedge h_c = h_b
    \end{equation}
    \item\label[pty]{prop:mandatory-justified} $\mathit{MandatoryJustified}$~(\tlaproof{Beefy_liveness_proofs.tla}{35}): whenever a block $b$ is mandatory, $b$ is eventually justified.
    \begin{equation}\label{eq:mandatory-justified}
        \forall b \in \mathcal{B} : \mathit{IsMandatory}(b) \leadsto \mathit{Justified}(b)
    \end{equation}
    \item\label[pty]{prop:mandatory-accepted} $\mathit{MandatoryAccepted}$~(\tlaproof{Beefy_liveness_proofs.tla}{42}): whenever a block $b$ is mandatory and justified, eventually every honest validator has accepted the justification proof of $b$.
    \begin{equation}\label{eq:mandatory-received}
        \forall b \in \mathcal{B} : \mathit{IsMandatory}(b) \wedge \mathit{Justified}(b) \leadsto \forall v \in \Pi_h : b \in \M[v]
    \end{equation}
\end{enumerate}

\noindent
We state no analogue of~\ref{prop:mandatory-justified} for non-mandatory blocks, because under asynchrony no non-mandatory block need ever be justified.
\cref{ex:no-justification} describes a behavior in which no block above $b_0$ is ever justified.
In \cref{sec:real-time}, we explore how non-mandatory blocks are justified under synchrony, when message delays are bounded.

\begin{exa}\label[exa]{ex:no-justification}
    Suppose that all blocks lie in epoch $0$, that the faulty validators are silent, and that the honest validators are divided into two groups, $G_1$ and $G_2$, neither of which contains a quorum.
    Group $G_1$ receives only the finalized blocks at the heights $2^{2i+1}$ for $i \in \mathbb{N}$, namely $b_2$, $b_8$, $b_{32}, \ldots$, and $G_2$ only those at the heights $2^{2i+2}$, namely $b_4$, $b_{16}$, $b_{64}, \ldots$.
    A validator with $J = b_0$ that receives a block at height $2^m$ votes in round $2^{m-1}$, since $\mathit{jump}(2^m) = 2^{m-1}$ by~\eqref{eq:jump}.
    So $G_1$ votes only in the rounds $2^{2i}$ and $G_2$ only in the rounds $2^{2i+1}$.
    Since $2^{2i} \neq 2^{2j+1}$ for all $i, j \in \mathbb{N}$, no round gets the votes of both groups, and hence of a quorum, and thus no block above $b_0$ is ever justified.
\end{exa}

\subsection{Model Checking}\label{sec:model-checking}

Proving the properties of \cref{sec:properties} takes much effort, and before we try, we want to find obvious bugs in $\mathit{Spec}$ and to gain confidence that $\mathit{Spec}$ satisfies the properties.
We therefore first check them with the model checkers TLC and Apalache on \emph{models} of $\mathit{Spec}$, which give each constant a finite value.
TLC computes the reachable states of a model one at a time.
Apalache does not enumerate states but checks only the behaviors of at most $k$ steps, for a given $k$, by translating $\mathit{Spec}$ and the property into constraints for an SMT solver~\cite{biere1999symbolic}.
For a violated property, a model checker reports a \emph{counterexample}, a sequence of states that ends in a violating state or, for a liveness property, in a cycle.

We check safety and liveness in separate runs.
The \emph{safety runs} check $\mathit{Safe}$, and the \emph{liveness runs} check the properties \ref{prop:finalization-progress}--\ref{prop:mandatory-accepted}.
TLC's safety runs also check $\mathit{TypeOK}$, whereas Apalache requires type annotations and checks the types of $\mathit{Spec}$ itself.\footnote{Apalache does not support recursive functions, so we run it on a copy of $\mathit{Spec}$ with a non-recursive $\powertwo{x}$ that agrees with the recursive one for $x \leq 64$.}
We make liveness runs only with TLC, since Apalache has no built-in support for the fairness operators $\mathrm{WF}$ and $\mathrm{SF}$~\cite{apalache-features} (see \cref{sec:lessons-learned}).
Since TLC checks strong fairness far more slowly, its liveness runs use weak instead of strong fairness for $\mathit{ReceiveJustified}$.
Strong fairness implies weak fairness, so a property that holds in a model with weak fairness also holds in the same model with strong fairness.
Weak fairness also suffices in these models, since the behavior of \cref{ex:weak-fairness}, in which blocks are finalized forever, needs infinitely many blocks.

\cref{tab:tlc-runtime} shows the running times of TLC and Apalache on models in which $\Pi_h = \{v_0, v_1, v_2\}$ and $\Pi_f = \{v_3\}$, so that $n = 4$ and $f = 1$, and $\mathcal{Q}$ contains the sets of at least three validators.
The set $\mathcal{B}$ has three, four, or five blocks, and epochs range over $\{0, 1, 2\}$, which allows two changes of epoch, each with a mandatory block that a validator must not skip.
We used TLC~2.19 with 24 worker threads and Apalache~0.52.1 on an AMD Ryzen~9 5900X.
No run found a violation, but the liveness run of TLC for five blocks ran out of memory.

The liveness runs of TLC take about $6$ times as long as the safety runs for three blocks and about $10$ times as long for four, since TLC must keep the graph of all reachable states and search it for strongly connected components.
The number of distinct states that TLC reaches grows by a factor of about $100$ with each additional block, which illustrates the \emph{state-explosion problem}~\cite{clarke2012state-explosion}.
The column Faulty counts the \emph{faulty states}, the distinct states that TLC first reached by a vote of the faulty validator.
Faulty states make up a large part of the distinct states, since the faulty validator may vote for any proposed block.
The numbers of faulty states are approximate, because which step first reaches a state depends on the scheduling of the worker threads.

For the Apalache runs in \cref{tab:tlc-runtime}, we use a smaller bound $k$ for more blocks, since the SMT problem grows with every step~\cite{biere1999symbolic}, and so does the time to solve it.
In the runs with $\mathit{Init}$, the faulty validator may vote at every step, and Apalache must encode this possibility in each of the $k$ steps.
Following Konnov~\cite{konnov2024benor}, we also run Apalache with $\mathit{FaultyVote}$ removed from $\mathit{Next}$ and $\mathit{Init}$ replaced by $\mathit{FaultyInit}$, under which a run may start with any set of votes of the faulty validator already in $\mathcal{V}$, including votes for blocks that are never proposed.
These runs check every state that the runs with $\mathit{Init}$ check, and every violation they report is also a violation of $\mathit{Spec}$.
Faulty votes for blocks that are never proposed affect neither which actions are enabled nor $\mathit{Safe}$, and in a behavior of $\mathit{Spec}$, every other faulty vote can be cast right after its block is proposed.
Although these runs check more states than the runs with $\mathit{Init}$, they were faster.

\begin{table}[!htbp]
    \centering
    \caption{TLC and Apalache runs on models of $\mathit{Spec}$ with $|\mathcal{B}|$ blocks.}
    \setlength{\tabcolsep}{4.5pt}
    \begin{tabular}{cccccccc}
        \toprule
        & \multicolumn{4}{c}{TLC} & \multicolumn{3}{c}{Apalache (Safety)} \\
        \cmidrule(lr){2-5}\cmidrule(lr){6-8}
        $|\mathcal{B}|$ & Safety & Liveness & States & Faulty & $k$ & $\mathit{Init}$ & $\mathit{FaultyInit}$ \\
        \midrule
        $3$ & 3\,s & 17\,s & 61\,k & 22\,k (37\%) & $10$ & 10\,h 46\,min & 6\,h 53\,min \\
        $4$ & 4\,min 48\,s & 50\,min 31\,s & 6.5\,M & 3.1\,M (48\%) & $9$ & 15\,h 50\,min & 14\,h 33\,min \\
        $5$ & 12\,h 7\,min & -- & 688\,M & 393\,M (57\%) & $8$ & 12\,h 30\,min & 11\,h 5\,min \\
        \bottomrule
    \end{tabular}
    \label{tab:tlc-runtime}
\end{table}

\subsection{Finding an Inductive Invariant}\label{sec:apalache}

Model checking covers only small models of $\mathit{Spec}$, so a larger model may still have a reachable state in which $\mathit{Safe}$ is false.
To prove that $\mathit{Safe}$ is an invariant of $\mathit{Spec}$ for all values of the constants, we use the induction rule~(\textsc{Inv})~\cite{science-of-concurrent-programs} for state predicates $I$ and $P$.
\begin{equation}\label{eq:inv-rule}
    \inferrule*[right={\footnotesize(\textsc{Inv})}]{\text{\Idef{1}}~\mathit{Init} \Rightarrow I \\ \text{\Idef{2}}~I \wedge [\mathit{Next}]_{\mathit{vars}} \Rightarrow I' \\ \text{\Idef{3}}~I \Rightarrow P}{\mathit{Init} \wedge \square[\mathit{Next}]_{\mathit{vars}} \Rightarrow \square P}
\end{equation}
Premise~\Iref{1} asserts that $I$ holds in every initial state, and premise~\Iref{2} that every $[\mathit{Next}]_{\mathit{vars}}$ step starting in a state that satisfies $I$ ends in a state that satisfies $I$.
A state predicate $I$ that satisfies~\Iref{1} and~\Iref{2} is called an \emph{inductive invariant} of $\mathit{Spec}$.
By induction on the number of steps, $I$ then holds in every state of a behavior that satisfies $\mathit{Init} \wedge \square[\mathit{Next}]_{\mathit{vars}}$, and by~\Iref{3}, so does $P$.
Since $\mathit{Init}$ and $\square[\mathit{Next}]_{\mathit{vars}}$ are conjuncts of $\mathit{Spec}$, this gives $\mathit{Spec} \Rightarrow \square P$.
$\mathit{Safe}$ itself is not inductive, because a $[\mathit{Next}]_{\mathit{vars}}$ step can start in an unreachable state that satisfies $\mathit{Safe}$ and end in a state that does not.
We therefore look for an inductive invariant $I$ that implies $\mathit{Safe}$, so that rule~(\textsc{Inv}) with $\mathit{Safe}$ for $P$ gives $\mathit{Spec} \Rightarrow \square \mathit{Safe}$.

Such an $I$ is hard to find, so before we try to prove \Iref{1}--\Iref{3} for a candidate $I$ with TLAPS, we check \Iref{1}--\Iref{3} with Apalache on finite models of $\mathit{Spec}$~\cite{Konnov_2022}.
For each premise, Apalache either finds that it holds in the model or reports a counterexample.
A counterexample to~\Iref{1} is an initial state that does not satisfy $I$, which shows that $I$ or $\mathit{Spec}$ is wrong.
For~\Iref{2}, it is a step $s \rightarrow t$ in which $I$ is true in the current state $s$ but false in the next state $t$, called a \emph{counterexample to induction}, and for~\Iref{3}, it is a state $s$ that satisfies $I$ but not $\mathit{Safe}$.
For a counterexample to~\Iref{2} or~\Iref{3}, we strengthen $I$ to exclude $s$ if $s$ is unreachable, and otherwise correct $I$ or $\mathit{Spec}$, until Apalache finds no counterexample.

The resulting $I$, which we call $\mathit{IndInv}$~(\tlaproof{Beefy_inductive.tla}{181}), consists of the type invariant $\mathit{TypeOK}$ and thirteen structural invariants, which \cref{fig:indinv} lists with their labels.
\invref{C1} and~\invref{C2} are about the chain, \invref{V1}--\invref{V4} about $J$, $F$, $\A$, and the votes of an honest validator $v$, and \invref{M1}--\invref{M7} about how $v$ handles mandatory blocks.
\cref{tab:apalache-runtime} shows the Apalache runs that check \Iref{1}--\Iref{3} for $\mathit{IndInv}$ on models with four to six blocks and the other constants as in \cref{sec:model-checking}.
The runs for~\Iref{2} and~\Iref{3} start in an arbitrary state that satisfies $\mathit{IndInv}$, so each involves at most one step.
Yet by rule~(\textsc{Inv}), the three runs for a model show that $\mathit{Safe}$ holds in every reachable state of that model, whereas the earlier Apalache runs cover only the states reachable in at most $k$ steps.
For six blocks, the three runs take about 4\,h 38\,min in total, less than the safety run of TLC for five blocks in \cref{tab:tlc-runtime}.

\begin{figure}[!htbp]
    \input{images/indinv}
    \caption{The inductive invariant $\mathit{IndInv}$.}
    \label{fig:indinv}
\end{figure}

\begin{table}[!htbp]
    \centering
    \caption{Apalache runs for $\mathit{IndInv}$ with four to six blocks and three epochs.}
    \setlength{\tabcolsep}{12pt}
    \begin{tabular}{cccc}
        \toprule
        $|\mathcal{B}|$ & $\mathit{Init} \Rightarrow I$ & $I \wedge [\mathit{Next}]_{\mathit{vars}} \Rightarrow I'$ & $I \Rightarrow \mathit{Safe}$ \\
        \midrule
        $4$ & 8\,s & 4\,min 34\,s & 30\,s \\
        $5$ & 8\,s & 24\,min 31\,s & 8\,min 31\,s \\
        $6$ & 8\,s & 2\,h 19\,min & 2\,h 19\,min \\
        \bottomrule
    \end{tabular}
    \label{tab:apalache-runtime}
\end{table}

\subsection{Safety Proof}\label{sec:safety-proof}

We prove \Iref{1}--\Iref{3} for $\mathit{IndInv}$ with TLAPS for all values of the constants that satisfy the assumptions of \cref{sec:spec-structure}, with heights and epochs ranging over $\mathbb{N}$.
TLAPS checks proofs written in a hierarchical style~\cite{lamport2012proof}, in which the proof of each step is either a sequence of lower-level steps or a leaf proof, which only names the facts and definitions it uses.
TLAPS turns each leaf proof into a proof obligation and sends the obligation to backend provers, by default the SMT solver Z3~\cite{z3}, the tableau prover Zenon~\cite{zenon}, and Isabelle/TLA$^+$~\cite{chaudhuri2010tlaps,paulson1994isabelle} in this order, until one proves it or all fail.
For temporal formulas, a leaf proof instead names the prover LS4~\cite{suda2012ls4}.
We used TLAPS built from commit~\href{https://github.com/tlaplus/tlapm/commit/290e5f01c849f285b2ef9d6e119545dec750b76f}{\texttt{290e5f0}} of its source repository.

Premises~\Iref{1} $\mathit{Init} \Rightarrow \mathit{IndInv}$ and~\Iref{3} $\mathit{IndInv} \Rightarrow \mathit{Safe}$ contain no primed variables, so each is a claim about an arbitrary state.
\Iref{1} follows from the definitions of $\mathit{Init}$ and $\mathit{IndInv}$ and the assumptions of \cref{sec:spec-structure}, and for~\Iref{3}, each of \Sref{1}--\Sref{5} follows from a few conjuncts of $\mathit{IndInv}$.
Most of the safety proof concerns~\Iref{2}, $\mathit{IndInv} \wedge [\mathit{Next}]_{\mathit{vars}} \Rightarrow \mathit{IndInv}'$.
We prove a separate lemma $\mathit{IndInv} \wedge A \Rightarrow \mathit{IndInv}'$ for each action $A$ of $\mathit{Next}$, and in it a separate step $\mathit{IndInv} \wedge A \Rightarrow B'$ for each conjunct $B$ of $\mathit{IndInv}$, such as~\invref{C1}.
The hardest cases are the receive actions, which may advance $E[v]$ to the next mandatory block, and~\invref{M1}, \invref{M2}, \invref{M5}, and~\invref{M6} must then hold for $E[v]'$.
By rule~(\textsc{Inv}), \Iref{1} and~\Iref{2} show that $\mathit{IndInv}$ is an invariant of $\mathit{Spec}$~(\tlaproof{Beefy_proofs.tla}{1171}), and \Iref{1}--\Iref{3} give \cref{thm:safety}.

\begin{thm}[\tlaproof{Beefy_proofs.tla}{1310}]\label{thm:safety}
    $\mathit{Spec} \Rightarrow \square\mathit{Safe}$.
\end{thm}

\subsection{Proving Leads-To Properties}\label{sec:leadsto-rules}

The liveness properties \ref{prop:finalization-progress}--\ref{prop:mandatory-accepted} have the form $P \leadsto Q$, and the proof rules below derive such properties from a next-state action and fairness, without an initial predicate.
However, $\square[\mathit{Next}]_{\mathit{vars}} \wedge L$ does not imply these properties, since it allows a behavior to start in an unreachable state that satisfies $P$, from which $Q$ may never become true.
We therefore define $\mathit{LSpec} \triangleq \square\mathit{IndInv} \wedge \square[\mathit{Next}]_{\mathit{vars}} \wedge L$, under which a proof may assume $\mathit{IndInv}$ in every state.
Since $\square[\mathit{Next}]_{\mathit{vars}}$ and $L$ are conjuncts of $\mathit{Spec}$, and $\mathit{Spec} \Rightarrow \square\mathit{IndInv}$ by \cref{sec:safety-proof}, $\mathit{Spec}$ implies $\mathit{LSpec}$, so it suffices to prove that each liveness property follows from $\mathit{LSpec}$.

For these proofs, we use the rules~(\textsc{WF1}) and~(\textsc{SF1}) of the Temporal Logic of Actions~\cite{lamport1994temporal}, which derive a leads-to property from the weak or strong fairness of an action $A$.
In these rules, $P$ and $Q$ are state predicates, $N$ is an action, $G$ is a temporal formula, and $z$ is a tuple of state variables, which is $\mathit{vars}$ in our proofs.
The action $\langle A \rangle_z$ is $A \wedge (z' \neq z)$, whose steps are the non-stuttering $A$ steps, those that change at least one variable of $z$.
\begin{equation*}
    \inferrule*[right={\footnotesize(\textsc{WF1})}]{P \wedge [N]_z \Rightarrow (P' \vee Q') \hspace{0.9em} P \wedge \langle N \wedge A \rangle_z \Rightarrow Q' \hspace{0.9em} P \Rightarrow \textsc{enabled}\,\langle A \rangle_z}{\square[N]_z \wedge \mathrm{WF}_z(A) \Rightarrow (P \leadsto Q)}
\end{equation*}
The first premise of~(\textsc{WF1}) asserts that every $[N]_z$ step starting in a state that satisfies $P$ keeps $P$ true or makes $Q$ true, the second that every $\langle N \wedge A \rangle_z$ step starting in a state that satisfies $P$ makes $Q$ true, and the third that $\langle A \rangle_z$ is enabled in every state that satisfies $P$.
To see that the premises imply the conclusion, observe that once $P$ holds, it stays true until $Q$ holds, so $\langle A \rangle_z$ stays enabled, and weak fairness forces an $\langle A \rangle_z$ step, which makes $Q$ true.
When $\langle A \rangle_z$ is enabled only infinitely often while $P$ holds, as for $\mathit{ReceiveJustified}(v, b)$ (\cref{sec:fairness}), the third premise of~(\textsc{WF1}) fails, and we use~(\textsc{SF1}) instead.
\begin{equation*}
    \inferrule*[right={\footnotesize(\textsc{SF1})}]{P \wedge [N]_z \Rightarrow (P' \vee Q') \hspace{0.9em} P \wedge \langle N \wedge A \rangle_z \Rightarrow Q' \hspace{0.9em} \square P \wedge \square[N]_z \wedge \square G \Rightarrow \lozenge\textsc{enabled}\,\langle A \rangle_z}{\square[N]_z \wedge \mathrm{SF}_z(A) \wedge \square G \Rightarrow (P \leadsto Q)}
\end{equation*}
Rule~(\textsc{SF1}) has the first two premises of~(\textsc{WF1}), but its third premise asserts only that $\langle A \rangle_z$ is eventually enabled in every behavior that satisfies $\square P$, $\square[N]_z$, and $\square G$.
Often $\square P$ and $\square[N]_z$ alone do not ensure that $\langle A \rangle_z$ is eventually enabled, so $\square G$ adds the missing assumption, which typically follows from the fairness of other actions.
To see that the premises imply the conclusion, consider a behavior that satisfies $\square G$, in which $P$ holds at some point and $Q$ never becomes true afterwards.
By the first premise, $P$ then holds forever from that point on, so the third premise applies at every later point, and $\langle A \rangle_z$ is enabled infinitely often.
Strong fairness then forces an $\langle A \rangle_z$ step, which makes $Q$ true, so such a behavior cannot exist, and $Q$ eventually holds.
Since the conclusion also assumes $\square G$, using~(\textsc{SF1}) to prove $\mathit{LSpec} \Rightarrow (P \leadsto Q)$ requires a separate proof of $\mathit{LSpec} \Rightarrow \square G$.

In our proofs, we apply~(\textsc{SF1}) with $\mathit{ReceiveJustified}(v, b)$ substituted for $A$, for an honest validator $v$, and the third premise then needs $v$ to return to $\strlit{Receive}$, but $\square P$ and $\square[\mathit{Next}]_{\mathit{vars}}$ do not ensure this, since only weak fairness of $\mathit{CastVote}(v)$ forces $v$ to leave $\strlit{Vote}$.
We therefore substitute $\lozenge(pc[v] = \strlit{Receive})$ for $G$, so $\square G$ asserts that $v$ is at $\strlit{Receive}$ infinitely often.
Since $v$ is always at $\strlit{Receive}$ or at $\strlit{Vote}$, $\square G$ follows from ${pc[v] = \strlit{Vote}} \leadsto {pc[v] = \strlit{Receive}}$, which we prove by~(\textsc{WF1}) with $\mathit{CastVote}(v)$ substituted for $A$, since at $\strlit{Vote}$, $\mathit{CastVote}(v)$ is enabled, and a $\mathit{CastVote}(v)$ step returns $v$ to $\strlit{Receive}$.

Rules~(\textsc{WF1}) and~(\textsc{SF1}) give progress for one honest validator at a time, so they yield only properties of the form $\forall v \in \Pi_h : (P \leadsto Q(v))$, in which each honest validator eventually makes progress on its own.
\cref{prop:mandatory-accepted}, and a step in the proof of~\ref{prop:mandatory-justified}, instead require that $Q(v)$ eventually holds for all honest validators $v$ in the same state, which is the stronger form $P \leadsto (\forall v \in \Pi_h : Q(v))$.
The weaker form does not imply the stronger one, since for distinct honest validators $v$ and $w$, $Q(v)$ may become false again before $Q(w)$ becomes true.
The implication does hold if $\Pi_h$ is finite and every $Q(v)$ is \emph{stable}, meaning that it remains true once it holds.
Once $P$ holds, each $Q(v)$ then becomes true at some point and stays true, and from the last of these finitely many points on, all $Q(v)$ hold.
Rule~(\textsc{Compl}), a special case of the completion theorem of \textsc{Unity}~\cite{chandy1988parallel,paulson2000mechanizing}, states this for any set $S$:
\begin{equation*}
    \inferrule*[right={\footnotesize(\textsc{Compl})}]{\forall i \in S : (P \leadsto Q(i)) \hspace{0.9em} \forall i \in S : \square(Q(i) \Rightarrow \square Q(i)) \hspace{0.9em} \mathit{IsFiniteSet}(S)}{P \leadsto (\forall i \in S : Q(i))}
\end{equation*}
TLAPS has no such rule, so our proofs derive each application of~(\textsc{Compl}) by induction over the finite subsets of $\Pi_h$.

\subsection{Liveness Proof}\label{sec:liveness-proof}

We prove the liveness properties~\ref{prop:finalization-progress}--\ref{prop:mandatory-accepted} of \cref{sec:properties} in turn.
The first, $\mathit{FinalizationProgress}$~\ref{prop:finalization-progress}, is about the environment, so consider a block $b$ that is proposed and whose parent is finalized.
If a block at the height of $b$ is already finalized, \ref{prop:finalization-progress} holds trivially, so we consider only the case in which none is finalized yet.
Until then, $\mathit{Finalize}(b)$ stays enabled.
Its guard requires that $b$ is proposed, that its parent is finalized, and that every finalized block lies below $b$.
The first two stay true because no step removes a proposed or a finalized block, and the third because, by~\invref{C1}, a finalized block above $b$ would have a finalized ancestor at the height of $b$.
Since a $\mathit{Finalize}(b)$ step finalizes $b$, weak fairness of $\mathit{Finalize}(b)$ and rule~(\textsc{WF1}) ensure that some block at the height of $b$ is eventually finalized.
This gives the following theorem.

\begin{thm}[\tlaproof{Beefy_liveness_proofs.tla}{691}]\label{thm:finalization-progress}
    $\mathit{Spec} \Rightarrow \mathit{FinalizationProgress}$.
\end{thm}

\noindent
The other two properties, \ref{prop:mandatory-justified} and~\ref{prop:mandatory-accepted}, are about mandatory blocks.
Both follow from \cref{lem:catch-up} below, which asserts that, for every height $h$, once a block is finalized at height $h$, eventually every honest validator has accepted the justification proofs of all mandatory blocks of height at most $h$.
We write the property as $\forall h \in \mathbb{N} : \mathit{CatchUp}(h)$, where
\begin{equation}\label{eq:catch-up}
    \begin{aligned}
        & \mathit{CatchUp}(h) \triangleq (\exists b \in \mathcal{B} : \mathit{Finalized}(b) \wedge h_b = h) \leadsto \mathit{CaughtUp}(h) \\
        & \mathit{CaughtUp}(h) \triangleq \forall v \in \Pi_h, c \in \mathcal{B} : \mathit{IsMandatory}(c) \wedge h_c \leq h \Rightarrow c \in \M[v].
    \end{aligned}
\end{equation}

\begin{lem}[\tlaproof{Beefy_liveness_proofs.tla}{580}]\label[lem]{lem:catch-up}
    $\mathit{LSpec} \Rightarrow \forall h \in \mathbb{N} : \mathit{CatchUp}(h)$.
\end{lem}

\begin{proof}
We prove $\mathit{CatchUp}(h)$ for every $h \in \mathbb{N}$ by induction on $h$.
\begin{itemize}[label=$\triangleright$, leftmargin=1.5em]
    \item \emph{Base case.} Here $h = 0$.
    We assume that a block is finalized at height~$0$ and show that $\mathit{CaughtUp}(0)$ eventually holds.
    Let $v$ be an honest validator and $c$ a mandatory block with $h_c \leq 0$.
    Then $h_c \leq 0 \leq \hJ[v]$, and by~\invref{M3} of $\mathit{IndInv}$, $\M[v]$ contains every mandatory block at or below $J[v]$, so $c \in \M[v]$.
    Hence $\mathit{CaughtUp}(0)$ already holds.
    \item \emph{Inductive step.} Here $h = k + 1$, and the induction hypothesis is $\mathit{CatchUp}(k)$.
    We assume that a block $b$ is finalized at height $k + 1$ and show that $\mathit{CaughtUp}({k + 1})$ eventually holds.
    By~\invref{C1}, the parent of $b$ is finalized at height $k$, so by the induction hypothesis, $\mathit{CaughtUp}(k)$ eventually holds.
    Once $\mathit{CaughtUp}(k)$ holds, it remains true, since no block is removed from $\M[v]$ and every block finalized later is higher than $b$.
    It therefore suffices to show that $\mathit{CaughtUp}({k + 1})$ eventually holds from a state in which $\mathit{CaughtUp}(k)$ holds.

    By~\invref{C2}, $b$ is the only finalized block at height $k + 1$, and thus the only block at that height that can be mandatory.
    Hence $\mathit{CaughtUp}({k + 1})$ is equivalent to
    \[
        \mathit{CaughtUp}(k) \wedge (\mathit{IsMandatory}(b) \Rightarrow \forall v \in \Pi_h : b \in \M[v]).
    \]
    We therefore consider two cases, depending on whether $b$ is mandatory.
    \begin{itemize}[label=$\triangleright$, leftmargin=1.5em]
        \item \emph{Case $\neg\mathit{IsMandatory}(b)$.} Then the implication is trivially true, so $\mathit{CaughtUp}({k + 1})$ is equivalent to $\mathit{CaughtUp}(k)$, which already holds.
        \item \emph{Case $\mathit{IsMandatory}(b)$.} Then it remains to show that every honest validator eventually accepts the justification proof of $b$.
        We show this in two steps, first that $b$ is eventually justified (\cref{lem:block-justified} below, \cref{fig:liveness-lattice}), and then that every honest validator eventually accepts its justification proof (\cref{lem:block-accepted} below, \cref{fig:liveness-receipt}).
        Both lemmas assume $\square(\mathit{CaughtUp}({h_b - 1}) \wedge \mathit{IsMandatory}(b))$, which holds here, since $h_b - 1 = k$, $\mathit{CaughtUp}(k)$ remains true, and a mandatory block stays mandatory.
        \qedhere
    \end{itemize}
\end{itemize}
\end{proof}

\noindent
We decompose the proofs of \cref{lem:block-justified,lem:block-accepted} into simpler steps, drawn as the \emph{leads-to lattices}~\cite{owicki1982proving,science-of-concurrent-programs} of \cref{fig:liveness-lattice,fig:liveness-receipt}.
Each node of a lattice is a formula, and the edges between the nodes are the steps of the proof.
A wavy edge from a node $P$ to a node $Q$ asserts $P \leadsto Q$, which is a property of the behavior and requires $Q$ to hold in the same or a later state whenever $P$ holds.
A straight edge from $P$ to $Q$ asserts $P \Rightarrow Q$, which requires $Q$ to hold in every state in which $P$ holds.
Several edges leaving one node form a case split, and together they assert that the node leads to, or implies, the disjunction of their targets.
The number beside an edge refers to the numbered paragraph of the proof that explains why the edge holds, and the label after the number names the rule, fairness condition, or invariant that the edge follows from.
Every path in the lattice ends at the goal, shown in green.
Since $P \Rightarrow Q$ implies $P \leadsto Q$, and $\leadsto$ is transitive, the node at the top of the lattice leads to the goal.

Besides nodes and edges, a lattice contains frames, which enclose groups of nodes.
The label of a solid frame is implicitly conjoined to every node inside it, so the proof of every edge inside the frame may use the label as an assumption.
The outermost frame is labeled $\square\mathit{IndInv} \wedge \square[\mathit{Next}]_{\mathit{vars}} \wedge L$, which every liveness proof assumes (\cref{sec:leadsto-rules}).
Every other solid frame is labeled with the node $\square H$ just above it, and the edges from that node enter the frame.
For example, inside the frame labeled $\square(\hF[v] \geq h_b)$ in \cref{fig:liveness-lattice}, the node $pc[v] = \strlit{Receive}$ stands for $pc[v] = \strlit{Receive} \wedge \square(\hF[v] \geq h_b)$, so the proof of the edges numbered~3 may use $\hF[v] \geq h_b$.
An edge may enter a frame labeled $\square H$ only from a node that implies $\square H$, such as the node $\square H$ itself, and an edge may always leave a frame, since this only drops an assumption.
Finally, a dashed frame encloses nodes and edges that we prove for an arbitrary honest validator $v$, so the node at the top of the lattice leads to the last node in the frame for each $v \in \Pi_h$ separately.
The edge from the border of the frame applies rule~(\textsc{Compl}) to conclude that this last node eventually holds for all $v \in \Pi_h$ at once.

\begin{lem}[\tlaproof{Beefy_liveness_proofs.tla}{374}]\label[lem]{lem:block-justified}
    Suppose $b$ is a block.
    Then
    \[
        \mathit{LSpec} \Rightarrow (\square(\mathit{CaughtUp}({h_b - 1}) \wedge \mathit{IsMandatory}(b)) \leadsto \mathit{Justified}(b)).
    \]
\end{lem}

\begin{figure}[!htbp]
    \centering
    \begin{tikzpicture}[yscale=0.85,
    pred/.style={draw, rounded corners=2.5pt, minimum width=3.4cm, minimum height=0.7cm, align=center, font=\small, inner sep=3pt, line width=0.8pt},
    outer/.style={pred, fill=gray!12, draw=black!70},
    pn/.style={pred, fill=blue!8, draw=blue!60!black},
    goal/.style={pred, fill=green!12, draw=green!45!black},
    list/.style={align=left},
    arr/.style={->, line width=0.85pt, draw=black!70},
    leadsto/.style={arr, decorate, decoration={snake, amplitude=0.5mm, segment length=2.4mm, pre length=0.6mm, post length=2.4mm}},
    rule/.style={font=\footnotesize, text=black!75, inner sep=0pt, align=left},
    frametext/.style={font=\footnotesize, fill=white, inner xsep=3pt, inner ysep=1pt},
    always/.style={rounded corners=4pt, draw=black!32, line width=0.5pt},
    perv/.style={rounded corners=4pt, draw=black!60, line width=0.6pt, dashed},
    num/.style={font=\small, text=black, inner sep=0pt, anchor=west},
]
\pgfmathsetlengthmacro{\W}{\linewidth}
\pgfmathsetlengthmacro{\xc}{0.5\linewidth}
\pgfmathsetlengthmacro{\xL}{0.5\linewidth - 2.2cm}
\pgfmathsetlengthmacro{\xR}{0.5\linewidth + 2.2cm}
\def\lx{0.15cm}

\node[outer, anchor=north, list] (A) at (\xc, -0.15cm) {$\square(\mathit{CaughtUp}(h_b - 1) \wedge \mathit{IsMandatory}(b))$};

\draw[always] (0.2cm, -1.5cm) rectangle (\W - 0.2cm, -13.23cm);
\node[frametext, text=black!60, anchor=west] at (0.5cm, -1.5cm) {$\square(\mathit{CaughtUp}(h_b - 1) \wedge \mathit{IsMandatory}(b))$};

\draw[perv] (0.4cm, -1.97cm) rectangle (\W - 0.4cm, -11.12cm);
\node[frametext, text=black!75, anchor=west] at (0.7cm, -1.97cm) {for an arbitrary $v \in \Pi_h$};

\node[pn, anchor=north] (C) at (\xc, -3.25cm) {$\square(\hF[v] \geq h_b)$};
\draw[leadsto] (A) -- (C);
\node[rule, anchor=west] at (\xc + \lx, -2.5cm) {{\small\color{black}1}\hspace{0.07cm}\begin{tabular}[t]{@{}l@{}}$\mathrm{WF}_{\mathit{vars}}(\mathit{ReceiveFinalized}(v, b))$,\\ $\mathrm{WF}_{\mathit{vars}}(\mathit{CastVote}(v))$\end{tabular}};

\draw[always] (0.6cm, -4.35cm) rectangle (\W - 0.6cm, -10.82cm);
\node[frametext, text=black!60, anchor=west] at (0.9cm, -4.35cm) {$\square(\hF[v] \geq h_b)$};

\node[pn, anchor=north] (D) at (\xc, -5.25cm) {$pc[v] = \strlit{Receive}$};
\draw[leadsto] (C) -- (D);
\node[rule, anchor=west] at (\xc + \lx, -4.7cm) {{\small\color{black}2}\hspace{0.07cm}$\mathrm{WF}_{\mathit{vars}}(\mathit{CastVote}(v))$};

\node[pn, anchor=north, list] (K2) at (\xR, -7.1cm) {$\wedge\ pc[v] = \strlit{Receive}$\\ $\wedge\ E[v] = b$\\ $\wedge\ \hJ[v] < \hE[v] \leq \hF[v]$};
\node[pn, list, anchor=north] (K1) at (\xL, 0cm |- K2.north) {$\wedge\ pc[v] = \strlit{Receive}$\\ $\wedge\ \hJ[v] \geq h_b$};
\draw[arr] ([xshift=-0.4cm]D.south) -- (K1.north);
\draw[arr] ([xshift=0.4cm]D.south) -- (K2.north);
\node[num, anchor=center] at ($($([xshift=-0.4cm]D.south)!0.5!(K1.north)$)!0.22cm!-90:(K1.north)$) {3};
\node[num, anchor=center] at ($($([xshift=0.4cm]D.south)!0.5!(K2.north)$)!0.22cm!90:(K2.north)$) {3};

\node[pn, anchor=north] (V) at (\xc, -9.52cm) {$v \in \mathit{Voters}(b)$};
\draw[arr] (K1.south) -- ([xshift=-1.3cm]V.north);
\path let \p1 = (K1.south), \p2 = ([xshift=-1.3cm]V.north), \n1 = {abs(\x2 - \x1)/abs(\y2 - \y1)} in
    node[rule, anchor=east] at ($(\p1)!0.5!(\p2) - ({3pt + 4pt*\n1}, 0)$) {(M3), (M4)\hspace{0.07cm}{\small\color{black}4}};
\draw[arr] (K2.south) -- ([xshift=1.3cm]V.north);
\path let \p1 = (K2.south), \p2 = ([xshift=1.3cm]V.north), \n1 = {abs(\x2 - \x1)/abs(\y2 - \y1)} in
    node[rule, anchor=west] at ($(\p1)!0.6!(\p2) + ({3pt + 4pt*\n1}, 0)$) {{\small\color{black}5}\hspace{0.07cm}(M7)};

\node[pn] (M) at (\xc - 2.2cm, -12.52cm) {$\Pi_h \subseteq \mathit{Voters}(b)$};
\node[goal] (J) at (\xc + 2.2cm, -12.52cm) {$\mathit{Justified}(b)$};
\draw[leadsto] (M.north |- 0, -11.12cm) -- (M.north);
\node[rule, anchor=west] at ($(M.north |- 0, -11.12cm)!0.5!(M.north) + (\lx, 0)$) {{\small\color{black}6}\hspace{0.07cm}(\textsc{Compl}) over $\Pi_h$};
\draw[arr] (M) -- node[rule, above=3pt] {{\small\color{black}7}} (J);

\draw[rounded corners=5pt, draw=black!45, line width=0.7pt] (0.35pt, 0.25cm) rectangle (\W - 0.35pt, -13.48cm);
\node[frametext, text=black!80, anchor=west] at (0.3cm, 0.25cm)
    {$\square\,\mathit{IndInv} \;\wedge\; \square[\mathit{Next}]_{\mathit{vars}} \;\wedge\; L$};

\end{tikzpicture}%
    \caption{Leads-to lattice for the justification of a mandatory block $b$.}
    \label{fig:liveness-lattice}
\end{figure}
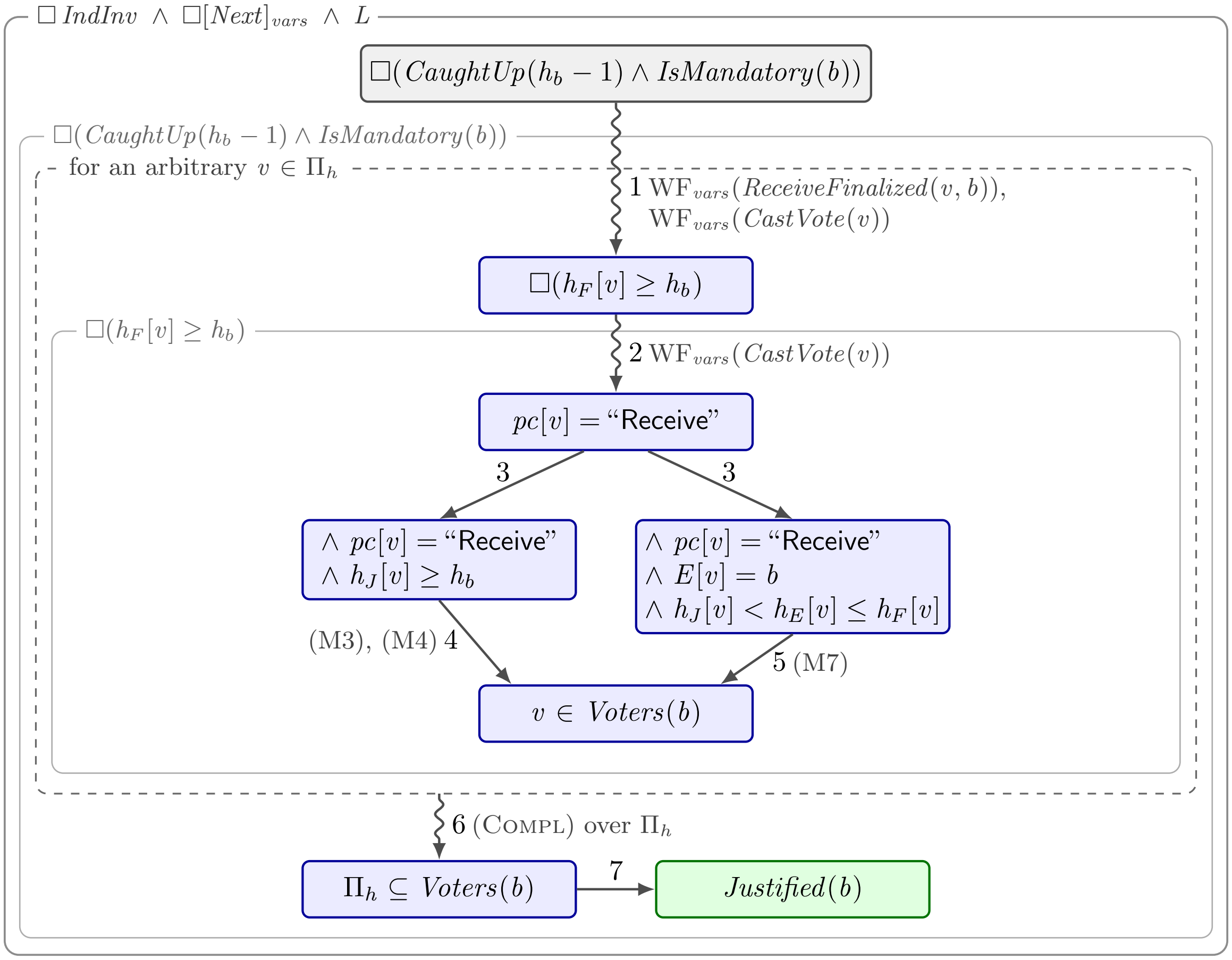

\begin{proof}
\cref{fig:liveness-lattice} is a leads-to lattice from $\square(\mathit{CaughtUp}({h_b - 1}) \wedge \mathit{IsMandatory}(b))$ to $\mathit{Justified}(b)$.
Below, we explain why the edges hold, following their numbers.
\begin{enumerate}[label=\arabic*.]
    \item We show that eventually $\hF[v] \geq h_b$.
    While $\hF[v] < h_b$, weak fairness of $\mathit{CastVote}(v)$ keeps returning $v$ to control point $\strlit{Receive}$, where $\mathit{ReceiveFinalized}(v, b)$ is enabled.
    Weak fairness of $\mathit{ReceiveFinalized}(v, b)$ then forces $v$ to raise $\hF[v]$, unless $v$ keeps accepting justification proofs instead.
    But each step of $\mathit{ReceiveJustified}$ raises $\hJ[v]$, which can never go past $\hF[v]$, so $v$ can accept only finitely many proofs while $\hF[v]$ stays the same.
    Hence $\hF[v]$ keeps growing until $\hF[v] \geq h_b$.
    Since $\hF[v]$ never decreases, $\hF[v] \geq h_b$ then remains true, which gives $\square(\hF[v] \geq h_b)$.
    \item If $v$ is not already at $\strlit{Receive}$, it is at $\strlit{Vote}$, where $\mathit{CastVote}(v)$ stays enabled until taken.
    So weak fairness forces that step, which returns $v$ to $\strlit{Receive}$.
    \item We look at two cases.
    \begin{itemize}[label=$\triangleright$, leftmargin=1.5em]
        \item If $\hJ[v] \geq h_b$, then $v$ has already accepted the justification proof of $b$ or of a later block, so the left node holds.
        \item If $\hJ[v] < h_b$, we show that $E[v] = b$, so the right node holds.
        Since $h_b > \hJ[v]$, $b \notin \M[v]$ by~\invref{M3}, so $\hE[v] \leq h_b$ by~\invref{M2}.
        We show by contradiction that $\hE[v] \geq h_b$, so suppose that $\hE[v] < h_b$.
        Since $E[v]$ is mandatory by~\invref{M1}, $E[v]$ lies in $\M[v]$ by $\mathit{CaughtUp}({h_b - 1})$, so $\hE[v] \leq \hJ[v]$ by~\invref{M3}.
        Then $F[v]$ lies in the epoch of $E[v]$ by~\invref{M6}.
        Epochs do not decrease along the canonical chain, by~\invref{C1} and~\invref{C2}.
        So $F[v]$, which lies at or above $b$, lies in the epoch of $b$ or a later one, and $E[v]$, which lies below $b$, lies in the epoch of $b$ or an earlier one.
        But $E[v]$ cannot lie in the epoch of $b$, since $b$ is mandatory, so no finalized block of its epoch lies below it.
        Thus $F[v]$ and $E[v]$ lie in different epochs, a contradiction.
        Hence $\hE[v] = h_b$, and since $E[v]$ and $b$ are both finalized, $E[v] = b$ by~\invref{C2}.
    \end{itemize}
    \item By~\invref{M3}, $b \in \M[v]$, since $b$ is mandatory and $h_b \leq \hJ[v]$, so $v$ has voted for $b$ by~\invref{M4}.
    \item By~\invref{M7}, $v$ has voted for $E[v] = b$, since $v$ is at $\strlit{Receive}$ and $\hJ[v] < \hE[v] \leq \hF[v]$.
    \item The dashed frame shows, for an arbitrary honest validator $v$, that eventually $v \in \mathit{Voters}(b)$.
    Since no vote is removed, this remains true once it holds, and since $\Pi_h$ is finite, rule~(\textsc{Compl}) gives that eventually $\Pi_h \subseteq \mathit{Voters}(b)$.
    \item Since $\Pi_h \in \mathcal{Q}$ and $\Pi_h \subseteq \mathit{Voters}(b)$, also $\mathit{Voters}(b) \in \mathcal{Q}$ (\cref{sec:assumptions}), so $b$ is justified.
    \qedhere
\end{enumerate}
\end{proof}

\begin{lem}[\tlaproof{Beefy_liveness_proofs.tla}{466}]\label[lem]{lem:block-accepted}
    Suppose $b$ is a block.
    Then
    \[
        \mathit{LSpec} \Rightarrow (\square(\mathit{CaughtUp}({h_b - 1}) \wedge \mathit{IsMandatory}(b)) \leadsto \forall v \in \Pi_h : b \in \M[v]).
    \]
\end{lem}

\begin{figure}[!htbp]
    \centering
    \begin{tikzpicture}[yscale=0.85,
    pred/.style={draw, rounded corners=2.5pt, minimum width=3.4cm, minimum height=0.7cm, align=center, font=\small, inner sep=3pt, line width=0.8pt},
    outer/.style={pred, fill=gray!12, draw=black!70},
    pn/.style={pred, fill=blue!8, draw=blue!60!black},
    goal/.style={pred, fill=green!12, draw=green!45!black},
    list/.style={align=left},
    arr/.style={->, line width=0.85pt, draw=black!70},
    leadsto/.style={arr, decorate, decoration={snake, amplitude=0.5mm, segment length=2.4mm, pre length=0.6mm, post length=2.4mm}},
    rule/.style={font=\footnotesize, text=black!75, inner sep=0pt, align=left},
    frametext/.style={font=\footnotesize, fill=white, inner xsep=3pt, inner ysep=1pt},
    always/.style={rounded corners=4pt, draw=black!32, line width=0.5pt},
    perv/.style={rounded corners=4pt, draw=black!60, line width=0.6pt, dashed},
    num/.style={font=\small, text=black, inner sep=0pt, anchor=west},
]
\pgfmathsetlengthmacro{\W}{\linewidth}
\pgfmathsetlengthmacro{\xc}{0.5\linewidth}
\def\lx{0.15cm}

\node[outer, anchor=north, list] (T) at (\xc, -0.6cm) {$\square(\mathit{CaughtUp}(h_b - 1) \wedge \mathit{IsMandatory}(b) \wedge \mathit{Justified}(b))$};

\draw[always] (0.2cm, -2.05cm) rectangle (\W - 0.2cm, -13.5cm);

\draw[perv] (0.4cm, -2.5cm) rectangle (\W - 0.4cm, -11.65cm);
\node[frametext, text=black!75, anchor=west] at (0.7cm, -2.5cm) {for an arbitrary $v \in \Pi_h$};

\node[pn, anchor=north] (C) at (\xc, -3.78cm) {$\square(\hF[v] \geq h_b)$};
\draw[leadsto] (T) -- (C);
\node[frametext, text=black!60, anchor=west] at (0.5cm, -2.05cm) {$\square(\mathit{CaughtUp}(h_b - 1) \wedge \mathit{IsMandatory}(b) \wedge \mathit{Justified}(b))$};
\node[rule, anchor=west] at (\xc + \lx, -3.03cm) {{\small\color{black}1}\hspace{0.07cm}\begin{tabular}[t]{@{}l@{}}$\mathrm{WF}_{\mathit{vars}}(\mathit{ReceiveFinalized}(v, b))$,\\ $\mathrm{WF}_{\mathit{vars}}(\mathit{CastVote}(v))$\end{tabular}};

\draw[always] (0.6cm, -4.88cm) rectangle (\W - 0.6cm, -11.35cm);
\node[frametext, text=black!60, anchor=west] at (0.9cm, -4.88cm) {$\square(\hF[v] \geq h_b)$};

\node[pn, anchor=north, list] (K2) at (\xc, -5.85cm) {$\wedge\ E[v] = b$\\ $\wedge\ \hJ[v] < \hE[v] \leq \hF[v]$};
\node[pn, anchor=north] (K1) at (\xc, -8.5cm) {$\hJ[v] \geq h_b$};
\draw[arr] (C.south) -- (K2.north);
\node[num] at ($(C.south)!0.5!(K2.north) + (\lx, 0)$) {2};
\draw[arr, rounded corners=6pt] (C.west) -- (\xc - 2.9cm, 0cm |- C.west) -- (\xc - 2.9cm, 0cm |- K1.west) -- (K1.west);
\node[rule, anchor=east] at (\xc - 2.9cm - \lx, 0cm |- K2.center) {{\small\color{black}2}};

\draw[leadsto] (K2.south) -- (K1.north);
\node[rule, anchor=base west] at ($(K2.south)!0.5!(K1.north) + (\lx, 5pt)$) {{\small\color{black}3}\hspace{0.07cm}\begin{tabular}[t]{@{}l@{}}$\mathrm{SF}_{\mathit{vars}}(\mathit{ReceiveJustified}(v, b))$,\\ $\mathrm{WF}_{\mathit{vars}}(\mathit{CastVote}(v))$\end{tabular}};

\node[pn, anchor=north] (R) at (\xc, -10.25cm) {$b \in \M[v]$};
\draw[arr] (K1.south) -- (R.north);
\node[rule, anchor=west] at ($(K1.south)!0.5!(R.north) + (\lx, 0)$) {{\small\color{black}4}\hspace{0.07cm}(M3)};

\node[goal] (RA) at (\xc, -12.9cm) {$\forall v \in \Pi_h : b \in \M[v]$};
\draw[leadsto] (\xc, -11.65cm) -- (RA.north);
\node[rule, anchor=west] at ($(\xc, -11.65cm)!0.5!(RA.north) + (\lx, 0)$) {{\small\color{black}5}\hspace{0.07cm}(\textsc{Compl}) over $\Pi_h$};

\draw[rounded corners=5pt, draw=black!45, line width=0.7pt] (0.35pt, -0.2cm) rectangle (\W - 0.35pt, -13.75cm);
\node[frametext, text=black!80, anchor=west] at (0.3cm, -0.2cm)
    {$\square\,\mathit{IndInv} \;\wedge\; \square[\mathit{Next}]_{\mathit{vars}} \;\wedge\; L$};

\end{tikzpicture}%
    \caption{Leads-to lattice for accepting the justification proof of a mandatory block $b$.}
    \label{fig:liveness-receipt}
\end{figure}
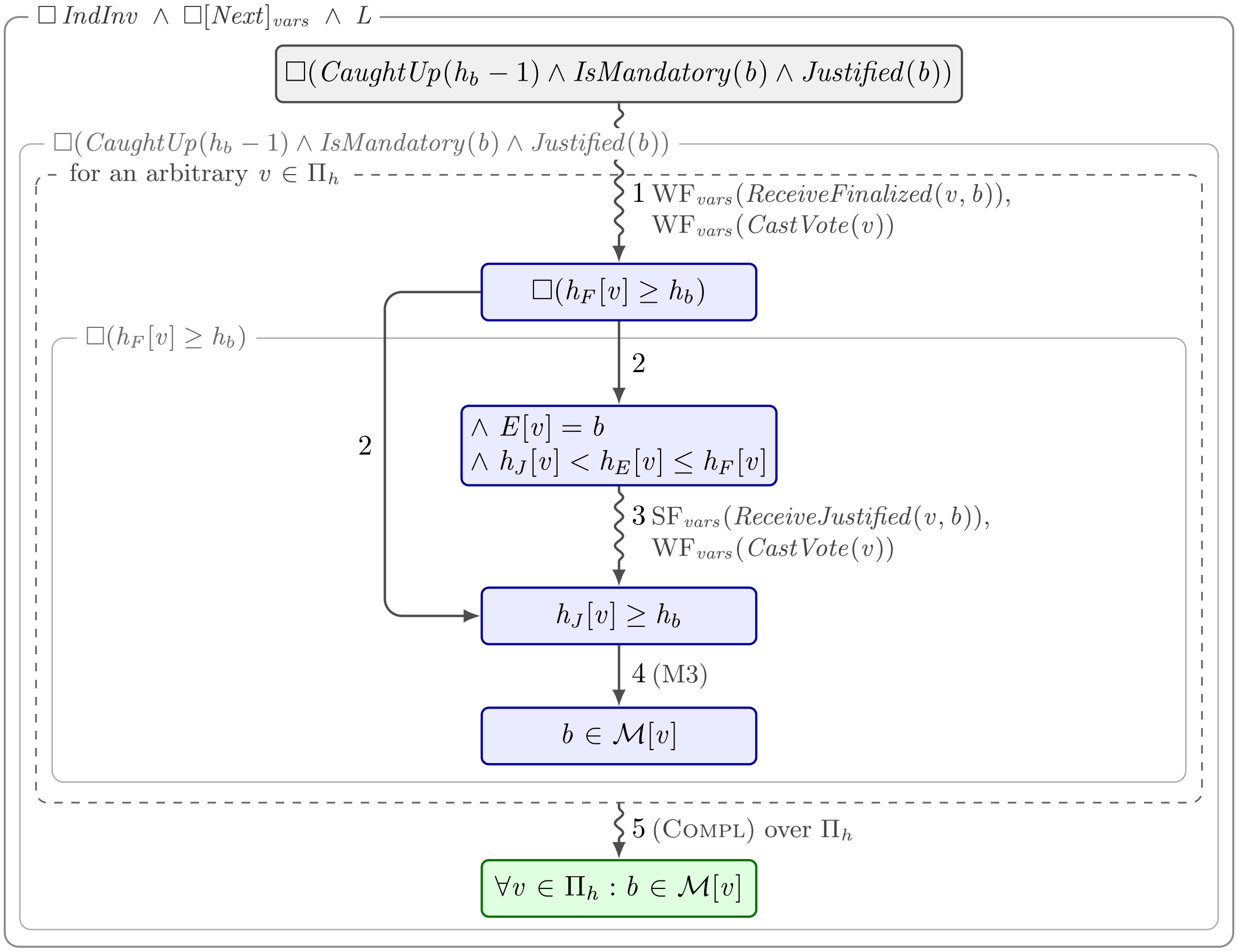

\begin{proof}
We show that ${\square(\mathit{CaughtUp}({h_b - 1}) \wedge \mathit{IsMandatory}(b))}$ leads to ${\forall v \in \Pi_h : b \in \M[v]}$.
By \cref{lem:block-justified}, $\mathit{Justified}(b)$ eventually holds and then stays true, so it suffices to show that \cref{fig:liveness-receipt} is a leads-to lattice for this with $\mathit{Justified}(b)$ added inside the $\square$.
Below, we explain why the edges hold, following their numbers.
\begin{enumerate}[label=\arabic*.]
    \item The proof is as for edge~1 of \cref{fig:liveness-lattice}.
    \item We look at the same two cases as for edges~3 of \cref{fig:liveness-lattice}, but without $pc[v] = \strlit{Receive}$, which \cref{fig:liveness-lattice} needs only so that~\invref{M7} gives the vote of $v$.
    \item The formula of the node where this edge starts remains true until $\hJ[v] \geq h_b$.
    While it holds, the action $\mathit{ReceiveJustified}(v, b)$ is enabled whenever $v$ is at control point $\strlit{Receive}$, which weak fairness of $\mathit{CastVote}(v)$ ensures infinitely often.
    So strong fairness of this action forces a step in which $v$ accepts the justification proof of $b$, which sets $J[v]$ to $b$.
    \item By~\invref{M3}, every mandatory block at or below $J[v]$ is in $\M[v]$.
    \item The dashed frame shows, for an arbitrary honest validator $v$, that eventually $b \in \M[v]$.
    Since no honest validator removes a block from $\M[v]$, $b$ then stays in $\M[v]$, and since $\Pi_h$ is finite, rule~(\textsc{Compl}) gives that eventually $b \in \M[v]$ for all $v \in \Pi_h$ at once.
    \qedhere
\end{enumerate}
\end{proof}

\noindent
Applying \cref{lem:catch-up} to the height of a mandatory block gives~\ref{prop:mandatory-justified} and~\ref{prop:mandatory-accepted}.
Whenever a block $b$ is mandatory, $b$ is finalized, so $\mathit{CaughtUp}(h_b)$ eventually holds, and since $b$ stays mandatory, $\mathit{CaughtUp}(h_b)$ then gives $b \in \M[v]$ for every $v \in \Pi_h$.
Hence $\mathit{IsMandatory}(b) \leadsto (\forall v \in \Pi_h : b \in \M[v])$ for every block $b$.
\cref{prop:mandatory-justified} follows, since $\Pi_h$ is not empty, and by~\invref{M4}, $b \in \M[v]$ for an honest validator $v$ implies that $b$ is justified.
\cref{prop:mandatory-accepted} follows as well, since it has the same conclusion as this leads-to formula and a stronger hypothesis, which also requires $b$ to be justified.
This gives the following two theorems.

\begin{thm}[\tlaproof{Beefy_liveness_proofs.tla}{647}]\label{thm:mandatory-justified}
    $\mathit{Spec} \Rightarrow \mathit{MandatoryJustified}$.
\end{thm}

\begin{thm}[\tlaproof{Beefy_liveness_proofs.tla}{661}]\label{thm:mandatory-received}
    $\mathit{Spec} \Rightarrow \mathit{MandatoryAccepted}$.
\end{thm}


\section{Real-Time Analysis}\label{sec:real-time}

A light client learns of new finalized blocks only through justification proofs, so how closely the light client can follow the canonical chain depends on how fast the justification layer justifies blocks compared with how fast blocks are finalized.
In \cref{sec:verification}, we proved that every mandatory block is eventually justified, but between two mandatory blocks, a light client learns of new finalized blocks only when non-mandatory blocks are justified.
Goal~(ii) of the round selection is that justification keeps up with finalization (\cref{sec:rounds-state}), but leaves open how far justification may fall behind.
We measure how far justification falls behind finalization by the \emph{lag}, the number of blocks by which an honest validator's highest justified block trails an honest validator's highest finalized block.
Rather than fix how large a lag is acceptable, we ask only whether the lag stays below a number determined by the message delays and by how fast blocks can be finalized.
\cref{ex:no-justification} shows that non-mandatory blocks need never be justified under asynchrony, so bounding the lag requires a stronger assumption.
We therefore assume a synchronous network, in which every honest validator receives each message within a bounded delay.

In this section, we study the lag in three \emph{real-time models}, which add time to simplified versions of $\mathit{Spec}$ (\cref{sec:rt-model}).
The first is a baseline, in which the honest validators vote for every block as soon as they receive it, so that every block is justified as soon as the network allows.
In the other two, the honest validators compute their rounds by the power-of-two jump~\eqref{eq:jump}.
In the second, the faulty validators are \emph{silent}, so that we can determine whether the honest votes alone keep the lag bounded.
The third differs from the second only in that the faulty validators may vote, so comparing the two models shows whether the lag stays bounded despite their~votes.

For all three models, we first prove that the highest finalized blocks of two honest validators are at most a fixed number of blocks apart and that time advances without bound (\cref{sec:rt-properties}).
For the first model, we prove that the lag is at most $\alpha^*$ and show that no smaller bound holds for all values of the parameters (\cref{sec:rt-baselines}).
For the second model, the power-of-two jump saves votes by skipping rounds, but the honest validators may then vote in different rounds, and we prove the larger bound $\alphaPlus > \alpha^*$ (\cref{sec:rt-beefy}).
For the third model, however, we prove that an adversary that controls the network and the faulty validators can make the lag grow without bound for some values of the parameters (\cref{sec:rt-faulty}).
Thus, the power-of-two jump alone does not ensure that justification keeps up with finalization.

\subsection{Real-Time Models}\label{sec:rt-model}

All three real-time models differ from $\mathit{Spec}$ in the same five ways.
The first two are simplifications, and the other three add time and timing assumptions.
\begin{itemize}
    \item \emph{Blocks.}
    We omit epochs, and with them the mandatory blocks.
    We combine the actions $\mathit{Propose}$ and $\mathit{Finalize}$ of \cref{fig:environment} into a single action, so every block is finalized in the step in which it is proposed.
    All blocks then lie on the canonical chain, so $b_h$ is the only block at height $h$.
    Hence, unlike in $\mathit{Spec}$ (\cref{sec:actions}), a faulty validator cannot equivocate.
    \item \emph{Voting.}
    The action $\mathit{CastVote}$ is not a separate action but part of each of the receive actions $\mathit{ReceiveFinalized}$ and $\mathit{ReceiveJustified}$, so an honest validator that receives a finalized block or accepts a justification proof casts any resulting vote in the same step.
    Without mandatory blocks, the round selection of \cref{sec:rounds-state} reduces to the power-of-two jump, which the honest validators follow in the second and third models.
    \item \emph{Network.}
    We assume a \emph{synchronous} network, in which a message sent at time $t$ is received at some time in $[t + \delta, t + \Delta]$, for a minimum delay $\delta$ and a maximum delay $\Delta$.
    For a block, $t$ is the time at which it is finalized, and for a justification proof, $t$ is the time at which its block becomes justified~\eqref{eq:justified}.
    We say that the vote that makes the block justified \emph{completes} its justification proof.
    The minimum delay applies to all validators, but the maximum delay only to the honest ones, so a faulty validator cannot vote for a block earlier than $\delta$ after it is finalized, and need never vote for it.
    \item \emph{Finality layer.}
    We assume that the finality layer finalizes the next block no earlier than $k\delta$ after the previous one, where $k \geq 1$ is the number of voting phases it takes to finalize a block.
    Each phase takes one message delay, which is at least $\delta$.
    Without this minimum delay, arbitrarily many blocks could be finalized while a vote is in transit, so no round selection could bound the lag.
    Finalizing the next block may take arbitrarily long.
    \item \emph{Time.}
    Following Lamport~\cite{lamport2005real}, we model time with a variable that holds the current time and an action that advances it, which we call $\mathit{now}$ and $\mathit{Tick}$, respectively.
    We let $\mathit{now}$, $\delta$, and $\Delta$ be natural numbers and, for simplicity, let $\mathit{Tick}$ increment $\mathit{now}$ by one.
    Whenever a block is finalized or a vote is cast, the current value of $\mathit{now}$ is recorded with it.
    In $\mathit{Spec}$, a duplicate vote leaves $\mathcal{V}$ unchanged, but in the real-time models it would give the vote a second time, so we let each validator vote at most once per block.
    The recorded times determine when each message is sent, and hence when it may and must be received.
    Let $m$ be a message sent at time $t$, either a block or a justification proof.
    We say that $m$ is \emph{overdue} if $\mathit{now} \geq t + \Delta$ and some honest validator has received neither $m$ nor a higher one.
    To enforce the minimum delay, a receive action for $m$ is enabled only if $\mathit{now} \geq t + \delta$.
    To enforce the maximum delay, $\mathit{Tick}$ is disabled while $m$ is overdue.
\end{itemize}

\noindent
Throughout this section, we assume that $\delta$, $\Delta$, and $k$ are natural numbers with $0 < \delta \leq \Delta$ and $k \geq 1$.
We also assume that the set $\Pi_h$ of honest validators is finite and nonempty and that the quorums satisfy the assumptions of \cref{sec:assumptions}.
We write $\EveryBlockSpec$, $\SilentSpec$, and $\FaultySpec$ for the first, second, and third model, respectively.
They have the same initial states and differ only in the actions in which validators vote.
In $\EveryBlockSpec$, the honest validators vote for every block, and in $\SilentSpec$ and $\FaultySpec$, they follow the power-of-two jump.
The faulty validators may vote in $\EveryBlockSpec$ and $\FaultySpec$, but in $\SilentSpec$, no faulty validator votes.

\subsection{Goal and Common Lemmas}\label{sec:rt-properties}

For each of the three models, we seek a positive integer $\alpha$ that bounds the lag between any two honest validators.

\begin{defi}\label[defi]{def:lag}
    For honest validators $v$ and $w$, let $\lag(v, w) \triangleq \hF[v] - \hJ[w]$ be the number of blocks by which $J[w]$ trails $F[v]$.
    For $\alpha \geq 1$, let $\LagBound(\alpha) \triangleq \forall v, w \in \Pi_h : \lag(v, w) \leq \alpha$.
\end{defi}

\noindent
The bound $\alpha$ may depend on how the validators vote, which differs between the models, and on $\delta$, $\Delta$, and $k$, and must make $\LagBound(\alpha)$ an invariant of the model.

Since the lag compares the highest finalized block of one honest validator with the highest justified block of another, bounding it also requires knowing how far apart the highest finalized blocks of two honest validators can be.
This distance depends on which blocks an honest validator can have received at a given time, which the minimum delay $\delta$ limits, and on which blocks it must have received, which the maximum delay $\Delta$ determines.
It also depends on how many blocks can be finalized in a span of time, which the minimum time $k\delta$ between two finalizations limits.
The next definition captures all three.

\begin{defi}\label[defi]{def:receivable}
    A block is \emph{receivable} at time $t$ if it was finalized at or before $t - \delta$.
    Let $\mathit{Receivable}$ be the set of blocks receivable at time $\mathit{now}$.
    Let $\MaxFin(x) \triangleq \lceil x/(k\delta) \rceil$ be the largest number of blocks that can be finalized in a span $(t, t + x]$ of $x$ times for any time $t$, and let $\gamma \triangleq \MaxFin(\Delta - \delta + 1)$ be the largest number of blocks that can be finalized in a span $[t - \Delta, t - \delta]$ for any time $t$.
\end{defi}

\noindent
Since $\Delta \geq \Delta - \delta + 1$, $\MaxFin(\Delta)$ also bounds the number of blocks finalized in a span $[t - \Delta, t - \delta]$.
We use $\gamma$ instead, because it can be smaller when $\delta > 1$, as for $\delta = 3$, $\Delta = 7$, and $k = 1$, where $\gamma = \lceil 5/3 \rceil = 2$ and $\MaxFin(\Delta) = \lceil 7/3 \rceil = 3$.

The finalized blocks and the times at which honest validators receive them do not depend on how the validators vote, so we can bound how far apart the highest finalized blocks of two honest validators can be in every reachable state of each model.
We first bound how far a receivable block can lie above the highest finalized block of an honest validator $v$.

\begin{lem}[\tlartproof{BeefyRTEveryBlock_proofs.tla}{617}, \tlartproof{BeefyRTSilent_proofs.tla}{1761}, \tlartproof{BeefyRT_proofs.tla}{550}]\label[lem]{lemma:bound-grandpa}
    Suppose $S$ is $\EveryBlockSpec$, $\SilentSpec$, or $\FaultySpec$.
    Then $S \Rightarrow \square(\forall v \in \Pi_h, b \in \mathit{Receivable} : h_b - \hF[v] \leq \gamma)$.
\end{lem}

\begin{proof}
Let $t$ be the current time $\mathit{now}$, $v$ an honest validator, and $b$ a receivable block.
We have to show $h_b - \hF[v] \leq \gamma$.
If $h_b \leq \hF[v]$, then $h_b - \hF[v] \leq \gamma$ holds trivially, so we consider only the case $h_b > \hF[v]$.
Let $c$ be the block at height $\hF[v] + 1$, and let $t_c$ and $t_b$ be the times at which $c$ and $b$ were finalized.
Since $c$ lies above $F[v]$, validator $v$ has not received $c$, so $t_c \geq t - \Delta$ by the maximum delay, and since $b$ is receivable, $t_b \leq t - \delta$.
Hence $t_b - t_c \leq \Delta - \delta$.
We show $h_b - \hF[v] \leq \gamma$ by contradiction, so suppose that $h_b - \hF[v] > \gamma$.
Since $h_c = \hF[v] + 1$, this gives $h_b - h_c \geq \gamma$.
The finality layer finalizes each block at least $k\delta$ after the previous one, so this difference in height gives a difference in time of $t_b - t_c \geq (h_b - h_c) \cdot k\delta \geq \gamma \cdot k\delta$.
Since $\gamma = \lceil (\Delta - \delta + 1)/(k\delta) \rceil \geq (\Delta - \delta + 1)/(k\delta)$, we have $\gamma \cdot k\delta \geq \Delta - \delta + 1$.
Hence $t_b - t_c \geq \Delta - \delta + 1$, which contradicts $t_b - t_c \leq \Delta - \delta$, so $h_b - \hF[v] \leq \gamma$.
\end{proof}

\noindent
\cref{lemma:bound-grandpa} also bounds how far apart the highest finalized blocks of two honest validators $v$ and $w$ can be.
Since $F[v]$ is $b_0$ or a receivable block, \cref{lemma:bound-grandpa} with $F[v]$ in place of $b$ and $w$ in place of $v$ gives the following corollary.

\begin{cor}[\tlartproof{BeefyRTEveryBlock_proofs.tla}{643}, \tlartproof{BeefyRTSilent_proofs.tla}{1787}, \tlartproof{BeefyRT_proofs.tla}{574}]\label[cor]{cor:finalized-spread}
    Suppose $S$ is $\EveryBlockSpec$, $\SilentSpec$, or $\FaultySpec$.
    Then $S \Rightarrow \square(\forall v, w \in \Pi_h : \hF[v] - \hF[w] \leq \gamma)$.
\end{cor}

\noindent
The bounds on the lag that we prove are invariants, so their proofs need no fairness, but they also hold in a behavior in which $\mathit{now}$ eventually stops advancing, and finalization with it.
Another lemma rules out such behaviors in all three models by showing that, under fairness, time advances without bound.
The variable $\mathit{now}$ can stop advancing because $\mathit{Tick}$ is disabled while a message is overdue, and an honest validator might never receive the message.
Let $L_{\mathit{RT}}$ be the weak fairness of $\mathit{Tick}$ and of the receive actions of every honest validator for every block.
Under $L_{\mathit{RT}}$, every overdue message is eventually received, after which $\mathit{Tick}$ is enabled again, so $\mathit{now}$ grows without bound (\cref{lemma:time-advances}).

\begin{lem}[\tlartproof{BeefyRTTime_proofs.tla}{1063}, \tlartproof{BeefyRTTime_proofs.tla}{1056}, \tlartproof{BeefyRTTime_proofs.tla}{1046}]\label[lem]{lemma:time-advances}
    Suppose $S$ is $\EveryBlockSpec$, $\SilentSpec$, or $\FaultySpec$.
    If a behavior satisfies $S$ and $L_{\mathit{RT}}$, then it satisfies $\forall t \in \mathbb{N} : \mathit{now} = 0 \leadsto \mathit{now} = t$.
\end{lem}

\begin{proof}
We show that $\mathit{now}$ grows without bound.
Since $\mathit{Tick}$ increments $\mathit{now}$ by one, it suffices to show that a $\mathit{Tick}$ step eventually occurs whenever $\mathit{now} = t$, for an arbitrary time $t$.
So suppose that $\mathit{now} = t$.
The action $\mathit{Tick}$ is disabled exactly while some message is overdue, so before a $\mathit{Tick}$ step can occur, every overdue message must be received.
As long as no $\mathit{Tick}$ step occurs, $\mathit{now}$ stays the same, and no further message becomes overdue, since a message sent at time $t'$ is overdue only once $\mathit{now} \geq t' + \Delta$.
In particular, a block finalized or a justification proof completed in the meantime is sent at time $\mathit{now}$ and, since $\Delta > 0$, is not overdue.
The finite set of overdue messages can thus only shrink, and weak fairness of the receive actions makes the honest validators receive them.
Once none is left, weak fairness of $\mathit{Tick}$ makes a $\mathit{Tick}$ step occur.
\end{proof}

\subsection{Voting on Every Block}\label{sec:rt-baselines}

In $\EveryBlockSpec$, an honest validator $v$ that receives a finalized block $b$ above $F[v]$ votes for every block whose height lies in $(\hF[v], h_b]$.
Thus $v$ has voted for every block up to $F[v]$, so the lag between honest validators comes only from the delays of the network and the finality layer.

\begin{defi}\label[defi]{def:alpha-star}
    Let the bound on the lag in $\EveryBlockSpec$ be $\alpha^* \triangleq \MaxFin(2\Delta - \delta + 1)$, the largest number of blocks that can be finalized in a span $[t - 2\Delta, t - \delta]$ for any time $t$.
\end{defi}

\begin{lem}[\tlartproof{BeefyRTEveryBlock_proofs.tla}{557}]\label[lem]{lemma:alpha-optimal}
    $\EveryBlockSpec \Rightarrow \square\LagBound(\alpha^*)$.
\end{lem}

\begin{proof}
Let $t$ be the current time $\mathit{now}$, $w$ an honest validator, and $b$ a receivable block.
Since $F[v]$ is $b_0$ or a receivable block for every honest validator $v$, it suffices to show $h_b - \hJ[w] \leq \alpha^*$.
If $h_b \leq \alpha^*$, then $h_b - \hJ[w] \leq \alpha^*$ holds trivially, so we consider only the case $h_b > \alpha^*$.
Let $c$ be the block at height $h_b - \alpha^*$, and let $t_c$ and $t_b$ be the times at which $c$ and $b$ were finalized.
Since $h_c = h_b - \alpha^*$, we have to show $\hJ[w] \geq h_c$.
By the maximum delay, it suffices to show that the justification proof of $c$ was completed by time $t - \Delta - 1$, because $w$ must then have accepted that proof or a higher one.
Since $b$ is receivable, $t_b \leq t - \delta$.
The finality layer finalizes each block at least $k\delta$ after the previous one, so $t_b - t_c \geq \alpha^* \cdot k\delta$, and since $\alpha^* = \lceil (2\Delta - \delta + 1)/(k\delta) \rceil \geq (2\Delta - \delta + 1)/(k\delta)$, we have $\alpha^* \cdot k\delta \geq 2\Delta - \delta + 1$.
Hence $t_b - t_c \geq 2\Delta - \delta + 1$, so $t_c \leq t_b - (2\Delta - \delta + 1)$.
Since $t_b \leq t - \delta$, we get $t_c \leq t - 2\Delta - 1$.
By the maximum delay, every honest validator has received $c$ or a higher block by time $t_c + \Delta \leq t - \Delta - 1$, and has voted for $c$ in the step in which it received that block.
Since the honest validators form a quorum, the justification proof of $c$ was completed by time $t - \Delta - 1$, as we had to show.
\end{proof}

\noindent
No bound smaller than $\alpha^*$ holds.
Consider a behavior in which the finality layer finalizes a block $b$ at time $t - 2\Delta$ and then one block every $k\delta$ (\cref{fig:rt-alpha-star}).
Then $\alpha^*$ blocks, starting with $b$, are finalized in $[t - 2\Delta, t - \delta]$.
The faulty validators cast no votes, and no honest validator receives $b$ or a higher block before $t - \Delta$, so none of these blocks is justified before $t - \Delta$.
No honest validator accepts the justification proofs of these blocks before time $t$ either, which the maximum delay allows, so every honest validator $w$ has $\hJ[w] < h_b$ at time $t$.
An honest validator $v$ that has received the last of these $\alpha^*$ blocks by time $t$ then has $\hF[v] = h_b + \alpha^* - 1$, so $\lag(v, w) \geq \alpha^*$.
TLC replays two such behaviors against $\EveryBlockSpec$, one for $\delta = 1$, $\Delta = 3$, and $k = 1$, where $\alpha^* = 6$~(\tlartproof{MC_AlphaStarWitness.tla}{61}), and one for $\delta = 3$, $\Delta = 7$, and $k = 1$, where $\alpha^* = 4$~(\tlartproof{MC_AlphaStarWitness2.tla}{79}).

\begin{figure}[!htbp]
    \centering
%
%
\begin{tikzpicture}[
    block/.style={draw, rectangle, rounded corners, minimum width=1.1cm, minimum height=0.7cm, align=center},
    justified/.style={fill=green!20},
    finalized/.style={fill=blue!20},
    pending/.style={dashed, fill=white},
    brace/.style={thick, decorate, decoration={brace, amplitude=6pt}},
    lbl/.style={font=\small, align=center, inner ysep=1pt},
    tk/.style={font=\small, inner sep=1pt}
]

\node[block, justified] (p) at (0, 0) {$J[w]$};
\node[block, finalized] (b) at (1.45*1, 0) {$b$};
\node[block, finalized] (b2) at (1.45*2, 0) {};
\node (l) at (1.45*3, 0) {$\cdots$};
\node[block, finalized] (b4) at (1.45*4, 0) {};
\node[block, finalized] (b5) at (1.45*5, 0) {};
\node[block, finalized] (b6) at (1.45*6, 0) {};
\node (m) at (1.45*7, 0) {$\cdots$};
\node[block, finalized] (c) at (1.45*8, 0) {$F[v]$};
\node[block, pending] (n) at (1.45*9, 0) {};
\draw[->, thick] (b.west) -- (p.east);
\draw[->, thick] (b2.west) -- (b.east);
\draw[->, thick] (l.west) -- (b2.east);
\draw[->, thick] (b4.west) -- (l.east);
\draw[->, thick] (b5.west) -- (b4.east);
\draw[->, thick] (b6.west) -- (b5.east);
\draw[->, thick] (m.west) -- (b6.east);
\draw[->, thick] (c.west) -- (m.east);
\draw[->, thick] (n.west) -- (c.east);

\draw[brace] ([yshift=2pt] b.north west) -- ([yshift=2pt] c.north east)
    node[midway, above=7pt, lbl, text depth=0.25ex] {at most $\alpha^*$ blocks};
\draw[brace] ([yshift=2pt] n.north west) -- ([yshift=2pt] n.north east)
    node[midway, above=7pt, lbl, text depth=0.25ex] {not yet receivable};

\def\yax{-0.9}
\draw[->, thick, black!70] (-0.7, \yax) -- (13.75, \yax) node[right, tk] {$\mathit{now}$};
\foreach \x/\l in {1/{$t - 2\Delta$\\$b$ finalized}, 5/{$t - \Delta$\\$b$ justified}, 8/{$t - \delta$\\\phantom{$b$}}, 9/{$t$\\proof of $b$ due}} {
    \draw[thick, black!70] (1.45*\x, \yax + 0.08) -- (1.45*\x, \yax - 0.08);
    \node[tk, align=center, anchor=north] at (1.45*\x, \yax - 0.1) {\l};
}
\end{tikzpicture}%
    \caption{A behavior of $\EveryBlockSpec$ in which $\lag(v, w) = \alpha^*$ at time $t$.}
    \label{fig:rt-alpha-star}
\end{figure}

\subsection{Honest Votes}\label{sec:rt-beefy}

When the faulty validators are silent, we prove that the lag also stays bounded under the power-of-two jump.
In $\EveryBlockSpec$, every honest validator votes for every block, so a block is justified at most $\Delta$ after it is finalized.
Under the power-of-two jump, an honest validator $v$ votes only in rounds that lie a power of two above $J[v]$, so honest validators $v$ and $w$ with $J[v] \neq J[w]$ or $F[v] \neq F[w]$ may vote in different rounds.
A block is then justified only once a quorum votes in a common round, and unlike $\alpha^*$, the bound $\alphaPlus$ must account for how long this takes.
We derive conditions on $\alphaPlus$ under which every receivable block lies at most $\alphaPlus$ heights above $J[w]$ for every honest validator $w$, which implies that $\LagBound(\alphaPlus)$ is an invariant of $\SilentSpec$.

For a time $t$, let $\Phi(t)$ assert that, at time $t$, every honest validator $w$ and every receivable block $c$ satisfy $h_c - \hJ[w] \leq \alphaPlus$.
We sketch an argument, by strong induction on time, that $\Phi(t)$ holds at every time $t$.
The induction hypothesis is that $\Phi(t')$ holds for every $t' < t$.
Besides this hypothesis, the sketch relies on the maximum delay, which ensures that, for every block $c$, every honest validator $x$ has $\hF[x] \geq h_c$ at most $\Delta$ after $c$ is finalized, and $\hJ[x] \geq h_c$ at most $\Delta$ after the justification proof of $c$ is completed.
Let $t$ be an arbitrary time, $v$ an honest validator with $J[v] = b_j$ at time $t$, and $b$ a block receivable at time $t$.
To show $\Phi(t)$, it suffices to show $h_b - j \leq \alphaPlus$.
Since $v$ has accepted the justification proof of $b_j$ by time $t$, the minimum delay implies that the proof was completed by time $t - \delta$.
We distinguish the \emph{recent} case, in which it was completed in the span $[t - 2\Delta, t - \delta]$, from the \emph{old} case, in which it was completed in the span $[0, t - 2\Delta)$.
\begin{itemize}[label=$\triangleright$, leftmargin=1.5em]
\item \emph{Recent case.}
The justification proof of $b_j$ was completed at a time $t_u \in [t - 2\Delta, t - \delta]$, and since the faulty validators are silent, the vote that completed it was cast by an honest validator $u$, possibly $v$ itself.
We show that $h_b - j \leq \rho + \MaxFin(2\Delta)$, where $\rho = \lfloor (\alphaPlus + \gamma)/2 \rfloor$, in two parts.

For the first part, we show $h_c - j \leq \rho$ for every block $c$ receivable at time $t_u$.
Since $u$ voted in round $j$ at time $t_u$, its jump $j - \hJ[u]$ was at least half of $\hF[u] - \hJ[u]$, so round $j$ lay at least halfway from $\hJ[u]$ to $\hF[u]$:
\begin{equation}\label{eq:rt-recent-half}
    j \geq \frac{\hJ[u] + \hF[u]}{2}.
\end{equation}
At time $t_u$, we also know two bounds on $h_c$, one from \cref{lemma:bound-grandpa} and one from the induction hypothesis $\Phi(t_u)$, which applies since $t_u < t$:
\begin{align}
    h_c - \hF[u] &\leq \gamma, \label{eq:rt-recent-fin} \\
    h_c - \hJ[u] &\leq \alphaPlus. \label{eq:rt-recent-just}
\end{align}
We now combine the three inequalities to bound $h_c - j$.
By~\eqref{eq:rt-recent-half}, $(\hJ[u] + \hF[u])/2$ is at most $j$, so substituting it for $j$ in $h_c - j$ can only increase the difference, and basic arithmetic followed by~\eqref{eq:rt-recent-fin} and~\eqref{eq:rt-recent-just} gives
\begin{equation*}
    h_c - j \leq h_c - \frac{\hJ[u] + \hF[u]}{2} = \frac{(h_c - \hJ[u]) + (h_c - \hF[u])}{2} \leq \frac{\alphaPlus + \gamma}{2}.
\end{equation*}
Since $h_c - j$ is an integer, rounding $(\alphaPlus + \gamma)/2$ down to $\lfloor (\alphaPlus + \gamma)/2 \rfloor = \rho$ gives
\begin{equation}\label{eq:rt-recent-rho}
    h_c - j \leq \rho.
\end{equation}

For the second part, the blocks that became receivable between $t_u$ and $t$ were finalized in the span $(t_u - \delta, t - \delta]$, which has at most $2\Delta$ times since $t_u \geq t - 2\Delta$ and therefore holds at most $\MaxFin(2\Delta)$ finalized blocks.

Combining both parts gives $h_b - j \leq \rho + \MaxFin(2\Delta)$, so it suffices that
\begin{equation}\label{eq:rt-recent-need}
    \alphaPlus \geq \rho + \MaxFin(2\Delta).
\end{equation}
Since $\lfloor x/2 \rfloor \leq n$ iff $x/2 < n + 1$, that is, iff $x \leq 2n + 1$, for integers $x$ and $n$, taking $x = \alphaPlus + \gamma$ and $n = \alphaPlus - \MaxFin(2\Delta)$ shows that~\eqref{eq:rt-recent-need} holds iff
\begin{equation*}
    \alphaPlus \geq 2\,\MaxFin(2\Delta) + \gamma - 1.
\end{equation*}
\item \emph{Old case.}
The justification proof of $b_j$ was completed at a time $t_u \in [0, t - 2\Delta)$, and since the faulty validators are silent, the vote that completed it was cast by an honest validator $u$.
For a power of two $\omega$, we show in three steps that $h_b - j \leq \alpha^* + \omega$ if $\omega$ is large enough.
The idea is that, if $b$ lay more than $\alpha^* + \omega$ above $b_j$, then the honest validators, which have agreed on $b_j$ since before $t - \Delta$, would all have voted in round $j + \omega$ and justified $b_{j + \omega}$ in time for $v$ to accept its proof by $t$, which contradicts $J[v] = b_j$.
In the following steps, $x$ is an arbitrary honest validator.
\begin{enumerate}[label=\emph{Step~\arabic*.}, leftmargin=0pt, itemindent=*]
    \item \emph{$\hJ[x] = j$ at time $t - \Delta$.}
    We show $\hJ[x] \geq j$ and $\hJ[x] \leq j$ in turn.
    \begin{enumerate}[label=(\roman*)]
        \item \emph{$\hJ[x] \geq j$.} The justification proof of $b_j$ was completed at time $t_u$, so $\hJ[x] \geq j$ by time $t_u + \Delta$.
        Since $t_u + \Delta < t - \Delta$, validator $x$ has $\hJ[x] \geq j$ at time $t - \Delta$.
        \item \emph{$\hJ[x] \leq j$.} We show this by contradiction.
        Suppose that $\hJ[x] > j$ at time $t - \Delta$.
        Then the justification proof of $J[x]$ was completed before $t - \Delta$, so $\hJ[v] > j$ at time $t$, which contradicts $\hJ[v] = j$.
    \end{enumerate}
    Together, (i) and (ii) give $\hJ[x] = j$, and hence $J[x] = b_j$, at time $t - \Delta$.
    So $x$ accepted the justification proof of $b_j$ at some time $t_J \leq t_u + \Delta < t - \Delta$, and since $\hJ[x]$ never decreases, $\hJ[x] = j$ at every time in $[t_J, t - \Delta]$.
    \item \emph{If $\omega$ is large enough, $x$ votes in round $j + \omega$ once $\hF[x]$ exceeds $j + \omega$, as long as $\hJ[x] = j$.}
    While $\hJ[x] = j$, validator $x$ votes in round $j + \omega$ when $\hF[x]$ lies in the \emph{window} $(j + \omega, j + 2\omega]$, since then $\mathit{jump}(\hF[x] - j) = \omega$ by~\eqref{eq:jump}.
    So the claim holds unless $x$ misses the window, which can happen in only two ways.
    \begin{enumerate}[label=(\roman*)]
        \item Validator $x$ skips the window, receiving a finalized block $b_i$ with $i > j + 2\omega$ when $\hF[x] \leq j + \omega$.
        This cannot happen if $\omega \geq \gamma$, since then $i - \hF[x] > \omega \geq \gamma$, which contradicts \cref{lemma:bound-grandpa}.
        \item Validator $x$ is already above the window, with $\hF[x] > j + 2\omega$, when $J[x]$ becomes $b_j$.
        By~\eqref{eq:rt-recent-rho}, whose derivation in the \emph{recent} case holds for every $t_u < t$, every block that was receivable at time $t_u$ lies at most $\rho$ heights above $j$, and at most $\MaxFin(\Delta)$ further blocks become receivable while the proof is in transit to $x$.
        So when $x$ accepts the proof, $\hF[x]$ lies at most $\rho + \MaxFin(\Delta)$ heights above $j$, and this cannot happen if $2\omega \geq \rho + \MaxFin(\Delta)$, since the window ends at $j + 2\omega$.
    \end{enumerate}
    Hence the claim holds if $\omega \geq \gamma$ and $2\omega \geq \rho + \MaxFin(\Delta)$.
    \item \emph{$h_b - j \leq \alpha^* + \omega$.}
    We show this by contradiction.
    Suppose that $h_b - j > \alpha^* + \omega$.
    \begin{enumerate}[label=(\roman*)]
        \item The blocks from $b_{j + \omega + 1}$ up to $b$ have heights in $(j + \omega, h_b]$, so there are $h_b - (j + \omega)$ of them.
        By our assumption, $h_b - (j + \omega) > \alpha^*$.
        Since $b$ is receivable at time $t$, all of them were finalized at or before $t - \delta$, but the span $[t - 2\Delta, t - \delta]$ holds at most $\alpha^*$ finalized blocks.
        Since blocks are finalized in order of height, the lowest of them, $b_{j + \omega + 1}$, was therefore finalized before $t - 2\Delta$.
        \item By (i) and the maximum delay, $x$ received $b_{j + \omega + 1}$ before $t - \Delta$, so $\hF[x]$ first exceeded $j + \omega$ at some time $t_F < t - \Delta$.
        By Step~1, $x$ accepted the justification proof of $b_j$ at some time $t_J < t - \Delta$, and $\hJ[x] = j$ at every time in $[t_J, t - \Delta]$.
        So at time $\max(t_J, t_F)$, which is before $t - \Delta$, validator $x$ has $\hJ[x] = j$ and $\hF[x] > j + \omega$.
        By Step~2, $x$ voted in round $j + \omega$ at or before time $\max(t_J, t_F)$.
    \end{enumerate}
    Since $x$ is arbitrary, (ii) shows that every honest validator voted in round $j + \omega$ before $t - \Delta$, and since the honest validators form a quorum, $b_{j + \omega}$ was justified before $t - \Delta$.
    Then $\hJ[v] \geq j + \omega > j$ at time $t$, which contradicts $\hJ[v] = j$.
\end{enumerate}
\end{itemize}

\noindent
The two cases, \emph{recent} and \emph{old}, give the following conditions on $\alphaPlus$ and $\omega$:
\begin{align}
    \alphaPlus &\geq 2\,\MaxFin(2\Delta) + \gamma - 1 && \text{(\emph{recent} case)} \label{eq:cond-recent} \\
    \alphaPlus &\geq \alpha^* + \omega && \text{(\emph{old} case, Step~3)} \label{eq:cond-old} \\
    \omega &\geq \gamma && \text{(\emph{old} case, Step~2 (i))} \label{eq:cond-skip} \\
    2\omega &\geq \rho + \MaxFin(\Delta) && \text{(\emph{old} case, Step~2 (ii))} \label{eq:cond-start}
\end{align}
We choose $\alphaPlus$ and $\omega$ as small as these conditions allow.
Conditions~\eqref{eq:cond-recent} and~\eqref{eq:cond-old} are lower bounds on $\alphaPlus$, so for a given $\omega$ the smallest $\alphaPlus$ that satisfies both is
\begin{equation}\label{eq:alpha-max}
    \alphaPlus = \max(\alpha^* + \omega, 2\,\MaxFin(2\Delta) + \gamma - 1).
\end{equation}
To find $\omega$, we solve~\eqref{eq:cond-skip}, in which $\omega$ is the only unknown, and~\eqref{eq:cond-start}, which also depends on $\alphaPlus$ through $\rho = \lfloor (\alphaPlus + \gamma)/2 \rfloor$.
Substituting~\eqref{eq:alpha-max} into $\rho$ leaves $\omega$ as the only unknown in~\eqref{eq:cond-start}, since $\gamma$, $\alpha^*$, $\MaxFin(\Delta)$, and $\MaxFin(2\Delta)$ depend only on $\delta$, $\Delta$, and $k$.
Either term of~\eqref{eq:alpha-max} can be the larger, and since $\rho$ grows with $\alphaPlus$, \eqref{eq:cond-start} holds for the maximum iff it holds with each term as $\alphaPlus$.
This gives two conditions on $\omega$, and $\omega$ must satisfy both.
\begin{itemize}[label=$\triangleright$, leftmargin=1.5em]
\item \emph{Term~\eqref{eq:cond-recent}.}
Here $\alphaPlus = 2\,\MaxFin(2\Delta) + \gamma - 1$, so $\rho = \lfloor (2\,\MaxFin(2\Delta) + 2\gamma - 1)/2 \rfloor = \MaxFin(2\Delta) + \gamma - 1$.
Hence~\eqref{eq:cond-start} holds iff
\begin{equation}\label{eq:omega-recent}
    2\omega \geq \MaxFin(2\Delta) + \gamma + \MaxFin(\Delta) - 1.
\end{equation}
\item \emph{Term~\eqref{eq:cond-old}.}
Here $\alphaPlus = \alpha^* + \omega$, so~\eqref{eq:cond-start} holds iff $\lfloor (\alpha^* + \omega + \gamma)/2 \rfloor \leq 2\omega - \MaxFin(\Delta)$.
By the same fact about $\lfloor x/2 \rfloor$ as for~\eqref{eq:rt-recent-need}, this inequality holds iff
\begin{equation}\label{eq:omega-old}
    3\omega \geq \alpha^* + \gamma + 2\,\MaxFin(\Delta) - 1.
\end{equation}
\end{itemize}
\noindent
So $\omega$ must be a power of two that satisfies~\eqref{eq:cond-skip}, \eqref{eq:omega-recent}, and~\eqref{eq:omega-old}, and substituting the smallest such $\omega$ into~\eqref{eq:alpha-max} gives $\alphaPlus$.

\begin{defi}\label[defi]{def:silent-bounds}
    Let
    \begin{itemize}
        \item $\omega$ be the window size, the smallest power of two that satisfies~\eqref{eq:cond-skip}, \eqref{eq:omega-recent}, and~\eqref{eq:omega-old};
        \item $\alphaPlus \triangleq \max(\alpha^* + \omega, 2\,\MaxFin(2\Delta) + \gamma - 1)$ be the bound on the lag in $\SilentSpec$;
        \item $\rho \triangleq \lfloor (\alphaPlus + \gamma)/2 \rfloor$ be the bound on how far below receivable blocks honest validators vote.
    \end{itemize}
\end{defi}

\noindent
For example, let $\delta = 1$, $\Delta = 3$, and $k = 1$, the parameters of the behavior of \cref{sec:rt-baselines} whose lag reaches $\alpha^*$.
Then $k\delta = 1$, so $\MaxFin(x) = x$, and $\gamma = \MaxFin(3) = 3$, $\alpha^* = \MaxFin(6) = 6$, $\MaxFin(\Delta) = 3$, and $\MaxFin(2\Delta) = 6$.
Conditions~\eqref{eq:cond-skip}, \eqref{eq:omega-recent}, and~\eqref{eq:omega-old} become $\omega \geq 3$, $2\omega \geq 11$, and $3\omega \geq 14$, so $\omega \geq 6$, and \cref{def:silent-bounds} gives
\begin{align*}
    \omega &= \powertwo{6} = 8, \\
    \alphaPlus &= \max(6 + 8, 2 \cdot 6 + 3 - 1) = 14, \\
    \rho &= \lfloor (14 + 3)/2 \rfloor = 8.
\end{align*}
Here both terms of the maximum in~\eqref{eq:alpha-max} equal $14$, but for $\Delta = 2$ the second is larger ($9 > 8$) and for $\Delta = 5$ the first ($26 > 24$).
The next smaller power of two, $\omega = 4$, still gives $\alphaPlus = \max(6 + 4, 14) = 14$ and $\rho = 8$, but $2\omega = 8 < 11 = \rho + \MaxFin(\Delta)$ violates~\eqref{eq:cond-start}.
So the bound on the lag in $\SilentSpec$ is $\alphaPlus = 14$, compared with $\alpha^* = 6$ for $\EveryBlockSpec$.

As in the safety proof of \cref{sec:safety-proof}, we prove that $\LagBound(\alphaPlus)$ is an invariant of $\SilentSpec$ by finding an inductive invariant $\mathit{SInv}$~(\tlartproof{BeefyRTSilent_inductive.tla}{163}) that implies it.
Besides the type invariant $\mathit{TypeOK}$, $\mathit{SInv}$ consists of eight conjuncts that hold by the construction of the model in \cref{sec:rt-model}, such as the bounds on the delays of the network and of the finality layer, and three conjuncts (R1)--(R3) that capture the argument of the \emph{recent} and the \emph{old} case.
For every honest validator $v$, these three conjuncts assert the following.
\begin{enumerate}[label=(R\arabic*), leftmargin=*]
    \item (\tlartproof{BeefyRTSilent_inductive.tla}{127}) Every block receivable when $v$ voted in round $r$ lies at most $\rho$ heights above $r$.
    \item (\tlartproof{BeefyRTSilent_inductive.tla}{152}) If $J[v] = b_j$ and $\hF[v] > j + \omega$ at a time $t$, then $v$ voted in round $j + \omega$ by $t$.
    \item (\tlartproof{BeefyRTSilent_inductive.tla}{137}) Every receivable block lies at most $\alphaPlus$ heights above $J[v]$.
\end{enumerate}
Conjunct~(R2) refers to the values of $J[v]$ and $F[v]$ at earlier times~$t$, which the state does not record, so the real-time models have three \emph{history variables}.
For each validator $v$ and height $h$, the first two record the times at which $\hF[v]$ and $\hJ[v]$ first became at least $h$, and the third the height that $\hJ[v]$ then jumped to, which is $h$ exactly when $v$ accepted the justification proof of $b_h$.
Hiding these variables yields an equivalent specification~\cite{lamport2017auxiliary}.

We apply rule~(\textsc{Inv}) of \cref{sec:apalache} with $\mathit{SInv}$ substituted for $I$ and $\LagBound(\alphaPlus)$ for $P$, and prove its premises \Iref{1}--\Iref{3} with TLAPS for $\SilentSpec$.
Premise~\Iref{1}, that $\mathit{SInv}$ holds initially, is trivial, since initially only the genesis block is finalized and no block is receivable.
We prove premise~\Iref{2}, that every step preserves $\mathit{SInv}$, separately for each action, and the hard part is preserving (R1)--(R3), whose proofs follow the sketch.
Premise~\Iref{3}, that $\mathit{SInv}$ implies $\LagBound(\alphaPlus)$, holds since the highest finalized block of an honest validator is the genesis block or a receivable block, so (R3) bounds the lag, and rule~(\textsc{Inv}) gives \cref{the:beefy-alpha-bound}.

\begin{thm}[\tlartproof{BeefyRTSilent_proofs.tla}{1747}]\label{the:beefy-alpha-bound}
    $\SilentSpec \Rightarrow \square\LagBound(\alphaPlus)$.
\end{thm}

\noindent
\cref{the:beefy-alpha-bound} gives an upper bound on the lag in $\SilentSpec$; unlike for $\alpha^*$ in $\EveryBlockSpec$, we know of no behavior whose lag reaches $\alphaPlus$, so a smaller bound may hold.

\subsection{Faulty Votes}\label{sec:rt-faulty}

When the faulty validators vote, the proof of \cref{the:beefy-alpha-bound} no longer applies, since it relies on honest validators casting the votes that complete justification proofs.
In fact, we show that for one choice of $\delta$, $\Delta$, $k$, $\Pi$, and $\mathcal{Q}$, there is no positive integer $\alpha$ for which $\LagBound(\alpha)$ is an invariant of $\FaultySpec$.
To show that no such $\alpha$ exists, we consider an \emph{adversary} that controls the network and the faulty validators within the limits of the model of \cref{sec:rt-model}.
For a message sent at time $t$ and an honest validator $v$, the adversary decides when in $[t + \delta, t + \Delta]$ validator $v$ receives the message or a higher one, and thereby when $F[v]$ and $J[v]$ advance, and hence in which rounds $v$ votes.
Similarly, for a block finalized at time $t$, the adversary decides when, from $t + \delta$ on, the faulty validators vote for it.
So when the honest votes for a block form a quorum only together with the faulty votes, the adversary decides when the block is justified.
\cref{ex:rt-faulty} describes a behavior of $\FaultySpec$ in which the adversary makes the lag exceed $\alphaPlus$ and then grow without bound.

\begin{exa}\label[exa]{ex:rt-faulty}
    Let $\delta = 1$, $\Delta = 3$, $k = 1$, $\Pi = \{v_0, v_1, v_2, v_3\}$, where $v_3$ is faulty, the smallest setting that tolerates a fault, and $\mathcal{Q} = \{Q \subseteq \Pi : |Q| \geq 3\}$.
    We consider a behavior $\sigma = \sigma_0 \rightarrow \sigma_1 \rightarrow \sigma_2 \rightarrow \cdots$ of $\FaultySpec$ without stuttering steps, in which the adversary controls $v_3$ and the network.
    The finality layer finalizes blocks as fast as the model allows, one every $k\delta = 1$ time unit, so $b_h$ is finalized at time $h$.
    The first $33$ steps $\sigma_0 \rightarrow \cdots \rightarrow \sigma_{33}$ set up the strategy of the adversary, where the last step $\sigma_{32} \rightarrow \sigma_{33}$ is a $\mathit{Tick}$ step that advances $\mathit{now}$ to $8$.
    \cref{fig:rt-prefix} shows $\sigma_{33}$, in which the justified blocks $b_0$ to $b_3$ are green and the finalized blocks $b_4$ to $b_7$ blue.
    Each validator has a row, whose cell under a block holds the time at which the validator voted for that block.
    For example, $v_1$ voted for $b_3$ at time~$5$.
    In the row of an honest validator $v$, a green cell marks $J[v]$ and a blue cell marks $F[v]$, so in $\sigma_{33}$, $J[v_1] = b_1$ and $F[v_1] = b_6$.
    The faint elements show the remaining steps at time~$8$.
    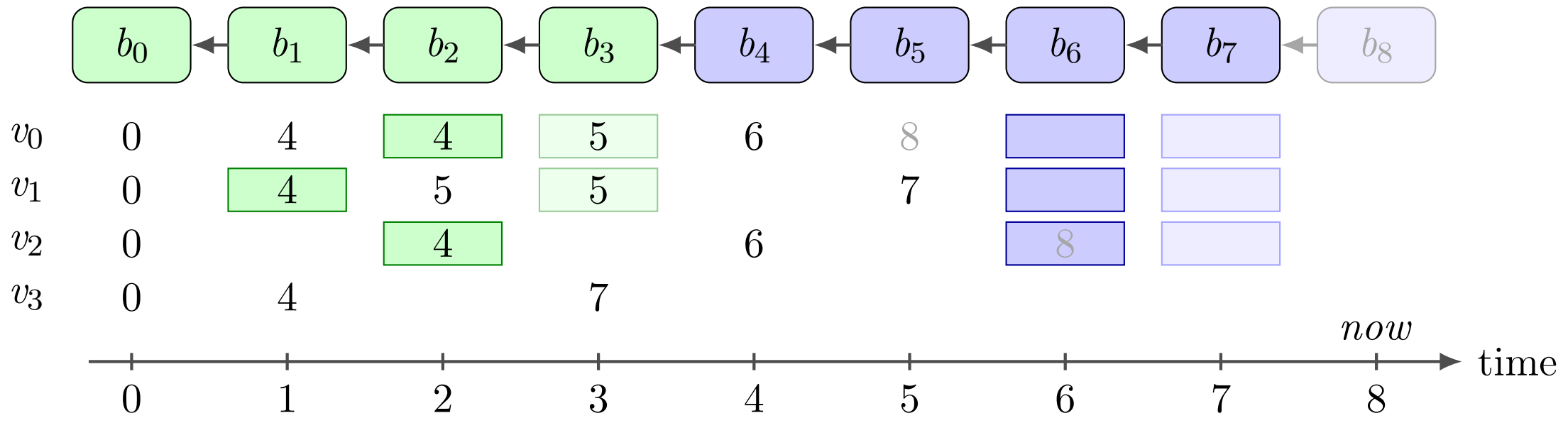
\begin{figure}[!htbp]
        \centering
\begin{tikzpicture}[
    block/.style={rectangle, rounded corners, minimum width=1.1cm, minimum height=0.7cm, draw=black},
    justified/.style={fill=green!20},
    finalized/.style={fill=blue!20},
    cell/.style={rectangle, minimum width=1.1cm, minimum height=0.4cm, inner sep=0pt},
    arrow/.style={->, line width=0.8pt, draw=black!70, line cap=round}
]

\begin{scope}[xshift=0.4cm]

\foreach \i/\x in {0/0.0, 1/1.45, 2/2.9, 3/4.35}
    \node[block, justified] (b\i) at (\x, 0) {$b_{\i}$};
\foreach \i/\x in {4/5.8, 5/7.25, 6/8.7, 7/10.15}
    \node[block, finalized] (b\i) at (\x, 0) {$b_{\i}$};

\foreach \i in {0,...,6}
    \draw[arrow, <-] (b\i) -- (b\the\numexpr\i+1\relax);

\node[block, fill=blue!7, draw=black!35, text=black!35] (b8) at (11.6, 0) {$b_8$};
\draw[arrow, <-, draw=black!35] (b7) -- (b8);

\foreach \r/\j/\f in {0/2/6, 1/1/6, 2/2/6} {
    \node[cell, justified, draw=green!50!black] at (1.45*\j, -0.85 - 0.5*\r) {};
    \node[cell, finalized, draw=blue!60!black] at (1.45*\f, -0.85 - 0.5*\r) {};
}
\foreach \r in {0, 1}
    \node[cell, fill=green!7, draw=green!50!black!40] at (1.45*3, -0.85 - 0.5*\r) {};
\foreach \r in {0,...,2}
    \node[cell, fill=blue!7, draw=blue!35] at (1.45*7, -0.85 - 0.5*\r) {};
\foreach \r/\h in {0/5, 2/6}
    \node[cell, text=black!35] at (1.45*\h, -0.85 - 0.5*\r) {$8$};
\foreach \r/\h/\t in {0/0/0, 1/0/0, 2/0/0, 3/0/0,
                      0/1/4, 0/2/4, 0/3/5, 0/4/6,
                      1/1/4, 1/2/5, 1/3/5, 1/5/7,
                      2/2/4, 2/4/6,
                      3/1/4, 3/3/7}
    \node[cell] at (1.45*\h, -0.85 - 0.5*\r) {$\t$};

\draw[->, thick, draw=black!70] (-0.4,-2.95) -- (12.4,-2.95) node[right] {time};
\foreach \t in {0,...,8}
    \draw[thick, draw=black!70] (1.45*\t,-2.87) -- (1.45*\t,-3.03) node[below=0.3333em, inner sep=0pt] {$\t$};
\node[above=2pt] at (11.6,-2.95) {$\mathit{now}$};

\end{scope}

\foreach \r in {0,...,3}
    \node[anchor=east, inner sep=0pt] at (-0.4, -0.85 - 0.5*\r) {$v_{\r}$};

\path (-0.75,0) (14.35,0);

\end{tikzpicture}%
        \caption{The state $\sigma_{33}$ at time $8$, with the times of the votes.}
        \label{fig:rt-prefix}
    \end{figure}
    
    From $\sigma_{33}$ on, the adversary aims to justify every block in ascending order, but usually only one block every two time units, while one block is finalized every time unit, so that the lag grows without bound.
    The key is that every block above $b_2$ gets the votes of exactly two honest validators, so that the adversary can decide when each block is justified by completing its justification proof with the vote of $v_3$.
    For this, it suffices that (i) $v_1$ votes only at odd heights and $v_2$ only at even heights, (ii) one of $v_1$ and $v_2$ votes for every block that $v_0$ votes for, and (iii) $v_0$ votes for every block.
    As \cref{fig:rt-prefix} shows, the votes in $\sigma_{33}$ already follow this pattern, since $v_0$ and $v_1$ voted for $b_3$, and $v_0$ and $v_2$ for $b_4$.

    Each of (i)--(iii) rests on how the adversary delivers messages to the honest validators.
    Every honest validator receives each finalized block as early as the model allows, but accepts only the justification proofs that the adversary chooses.
    Validator $v_0$ accepts the proofs of all blocks, $v_1$ those of all blocks at odd heights, and $v_2$ those of all blocks at even heights, each as early as the model allows, $\delta$ after the proof is completed.
    So $v_1$ and $v_2$ each skip every other proof, which the model allows only if the validator accepts the proof of a higher block at most $\Delta$ after the skipped proof is completed.
    For example, $v_2$ skips the proof of $b_3$, which is completed at time~$7$ and thus becomes overdue at time $7 + \Delta = 10$.
    While $v_0$ and $v_1$ accept this proof at time~$8$, as the faint elements of \cref{fig:rt-prefix} show, $v_2$ must accept the proof of $b_4$ by time~$10$.
    The adversary therefore lets $v_3$ vote for $b_4$ at time~$9$, which completes its justification proof, so that $v_2$ accepts this proof at time $9 + \delta = 10$, just in time.
    In general, $v_3$ completes each proof at most $\Delta - \delta = 2$ time units after the previous one, so that whenever $v_1$ or $v_2$ skips a proof, it accepts the next proof at most $\Delta$ after the skipped one is completed.
    Usually, consecutive proofs are exactly this maximum apart, the slowest pace that still allows skipping.

    To ensure (i), that from $\sigma_{33}$ on, $v_1$ votes only at odd heights and $v_2$ only at even heights, it suffices that every jump is even.
    Since $v_1$ and $v_2$ accept only the proofs of blocks at odd and even heights, respectively, $\hJ[v_1]$ stays odd and $\hJ[v_2]$ even, and adding an even jump to $\hJ$ preserves its parity.
    To make every jump even, the adversary keeps $\hF[v] - \hJ[v] \geq 3$ for $v \in \Pi_h$, so that each jump is a power of two greater than $1$.
    So no block above $b_2$ gets the votes of both $v_1$ and $v_2$.

    To ensure (ii), that one of $v_1$ and $v_2$ votes for every block that $v_0$ votes for, it suffices that one of them holds the same $J$ and $F$ as $v_0$ whenever $v_0$ votes.
    Recall that $v_0$, $v_1$, and $v_2$ receive each finalized block in the same time unit, and that $v_0$ accepts the proof of each block in the same time unit as whichever of $v_1$ and $v_2$ matches the parity of its height.
    So $v_1$ holds the same $J$ and $F$ as $v_0$ whenever $\hJ[v_0]$ is odd, and $v_2$ whenever $\hJ[v_0]$ is even.
    Since $v_1$ and $v_2$ skip every other proof, their $J$ can be lower than that of $v_0$, so they may vote for a block before $v_0$ does.
    For example, $v_2$ votes for $b_6$ at time~$8$ with $J = b_2$, as \cref{fig:rt-prefix} shows, and $v_0$ only at time~$10$, once both hold $J = b_4$ and $F = b_8$.

    By (i) and (ii), every block above $b_2$ that $v_0$ votes for also gets the vote of exactly one of $v_1$ and $v_2$, so it remains to ensure (iii), that $v_0$ votes for every block.
    To this end, the adversary varies the pace at which $v_3$ completes the proofs.
    While the distance $d = \hF[v_0] - \hJ[v_0]$ lies in a window $(\ell, 2\ell]$, for a power of two $\ell \geq 2$, $v_0$ votes in round $\hJ[v_0] + \ell$.
    Each proof that $v_0$ accepts raises $\hJ[v_0]$ by one, so $v_0$ votes one block higher than before.
    Since $v_3$ completes the proofs two time units apart, $\hF[v_0]$ rises by two from one proof to the next.
    So the distance grows by one with each proof, until it exceeds $2\ell$.
    Once it does, $v_0$ votes in round $\hJ[v_0] + 2\ell$ instead of $\hJ[v_0] + \ell$, and so skips the $\ell - 1$ blocks with heights in $(\hJ[v_0] + \ell, \hJ[v_0] + 2\ell)$.
    To fill in the missing votes, the adversary speeds up the proofs.
    Starting in the time unit in which the distance exceeds $2\ell$, $v_3$ completes $\ell - 1$ proofs in consecutive time units, so that $\hJ[v_0]$ and $\hF[v_0]$ both rise by one per time unit.
    The distance is then $2\ell$ whenever $v_0$ accepts a proof and $2\ell + 1$ whenever it receives a finalized block.
    So in each time unit, $v_0$ votes both in round $\hJ[v_0] + \ell$, for the lowest skipped block, and in round $\hJ[v_0] + 2\ell$, for the block above its highest vote.
    After $\ell - 1$ time units, no skipped block is left, $\ell$ doubles, and the proofs come two time units apart again.
    For example, for $\ell = 4$, $v_0$ votes for $b_9$, $b_{10}$, and $b_{11}$ at times $12$, $14$, and~$16$.
    At time~$17$, the distance exceeds $8$, and $v_0$ votes for $b_{15}$, so it skips $b_{12}$, $b_{13}$, and $b_{14}$.
    Validator $v_3$ completes the proofs of $b_8$, $b_9$, and $b_{10}$ at times $17$, $18$, and~$19$, and at times $18$, $19$, and~$20$, $v_0$ votes for $b_{12}$, $b_{13}$, and $b_{14}$, and for $b_{16}$, $b_{17}$, and $b_{18}$.
    From time~$22$ on, $\ell = 8$, and $v_0$ continues with $b_{19}$.

    Altogether, blocks are finalized every $k\delta = 1$ time unit, but $v_3$ usually completes a proof only every $\Delta - \delta = 2$ time units, so finalization outpaces justification.
    \cref{fig:rt-lag} shows how the lag grows in $\sigma$ up to time $63$.
    It plots $h_b$, the height of the highest receivable block $b$, and $\hJ[v]$ for every honest validator $v$ at the end of each time unit.
    Since $\hJ[v_0]$ always equals the larger of $\hJ[v_1]$ and $\hJ[v_2]$, a line for it would hide the other two, so a dot marks each height that $\hJ[v_0]$ reaches instead.
    The brackets above the plot show the value of $\ell$.
    \begin{figure}[!htbp]
        \centering
        \definecolor{lagb}{HTML}{B22222}
\definecolor{lagvzero}{HTML}{006400}
\definecolor{lagvone}{HTML}{2CA02C}
\definecolor{lagvtwo}{HTML}{1A8A8A}
\colorlet{lagslow}{blue!7}
\colorlet{lagfast}{blue!20}
\begin{tikzpicture}[x=0.215cm, y=0.1cm,
    tick/.style={font=\footnotesize, inner sep=0pt},
    rcv/.style={line width=1pt, lagb, line join=round},
    j1/.style={line width=1pt, lagvone, line join=round},
    j2/.style={line width=1pt, lagvtwo, dash pattern=on 3pt off 2.5pt, line join=round},
    j0/.style={circle, fill=lagvzero, inner sep=0pt, minimum size=3.6pt}
]

\fill[lagfast] (18,0) rectangle (20,64);
\fill[lagfast] (36,0) rectangle (42,64);
\fill[lagslow] (8,0) rectangle (18,64);
\fill[lagslow] (20,0) rectangle (36,64);
\fill[lagslow] (42,0) rectangle (64,64);

\begin{scope}[iv/.style={tick, text=black!70}]
\foreach \a in {8, 12, 22, 44}
    \node[iv] (o\a) at (\a,70.2) {$[$};
\foreach \a/\b/\l in {8/12/2, 12/22/4, 22/44/8} {
    \node[iv, anchor=east] (c) at ([xshift=0.45pt]o\b.west) {$)$};
    \draw[black!70] ([xshift=-0.6pt]o\a.east) -- ([xshift=0.6pt]c.west);
    \node[tick, above=0.3333em] at ({(\a+\b)/2},71.7) {$\ell = \l$};
}
\draw[black!70] ([xshift=-0.6pt]o44.east) -- (64,70.2);
\node[tick, above=0.3333em] at (54,71.7) {$\ell = 16$};
\end{scope}

\draw[densely dotted, black!60] (8,0) -- (8,64);
\node[tick, left=0.3333em] at (8,60) {$\sigma_{33}$};

\draw[black!70, -{Stealth[length=4pt]}] (0,0) -- (65.5,0);
\draw[black!70, -{Stealth[length=4pt]}] (0,0) -- (0,64);
\foreach \x in {0, 10, 20, 30, 40, 50, 60} {
    \draw[black!70] (\x,0) -- (\x,-0.9);
    \node[tick, below=0.3333em] at (\x,-0.9) {$\x$};
}
\foreach \h in {0, 20, 40, 60} {
    \draw[black!70] (0,\h) -- (-0.4,\h);
    \node[tick, left=0.3333em] at (-0.4,\h) {$\h$};
}
\node[tick, anchor=north east, yshift=-0.3333em] at (65.5,-0.9) {time};
\node[tick, above=0.3333em] (ht) at (0,64) {height};
\foreach \a in {8, 12, 22, 44}
    \node[font=\scriptsize, inner sep=0pt, anchor=base] at (\a,0 |- ht.base) {$\a$};

\draw[rcv] (0,0) -- (2,0) -- (2,1) -- (3,1) -- (3,2) -- (4,2) -- (4,3) -- (5,3) -- (5,4) -- (6,4) -- (6,5) -- (7,5) -- (7,6) -- (8,6) -- (8,7) -- (9,7) -- (9,8) -- (10,8) -- (10,9) -- (11,9) -- (11,10) -- (12,10) -- (12,11) -- (13,11) -- (13,12) -- (14,12) -- (14,13) -- (15,13) -- (15,14) -- (16,14) -- (16,15) -- (17,15) -- (17,16) -- (18,16) -- (18,17) -- (19,17) -- (19,18) -- (20,18) -- (20,19) -- (21,19) -- (21,20) -- (22,20) -- (22,21) -- (23,21) -- (23,22) -- (24,22) -- (24,23) -- (25,23) -- (25,24) -- (26,24) -- (26,25) -- (27,25) -- (27,26) -- (28,26) -- (28,27) -- (29,27) -- (29,28) -- (30,28) -- (30,29) -- (31,29) -- (31,30) -- (32,30) -- (32,31) -- (33,31) -- (33,32) -- (34,32) -- (34,33) -- (35,33) -- (35,34) -- (36,34) -- (36,35) -- (37,35) -- (37,36) -- (38,36) -- (38,37) -- (39,37) -- (39,38) -- (40,38) -- (40,39) -- (41,39) -- (41,40) -- (42,40) -- (42,41) -- (43,41) -- (43,42) -- (44,42) -- (44,43) -- (45,43) -- (45,44) -- (46,44) -- (46,45) -- (47,45) -- (47,46) -- (48,46) -- (48,47) -- (49,47) -- (49,48) -- (50,48) -- (50,49) -- (51,49) -- (51,50) -- (52,50) -- (52,51) -- (53,51) -- (53,52) -- (54,52) -- (54,53) -- (55,53) -- (55,54) -- (56,54) -- (56,55) -- (57,55) -- (57,56) -- (58,56) -- (58,57) -- (59,57) -- (59,58) -- (60,58) -- (60,59) -- (61,59) -- (61,60) -- (62,60) -- (62,61) -- (63,61) -- (63,62) -- (64,62);
\draw[j1] (0,0) -- (5,0) -- (5,1) -- (8,1) -- (8,3) -- (12,3) -- (12,5) -- (16,5) -- (16,7) -- (19,7) -- (19,9) -- (22,9) -- (22,11) -- (26,11) -- (26,13) -- (30,13) -- (30,15) -- (34,15) -- (34,17) -- (37,17) -- (37,19) -- (39,19) -- (39,21) -- (41,21) -- (41,23) -- (44,23) -- (44,25) -- (48,25) -- (48,27) -- (52,27) -- (52,29) -- (56,29) -- (56,31) -- (60,31) -- (60,33) -- (64,33);
\draw[j2] (0,0) -- (6,0) -- (6,2) -- (10,2) -- (10,4) -- (14,4) -- (14,6) -- (18,6) -- (18,8) -- (20,8) -- (20,10) -- (24,10) -- (24,12) -- (28,12) -- (28,14) -- (32,14) -- (32,16) -- (36,16) -- (36,18) -- (38,18) -- (38,20) -- (40,20) -- (40,22) -- (42,22) -- (42,24) -- (46,24) -- (46,26) -- (50,26) -- (50,28) -- (54,28) -- (54,30) -- (58,30) -- (58,32) -- (62,32) -- (62,34) -- (64,34);
\foreach \t/\h in {5/1, 6/2, 8/3, 10/4, 12/5, 14/6, 16/7, 18/8, 19/9, 20/10, 22/11, 24/12, 26/13, 28/14, 30/15, 32/16, 34/17, 36/18, 37/19, 38/20, 39/21, 40/22, 41/23, 42/24, 44/25, 46/26, 48/27, 50/28, 52/29, 54/30, 56/31, 58/32, 60/33, 62/34}
    \node[j0] at (\t,\h) {};

\begin{scope}[every node/.style={font=\small, inner sep=0pt}]
\draw[rcv] (13,-9.5) -- (16.5,-9.5);
\node[right=0.3em] (lb) at (16.5,-9.5) {$h_b$};
\node[j0] at ($(lb.east)+(0.9cm,0)$) {};
\node[right=0.3em] (l0) at ($(lb.east)+(1.1cm,0)$) {$\hJ[v_0]$};
\draw[j1] ($(l0.east)+(0.5cm,0)$) -- ++(0.75cm,0) coordinate (e1);
\node[right=0.3em] (l1) at (e1) {$\hJ[v_1]$};
\draw[j2] ($(l1.east)+(0.5cm,0)$) -- ++(0.75cm,0) coordinate (e2);
\node[right=0.3em] (l2) at (e2) {$\hJ[v_2]$};
\fill[lagslow] (4,-16.5) rectangle ++(0.75cm,0.3cm) coordinate (e3);
\node[right=0.3em] (l3) at ($(e3)+(0,-0.15cm)$) {proof per two finalized blocks};
\fill[lagfast] ($(l3.east)+(0.5cm,-0.15cm)$) rectangle ++(0.75cm,0.3cm) coordinate (e4);
\node[right=0.3em] at ($(e4)+(0,-0.15cm)$) {proof per finalized block};
\end{scope}

\draw[<->, >={Stealth[length=5pt]}, line width=1pt, black!80] (29.5,13) -- (29.5,28);
\node[font=\small, anchor=south east] at (29.5,29) {$\lag(v_2, v_1) = 15$};
\draw[<->, >={Stealth[length=5pt]}, line width=1pt, black!80] (63.5,33) -- (63.5,62);
\node[font=\small, left=0.2em] at (63.5,42) {$\lag(v_2, v_1) = 29$};
\end{tikzpicture}%
        \caption{The height $h_b$ of the highest receivable block $b$ and $\hJ[v]$ in $\sigma$, up to time $63$.}
        \label{fig:rt-lag}
    \end{figure}
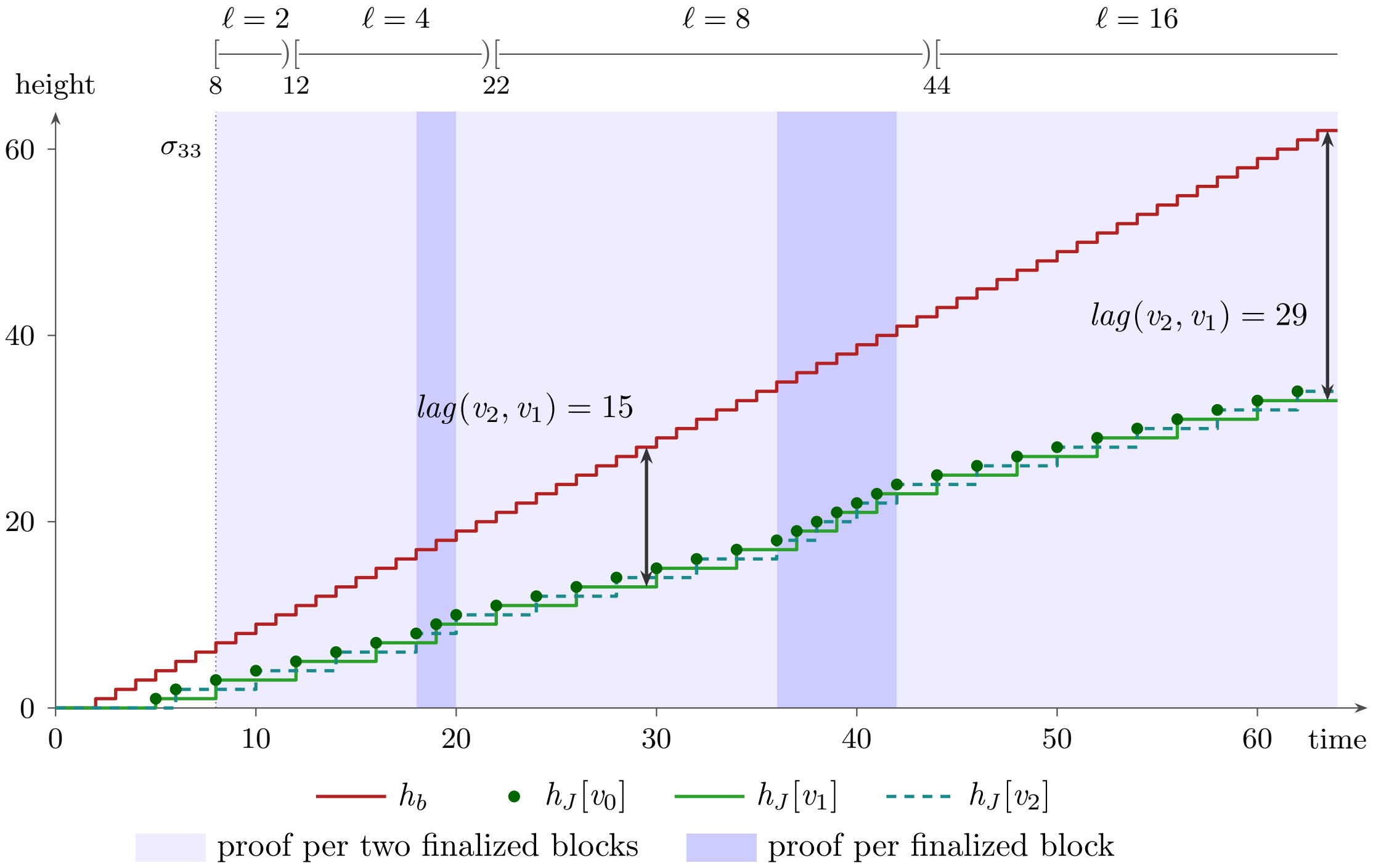
    
    \noindent
    The dots show that $\hJ[v_0]$ rises in steps of one, while from time~$8$ on, $\hJ[v_1]$ and $\hJ[v_2]$ rise in steps of two.
    From then on, at the end of every time unit, $\hF[v] = h_b$ for every honest validator $v$, so $\lag(v, w) = h_b - \hJ[w]$ for all honest validators $v$ and $w$.
    Since $\hJ[v_0]$ is the larger of $\hJ[v_1]$ and $\hJ[v_2]$, $\lag(v_0, v_1)$ and $\lag(v_0, v_2)$ are then at least $h_b - \hJ[v_0]$.
    In the lighter areas, $v_0$ accepts one proof for every two finalized blocks, so each proof raises $h_b - \hJ[v_0]$ by one.
    In the darker areas, $v_0$ accepts one proof for every finalized block, so $h_b - \hJ[v_0]$ does not grow.
    At least half of all proofs fall in the lighter areas, so once $v_3$ has completed $n$ proofs after $\sigma_{33}$, $h_b - \hJ[v_0]$ is at least $n/2$, and so are $\lag(v_0, v_1)$ and $\lag(v_0, v_2)$.
    Since $v_3$ keeps completing proofs, the lag eventually exceeds every bound.
    For example, it first exceeds $\alphaPlus = 14$ in $\sigma_{174}$, at time $29$, when $\lag(v_2, v_1) = 28 - 13 = 15$.
    With TLC, we checked $\sigma$ up to $\sigma_{404}$~(\tlartproof{MC_FaultyVoteLag.tla}{465}), in which $\lag(v_2, v_1) = 29 > 2\alphaPlus$ at time $63$.
\end{exa}

\noindent
\cref{ex:rt-faulty} argues that no $\alpha$ bounds the lag of $\sigma$, but TLC checks $\sigma$ only up to $\sigma_{404}$.
TLAPS proves only that every behavior of a specification satisfies a property, so to prove the claim for all of $\sigma$, we must state it in this form.
But that some behavior of $\FaultySpec$ has a lag that no $\alpha$ bounds is a \emph{possibility condition}, not a property~\cite{science-of-concurrent-programs}.
Lamport~\cite{lamport1998possibility} proves \enquote{always possibly} properties through properties of a stronger specification, and we likewise turn the claim into properties of a second specification, whose only behavior is $\sigma$, up to stuttering steps.
To this end, we write the strategy of the adversary as a specification $\mathit{LadderSpec}$, which extends $\FaultySpec$ by variables that record which step comes next and allows only that step.
Let $\mathit{FairLadderSpec}$ be the conjunction of $\mathit{LadderSpec}$ and weak fairness of its next-state action, so that the strategy keeps taking steps, and let $\FairFaultySpec \triangleq \FaultySpec \wedge L_{\mathit{RT}}$.
Since $\sigma$ is the only behavior of $\mathit{FairLadderSpec}$, up to stuttering steps, it suffices to prove two properties of $\mathit{FairLadderSpec}$.
First, no $\alpha$ bounds the lag of any behavior of $\mathit{FairLadderSpec}$.
Second, $\mathit{FairLadderSpec}$ refines $\FairFaultySpec$, which means that $\mathit{FairLadderSpec} \Rightarrow \FairFaultySpec$ is valid, so $\sigma$ is a behavior of $\FairFaultySpec$.

\begin{thm}[\tlartproof{BeefyRTLadder_proofs.tla}{3464}]\label{the:no-lag-bound}
    Suppose $\delta = 1$, $\Delta = 3$, and $k = 1$; $\Pi = \{v_0, v_1, v_2, v_3\}$, where $v_3$ is faulty, and $\mathcal{Q} = \{Q \subseteq \Pi : |Q| \geq 3\}$; and $\sigma$ is a behavior of $\mathit{FairLadderSpec}$.
    Then $\sigma$ is a behavior of $\FairFaultySpec$, and for every positive integer $\alpha$, some state of $\sigma$ violates $\LagBound(\alpha)$.
\end{thm}

\begin{proof}[Proof idea]
We show that for every $\alpha$, $\lag(v_0, v_1)$ or $\lag(v_0, v_2)$ eventually exceeds $\alpha$, and that $\mathit{FairLadderSpec} \Rightarrow \FairFaultySpec$, so that $\sigma$ is a behavior of $\FairFaultySpec$.
\begin{enumerate}[label=(\roman*)]
    \item We first capture the reasoning of \cref{ex:rt-faulty} in an inductive invariant $\mathit{LInv}$ of $\mathit{LadderSpec}$~(\tlartproof{BeefyRTLadder_proofs.tla}{323}).
    For $\sigma_0$ to $\sigma_{32}$, $\mathit{LInv}$ gives the time, the finalized blocks, $J[v]$ and $F[v]$ for every honest validator $v$, and every vote with its time.
    From $\sigma_{33}$ on, it gives $J[v]$ and $F[v]$ for every honest validator $v$, and it states that $v_3$ has voted for no block above the one whose proof it completed last.
    Of the honest votes, it gives only what (i)--(iii) of \cref{ex:rt-faulty} need: $v_1$ has voted only at odd heights and $v_2$ only at even heights above $b_2$, every block above $b_2$ that $v_0$ has voted for also has the vote of one of them, and $v_0$ has voted for the $\ell$ blocks above $J[v_0]$.
    It also gives the window of $\ell$ that contains the distance $\hF[v_0] - \hJ[v_0]$ when $v_0$ accepts a proof, and bounds the number of proofs completed by $v_3$ after $\sigma_{33}$ by twice this distance.
    \item Following \cref{ex:rt-faulty}, we derive from $\mathit{LInv}$ that if $v_3$ has completed more than $2\alpha$ proofs after $\sigma_{33}$, then $\lag(v_0, v_1)$ or $\lag(v_0, v_2)$ exceeds $\alpha$~(\tlartproof{BeefyRTLadder_proofs.tla}{2053}).
    \item For the refinement, we show that $\mathit{LadderSpec}$ refines $\FaultySpec$, the safety part of $\FairFaultySpec$.
    Every initial state of $\mathit{LadderSpec}$ is one of $\FaultySpec$, and every step of $\mathit{LadderSpec}$ that starts in a state satisfying $\mathit{LInv}$ is one of $\FaultySpec$.
    By (i), every step of a behavior of $\mathit{LadderSpec}$ starts in such a state, so $\mathit{LadderSpec} \Rightarrow \FaultySpec$~(\tlartproof{BeefyRTLadder_proofs.tla}{2034}).
    \item We then show that $\mathit{FairLadderSpec}$ implies $L_{\mathit{RT}}$, the fairness part of $\FairFaultySpec$~(\tlartproof{BeefyRTLadder_proofs.tla}{3438}).
    In every state that satisfies $\mathit{LInv}$, the next step of $\mathit{LadderSpec}$ is enabled, so by weak fairness, $\mathit{FairLadderSpec}$ keeps taking steps.
    Since the strategy takes a $\mathit{Tick}$ step within a bounded number of its steps, it takes $\mathit{Tick}$ steps forever, which satisfies weak fairness of $\mathit{Tick}$.
    Since it also raises $J[v]$ and $F[v]$ of every honest validator $v$ without bound, the receive actions of $v$ for every block are eventually disabled forever, which satisfies their weak fairness.
\end{enumerate}
Since $\mathit{FairLadderSpec}$ keeps taking steps by (iv), and $v_3$ completes a proof within a bounded number of them, (ii) shows that the lag eventually exceeds every $\alpha$~(\tlartproof{BeefyRTLadder_proofs.tla}{3186}), and by (iii) and (iv), $\mathit{FairLadderSpec} \Rightarrow \FairFaultySpec$~(\tlartproof{BeefyRTLadder_proofs.tla}{3450}).
\end{proof}

\noindent
\cref{the:no-lag-bound} shows that, for $\delta = 1$, $\Delta = 3$, and $k = 1$, no $\alpha$ bounds the lag of $\FaultySpec$, so no $\alpha$ that depends only on $\delta$, $\Delta$, and $k$ bounds it for all values of these parameters.
We also expect no $\alpha$ to bound the lag for $\delta = 1$, $\Delta = 3c$, and $k = c$, for every positive integer $c$, since multiplying every time in $\sigma$ by $c$ should give a behavior of $\FaultySpec$ for these values with the same lag, but we have not proved this.

The strategy behind \cref{the:no-lag-bound} relies on $\FaultySpec$ having no mandatory blocks, since it needs that no block above $b_2$ ever gets the votes of all honest validators.
With mandatory blocks and epochs of bounded length, the highest finalized blocks of the honest validators eventually enter a new epoch, and all honest validators then vote for its mandatory block, which ends the strategy.
We expect that the lag of \textsc{Beefy} with faulty votes is then bounded by the number of blocks in an epoch plus those finalized until every honest validator has accepted the proof of the mandatory block, but we have not proved this.

Bhatt et al.~\cite{beefy} claim that the round selection bounds the lag (\cref{sec:introduction}) even if \textsc{Grandpa} finalizes blocks exponentially faster than \textsc{Beefy} justifies them.
\cref{the:no-lag-bound} shows that this claim fails when the faulty validators vote.


\section{Related Work}\label{sec:related-work}

\textbf{Verification of consensus protocols.}
Machine-checked proofs exist for several Byzantine consensus protocols, and most of them prove safety only.
Lamport proves with TLAPS that the safety part of a Byzantine Paxos algorithm refines a variant of Paxos~\cite{lamport2011byzantizing}.
One of us (Jehl) proves with TLAPS the safety of a simplified version of HotStuff~\cite{hotstuff-verification}, and Bertrand et al.\ prove with TLAPS the safety of several DAG-based consensus protocols~\cite{10.1007/978-3-031-93706-4_9}.
Qiu et al.\ prove both safety and liveness of Byzantine consensus protocols in Rocq~\cite{10.1145/3656423,10.1145/3729306}.
Palmskog et al.\ verify the accountable safety of the finality gadget Casper in Coq~\cite{palmskog2019finality}, and Konnov et al.\ check the accountable safety of the finality protocol 3SF of Ethereum with TLA$^+$ and Apalache~\cite{konnov2025ethereum}.
All of these works verify the consensus protocol itself.
We instead assume the safety and progress of the finality layer and prove the safety and liveness of a protocol built on top of it.

\textbf{Light clients.}
A light client follows the chain by verifying succinct proofs instead of every block, so its security rests on these proofs.
The designers of light client protocols such as FlyClient~\cite{flyclient} argue their security with pen-and-paper proofs (see also the survey by Chatzigiannis et al.~\cite{10.1007/978-3-031-18283-9_31}).
Braithwaite et al.\ specify in TLA$^+$ and model-check the Tendermint light client, which verifies the commit certificates of the consensus layer~\cite{braithwaite2020tendermintlightclient}.
The light client protocol of Ethereum verifies the signatures of a sync committee on head blocks rather than on finalized blocks~\cite{altair} (\cref{sec:block-lifecycle}).
These works study how a light client verifies proofs, whereas we verify the justification layer that produces them.

\textbf{Cross-chain protocols.}
Cross-chain protocols transfer assets and messages between chains.
Bridges, swaps, and interoperability protocols of this kind have been verified with TLA$^+$, Isabelle/HOL, Event-B, Quint, and the PAT model checker~\cite{cryptoeprint:2026/292,10634427,maric_et_al:OASIcs.FMBC.2025.8,10.1145/3491003.3491006,10.1007/978-981-99-7584-6_15,Wei2023FormalAnalysisIBC}.
Among them, Neha\"{\i} et al.~\cite{10.1145/3491003.3491006} prove the safety of a cross-chain swap protocol with TLAPS and check its liveness with TLC.
These works verify the protocol that runs between the chains.
We verify \textsc{Beefy}, which produces the proofs of finalized Polkadot blocks on which bridges such as Snowbridge~\cite{snowbridge} rely.

\textbf{Inductive invariants.}
Proving an invariance property with TLAPS requires an inductive invariant, and finding one is often the hardest part of the proof.
Ivy~\cite{padon2016ivy} checks that a candidate is one for all values of the parameters by restricting verification conditions to a decidable fragment of first-order logic, and helps the user generalize the counterexamples to induction that it reports.
Other tools infer one automatically.
SWISS~\cite{hance2021swiss}, DistAI~\cite{yao2021distai}, and, for TLA$^+$, Endive~\cite{schultz2022endive} search among candidate formulas of a restricted shape, I4~\cite{ma2019i4} generalizes an inductive invariant that a model checker finds for a finite instance, and I3DP~\cite{cao2026i3dp}, also for TLA$^+$, combines an IC3-style search with a large language model.
The authors of Endive and I3DP prove the invariants found inductive with TLAPS, as we do.
We found $\mathit{IndInv}$ (\cref{sec:apalache}) by hand, guided by the counterexamples to induction that Apalache reported, as Konnov et al.~\cite{Konnov_2022} describe.

\textbf{Real time.}
Verifying a real-time property requires a model of time.
Following Abadi and Lamport~\cite{abadi1994recipe}, we represent time in TLA by an ordinary variable (\cref{sec:real-time}), which makes a real-time specification an ordinary TLA formula.
We write it in the style of Lamport~\cite{lamport2005real}, who showed that ordinary model checkers can check such specifications.
Other works verify blockchain and fault-tolerant protocols with timed automata and threshold automata.
Sun et al.~\cite{sun2021ckb} verify the CKB blockchain consensus protocol with timed automata in UPPAAL for finite instances.
Threshold automata allow parameterized verification of the safety of synchronous fault-tolerant algorithms with bounded diameter~\cite{stoilkovska2019synchronous} and of the safety and liveness of a blockchain consensus protocol~\cite{bertrand2022holistic}.
None of these works bounds how far one layer of a blockchain lags behind another.
We prove with TLAPS that the lag is bounded when the faulty validators are silent, for all values of the parameters, and that, for some parameters, it has no bound when they vote.


\section{Lessons Learned}\label{sec:lessons-learned}

In this section, we present seven lessons learned from specifying and verifying \textsc{Beefy}.

\textbf{Grain of atomicity.}
Rather than refine a highly abstract model stepwise, we found it more effective to formalize each procedure directly and then merge fine-grained steps into coarser ones, choosing the grain of atomicity~\cite{science-of-concurrent-programs} to balance readability against state-space size.
For example, receiving a finalized block or accepting a justification proof, together with the resulting updates of $F[v]$ or $J[v]$ and of $E[v]$, is a single step, while casting a vote is a separate step, so an honest validator has two control points, \strlit{Receive} and \strlit{Vote} (\cref{fig:pc-state-machine}).
Because of the split, the receive actions of an honest validator are disabled while it is at \strlit{Vote}, so they can be enabled infinitely often without being enabled continuously from any point on, and we impose strong fairness on $\mathit{ReceiveJustified}$ (\cref{sec:fairness}).
The real-time models of \cref{sec:real-time} have no mandatory blocks and merge the two steps, so a receive action of an honest validator, once enabled, stays enabled until the validator has received the message or a higher one, and weak fairness of the receive actions suffices there (\cref{sec:rt-properties}).

\textbf{Verification workflow.}
Konnov, Kuppe, and Merz~\cite{Konnov_2022} advocate a basic workflow for TLA$^+$, which they describe as adaptable to the desired degree of confidence.
The workflow uses TLC to check basic invariants, Apalache to check short executions and especially inductive invariants, TLC to check liveness once safety is credible, and TLAPS when even more confidence is required.
We followed the whole workflow.
We first checked the safety properties with TLC and Apalache, and the liveness properties with TLC, running TLC on the largest feasible models.
We then revised candidates for an inductive invariant until Apalache found no counterexample to induction (\cref{sec:apalache}).
Such a candidate is inductive for the checked model, but not necessarily for other values of the parameters.
We also tried to check the liveness properties with Apalache, which can check temporal properties but supports neither the fairness operators $\mathrm{WF}$ and $\mathrm{SF}$ nor $\textsc{enabled}$~\cite{apalache-features}.
Every fairness condition must therefore be written out by hand, with the enabling condition of its action, and doing so for the fair actions of $\mathit{Spec}$ was so tedious that we gave up on these runs.
For checking $\mathit{Safe}$ on the models of \cref{tab:tlc-runtime}, TLC served us better than Apalache.
For three and four blocks, TLC checked every reachable state in seconds or minutes, whereas each Apalache run took hours, and for five blocks, the runs of both took about half a day.
The Apalache runs also covered fewer states, since the breadth-first searches of TLC show that some reachable states are reached from $\mathit{Init}$ only after $24$, $33$, and $42$ steps, far more than the bounds $k$ of $10$, $9$, and $8$.
The time of an Apalache run grows steeply with $k$, and the last step took $72$ to $83$ percent of each run.
Apalache was the right tool for the inductive invariant, whose checks involve a single step (\cref{tab:apalache-runtime}).
For TLAPS, the effort lies in writing the proofs, not in checking them.
The proof modules of \cref{tab:proofs} together have more than $9500$ lines and $8000$ obligations, which TLAPS checks in about five minutes without stored fingerprints (see below), on the machine of \cref{sec:model-checking} with $16$ threads.

\begin{table}[!htbp]
    \centering
    \caption{The TLAPS proof modules and the time TLAPS takes to check each of them.}
    \setlength{\tabcolsep}{3.5pt}
    \begin{tabular}{llrrr}
        \toprule
        Module & Proves & Lines & Obligations & Time \\
        \midrule
        Beefy\_proofs & \cref{thm:safety} & $1312$ & $977$ & 51\,s \\
        Beefy\_liveness\_proofs & \cref{thm:finalization-progress,thm:mandatory-justified,thm:mandatory-received} & $707$ & $378$ & 14\,s \\
        \midrule
        BeefyRT\_proofs & \cref{lemma:bound-grandpa} and \cref{cor:finalized-spread} & $596$ & $375$ & 11\,s \\
        BeefyRTTime\_proofs & \cref{lemma:time-advances} & $1072$ & $947$ & 32\,s \\
        BeefyRTEveryBlock\_proofs & \cref{lemma:alpha-optimal} & $646$ & $481$ & 13\,s \\
        BeefyRTSilent\_proofs & \cref{the:beefy-alpha-bound} & $1790$ & $1589$ & 40\,s \\
        BeefyRTLadder\_proofs & \cref{the:no-lag-bound} & $3467$ & $3548$ & 153\,s \\
        \midrule
        Total & & $9590$ & $8295$ & 314\,s \\
        \bottomrule
    \end{tabular}
    \label{tab:proofs}
\end{table}

\textbf{Proof size.}
TLAPS generates one obligation for every leaf proof and one for every step or lemma that a leaf proof cites, so the number of obligations grows with how much a proof spells out.
For the first versions of our proofs, we decomposed each proof and planned its overall structure, and let Claude Opus write the lower-level steps, switching from version~4.6 to 4.7 and then to~5 as each was released.
These proofs were verbose, spelling out much more than the backend provers need.
Later, we used Claude Opus~5.5 to simplify them, without changing the specifications or the theorems.
It restructured the proofs into fewer lemmas and steps, merged steps that the backend provers can prove at once, and stated the facts that many steps use once instead of in every step.
In that pass, the liveness proofs shrank the most, from $3568$ to $417$ obligations and from $4473$ to $856$ lines, and the obligations of the other proof modules shrank by $16$ to $45$ percent.
\cref{tab:proofs} shows the proofs as they are now, after later changes to the theorems and an update of TLAPS.

\textbf{Proof maintenance.}
A small change to the specification can invalidate obligations throughout our TLAPS proofs.
Two practices kept repairs local.
First, we prove that every step preserves $\mathit{IndInv}$ with one lemma per action of $\mathit{Next}$, so a change to $\mathit{ReceiveFinalized}$ invalidates the lemma for $\mathit{ReceiveFinalized}$ but not those for the other actions.
Second, only one lemma of the liveness proofs splits over the actions; it collects the facts that every step preserves, and the other facts about a single step follow from it without another case split.
For example, if the proofs do not expand the definition of $\mathit{ReceiveFinalized}$, $16$ of the $1355$ obligations of the safety and liveness proofs of $\mathit{Spec}$ fail, $13$ of them in the lemma for $\mathit{ReceiveFinalized}$.
If they do not expand the update of $E[v]$, which both receive actions use, only $6$ fail, since one lemma proves the facts about it that the other proofs use.
We let the latest Claude Opus model repair the failing proofs after updates of TLAPS or changes to the specification.
When a change to the specification required a different proof, we outlined it, as for the first versions, and the model then wrote its lower-level steps.

\textbf{Proof portability.}
TLAPS sends each proof obligation to one of its backend provers and stops the prover after a timeout, by default $5$\,s for Z3, $10$\,s for Zenon and LS4, and $30$\,s for Isabelle/TLA$^+$.
An obligation proved just within its timeout on our machine may therefore fail on another machine.
With \emph{fingerprinting}, TLAPS also stores which obligations it has proved and does not prove them again, so a later run may succeed only because of an earlier one with longer timeouts.
To leave a margin, we checked every proof module with half these timeouts and without stored fingerprints, proving every obligation anew.
An update of TLAPS, which among other changes replaced Z3~4.8.9 by Z3~5.4.1, made $97$ of the then $7601$ obligations fail with the default timeouts.
Z3~5.4.1 times out on many steps that cite several facts of the form $f \in [S \rightarrow T]$, even when the goal is as simple as $f[x] \in T$.
In BeefyRTSilent\_proofs, citing the same facts for each value instead, as $\forall x \in S : f[x] \in T$, repaired $19$ of the $32$ obligations that failed with half the timeouts.

\textbf{Deriving the bound {\boldmath$\alphaPlus$}.}
We found the bound $\alphaPlus$ of \cref{sec:rt-beefy} with a method inspired by Hindley--Milner type inference~\cite{hindley1969principal,milner1978theory}.
Type inference gives each expression of unknown type a type variable, and each use of the expression adds an equation on that variable.
Once the whole program has been considered, unification solves the equations and gives the types.
Rather than guess a bound and try to prove it, we started with $\alphaPlus$ as an unknown and went through the cases of the inductive argument of \cref{sec:rt-beefy}, each of which added inequalities that the argument needs, until all cases together gave conditions~\eqref{eq:cond-recent}--\eqref{eq:cond-start}.
Some of the inequalities that the cases need, such as~\eqref{eq:rt-recent-need}, contain $\alphaPlus$ on both sides, because the induction hypothesis assumes the bound, just as the equations of a recursive function contain its own type variable.
Solving the conditions for $\alphaPlus$, our counterpart of unification, gave \cref{def:silent-bounds}.

\textbf{Finding the behavior {\boldmath$\sigma$}.}
A behavior such as $\sigma$ of \cref{ex:rt-faulty}, whose lag exceeds $\alphaPlus$, is hard to construct by hand, so we needed as much help from tools as we could get.
We first tried TLC, but it was too slow to explore the reachable states breadth-first, since $\sigma$ first exceeds $\alphaPlus$ only after $174$ steps.
We therefore used Claude Opus~5 to write a Go program that searches the states of $\FaultySpec$ breadth-first.
Unlike TLC, which evaluates the formulas of the specification at run time, the program implements the actions directly as compiled code, and it treats as one state all states that differ only by a permutation of the honest validators or a shift of all heights.
Since the program is not the specification, we replayed each behavior it found with TLC to check that it is a behavior of $\FaultySpec$.
Once a behavior whose lag exceeds $\alphaPlus$ passed this check, we analyzed how and why it does so, which gave the strategy of \cref{ex:rt-faulty}.


\section{Conclusion}\label{sec:conclusion}

Formalizing \textsc{Beefy} in TLA$^+$ revealed a deadlock in Polkadot's informal specification (\cref{sec:deadlock}).
In the deadlock, blocks are still finalized, but the honest validators never justify another block.
Light clients would then no longer learn of new finalized blocks.
To avoid this deadlock, we let a validator in our specification have several active rounds at a time, as the implementation does.

For light clients to follow changes of the validator set, mandatory blocks must be justified in order, and every honest validator must eventually accept their justification proofs.
We proved that both properties, one of safety and one of liveness, hold even under asynchrony.

In verifying these properties, we found that model checking and theorem proving complement each other.
We first model-checked both properties on small models with TLC, and the safety property also with Apalache (\cref{sec:model-checking}).
These checks quickly found mistakes in our specification.
Since TLA$^+$ is untyped, they included type errors.
TLC also found the deadlock of \cref{sec:deadlock}, in an earlier specification that followed Polkadot's informal one closely.
Apalache helped us construct the inductive invariant that the safety and liveness proofs rest on, by reporting counterexamples to induction.
We strengthened a candidate invariant to exclude their unreachable states until Apalache reported none (\cref{sec:apalache}).
Since model checking covers only small models, we then wrote machine-checked proofs with TLAPS, which cover all values of the parameters (\crefrange{sec:safety-proof}{sec:liveness-proof}).
We split the liveness proofs into simple steps with leads-to lattices.
Writing these proofs also revealed that one of our fairness assumptions was too weak.
Weak fairness of accepting justification proofs sufficed for model checking with finitely many blocks.
With infinitely many blocks, it does not ensure liveness (\cref{ex:weak-fairness}), so the liveness proofs assume strong fairness.

How far justification lags behind finalization determines how stale the view of a light client can be.
We studied this lag under synchrony, in real-time models without mandatory blocks (\cref{sec:real-time}).
When faulty validators are silent, we proved with TLAPS that the power-of-two jump bounds the lag.
When faulty validators vote, they can make the lag grow without bound for some values of the parameters.
To our knowledge, these are the first machine-checked results on how far one layer of a blockchain lags behind another.

Several questions remain open.
We know of no behavior whose lag reaches the bound for silent faulty validators, so a smaller bound may hold.
We expect that mandatory blocks bound the lag when the faulty validators vote, but proving this requires a real-time model with mandatory blocks and epochs of bounded length.
We have not verified that Polkadot's implementation refines our specification.

\bibliographystyle{alphaurl}
\bibliography{references}

\appendix

\section{Notation}\label[appendix]{app:notation}

\cref{tab:notation} lists the symbols of \crefrange{sec:background}{sec:verification} and their names in \texttt{Beefy.tla}, or a dash if none.

\begin{table}[!htbp]
    \centering
    \caption{Notation of this article and of the module \texttt{Beefy.tla}.}
    \label{tab:notation}
    \small
    \renewcommand{\arraystretch}{1.15}
    \begin{tabular}{@{}>{\raggedright\arraybackslash}p{3.9cm}>{\raggedright\arraybackslash}p{3.15cm}>{\raggedright\arraybackslash}p{\dimexpr\linewidth-7.05cm-4\tabcolsep\relax}@{}}
        \toprule
        Paper & Module & Description \\
        \midrule
        \multicolumn{3}{@{}l}{\emph{Validators and quorums}} \\
        $\Pi$\newline $\Pi_h$\newline $\Pi_f$ & $\mathit{Validators}$\newline $\mathit{HonestValidators}$\newline $\mathit{FaultyValidators}$ & all validators\newline honest validators\newline faulty validators \\
        $n$, $f$ & -- & $n = |\Pi|$, and at most $f < n/3$ are faulty \\
        $\mathcal{Q}$ & $\mathit{Quorums}$ & quorums; any two share an honest validator \\
        \midrule
        \multicolumn{3}{@{}l}{\emph{Blocks}} \\
        $\mathcal{B}$, $b_0$ & $\mathit{Blocks}$, $\mathit{gen}$ & all blocks, and the genesis block \\
        $b_h$ & -- & a block at height $h$ \\
        $height[b]$, $h_b$\newline $epoch[b]$\newline $parent[b]$ & $\mathit{height}$\newline $\mathit{epoch}$\newline $\mathit{parent}$ & height of $b$\newline epoch of $b$\newline parent of $b$ \\
        $status[b]$ & $\mathit{status}$ & $\strlit{None}$, $\strlit{Proposed}$, or $\strlit{Finalized}$ \\
        $\mathit{Proposed}(b)$\newline $\mathit{Finalized}(b)$ & $\mathit{Proposed}$\newline $\mathit{Finalized}$ & status of $b$ is not $\strlit{None}$\newline status of $b$ is $\strlit{Finalized}$ \\
        $\mathcal{V}$, $\mathit{Voters}(b)$ & $\mathit{votes}$, $\mathit{Voters}$ & all votes, and the validators that voted for $b$ \\
        $\mathit{Justified}(b)$ & $\mathit{Justified}$ & $b$ is finalized and its voters form a quorum \\
        $\mathit{IsMandatory}(b)$ & $\mathit{IsMandatory}$ & $b$ is the lowest finalized block of $epoch[b]$ \\
        \midrule
        \multicolumn{3}{@{}l}{\emph{State of an honest validator $v$}} \\
        $\A[v]$ & $\mathit{activeRounds}$ & active rounds of $v$ \\
        $J[v]$\newline $F[v]$ & $\mathit{bestJustified}$\newline $\mathit{bestFinalized}$ & highest justified block of $v$\newline highest finalized block of $v$ \\
        $E[v]$ & $\mathit{currentMandatory}$ & current mandatory block of $v$ \\
        $\hJ[v]$, $\hF[v]$, $\hE[v]$ & -- & heights of $J[v]$, $F[v]$, and $E[v]$ \\
        $d$ & -- & distance $\hF[v] - \hJ[v]$ (\cref{sec:rounds-state}) \\
        $\M[v]$ & $\mathit{mandatoryBlocks}$ & mandatory blocks whose proofs $v$ has accepted \\
        $pc[v]$ & $\mathit{pc}$ & control state of $v$, $\strlit{Receive}$ or $\strlit{Vote}$ \\
        \midrule
        \multicolumn{3}{@{}l}{\emph{Round selection}} \\
        $\powertwo{x}$ & $\mathit{NextPowerOfTwo}[x]$ & smallest power of two at least $x$ \\
        $\mathit{MandatoryAfter}(m, g)$ & $\mathit{MandatoryAfter}$ & next mandatory block after $m$, up to $g$ \\
        $\mathit{NextMandatory}(F, E)$ & -- & first mandatory block in $(E, F]$ \\
        $\mathit{jump}(d)$ & -- & non-mandatory round minus $\hJ[v]$ (\cref{sec:rounds-state}) \\
        $\mathit{SelectRound}(J, F, E, \M)$ & -- & \cref{alg:round-selection}; in the module, part of $\mathit{CastVote}$ \\
        \bottomrule
    \end{tabular}
\end{table}

\end{document}